\documentclass{article}

\usepackage{microtype}
\usepackage{graphicx}
\usepackage{subcaption}
\usepackage{booktabs}
\usepackage{hyperref}

\usepackage[preprint]{icml2026}
\hypersetup{pdfsubject={}}

\usepackage{amsmath}
\usepackage{amssymb}
\usepackage{mathtools}
\usepackage{array}
\usepackage{dblfloatfix}
\usepackage{placeins}
\usepackage[capitalize,noabbrev]{cleveref}

\graphicspath{{figures/}}
\newcommand{\pnm}{PhysicsNeMo}


\newcommand{\RevSubsetTestStress}{10.2}
\newcommand{\RevSimTestStress}{29.5}
\newcommand{\RevDeepTestStress}{6.6}
\newcommand{\RevLossTorMseStress}{41.5}
\newcommand{\RevLossTorRelStress}{37.3}
\newcommand{\RevLossTorMseDisp}{50.0}
\newcommand{\RevLossTorRelDisp}{32.4}
\newcommand{\RevSampledSeedStress}{41.1}
\newcommand{\RevSampledSeedDisp}{28.7}
\newcommand{\RevSchedSdfDispStart}{24.9}
\newcommand{\RevSchedSdfDispEnd}{22.8}
\newcommand{\RevSchedCtlDispStart}{26.6}
\newcommand{\RevSchedCtlDispEnd}{24.9}
\newcommand{\RevSchedVarDesigns}{15}
\newcommand{\RevSchedNewDesigns}{44}
\newcommand{\RevSchedSdfVarStart}{22.1}
\newcommand{\RevSchedSdfVarEnd}{18.4}
\newcommand{\RevSchedSdfNewStart}{34.4}
\newcommand{\RevSchedSdfNewEnd}{35.6}
\newcommand{\RevSchedCtlVarStart}{24.7}
\newcommand{\RevSchedCtlVarEnd}{20.7}
\newcommand{\RevSchedCtlNewStart}{37.4}
\newcommand{\RevSchedCtlNewEnd}{38.8}
\newcommand{\RevSchedGroupChange}{3.9}
\newcommand{\RevLossDispChange}{6.1}
\newcommand{\RevOtherDispChange}{2.1}
\newcommand{\RevLossMseStress}{42.8}
\newcommand{\RevLossRelStress}{41.1}
\newcommand{\RevLossMseDisp}{35.0}
\newcommand{\RevLossRelDisp}{28.9}
\newcommand{\RevSchedSdfStart}{31.3}
\newcommand{\RevSchedSdfEnd}{31.2}
\newcommand{\RevSchedSdfMin}{30.9}
\newcommand{\RevSchedSdfMax}{31.3}
\newcommand{\RevSchedCtlStart}{34.2}
\newcommand{\RevSchedCtlEnd}{34.2}
\newcommand{\RevLargestChange}{1.7}
\newcommand{\RevDeepThinDesigns}{240}
\newcommand{\RevDeepThinMaxShare}{3.2}
\newcommand{\RevDeepMinPfive}{3.6}
\newcommand{\RevFtPartialParams}{619,419}
\newcommand{\RevFtPartialShare}{12.1}
\newcommand{\RevFtLoraParams}{652,416}
\newcommand{\RevFtFullSelVal}{26.86}
\newcommand{\RevFtFullMidVal}{26.88}
\newcommand{\RevFtFullValSd}{0.17}
\newcommand{\RevFtFullSelTest}{24.8}
\newcommand{\RevFtFullSeedsMean}{24.8}
\newcommand{\RevFtFullSeedsRange}{24.6--24.9}
\newcommand{\RevFtFullSeedsSd}{0.1}
\newcommand{\RevFtLoraSeedsMean}{25.6}
\newcommand{\RevFtLoraSeedsRange}{25.5--25.7}
\newcommand{\RevFtLoraSeedsSd}{0.1}
\newcommand{\RevFtFullGainSeeds}{0.8}
\newcommand{\RevFtFullLowTest}{25.8}
\newcommand{\RevFtPartialTest}{30.3}
\newcommand{\RevFtPartialOverFull}{5.5}
\newcommand{\RevFtPartialRange}{30.3--31.8}
\newcommand{\RevFtOthersRange}{24.6--25.8}
\newcommand{\RevFtFullBestRange}{24.6--24.9}
\newcommand{\RevFtFewDesigns}{20}
\newcommand{\RevFtFewPool}{24}
\newcommand{\RevFtFewCategory}{butterfly}
\newcommand{\RevFtFewDraws}{three}
\newcommand{\RevFtFewUpdates}{960}
\newcommand{\RevFtFewTestDesigns}{13}
\newcommand{\RevFtFewLoraStress}{30.1}
\newcommand{\RevFtFewFullStress}{29.9}
\newcommand{\RevFtFewStressDiff}{0.3}
\newcommand{\RevFtFewStressDiffRange}{0.2--0.4}
\newcommand{\RevFtFewShared}{16 to 18}
\newcommand{\RevFtFewThreshold}{0.5}
\newcommand{\RevFtFewFullLrCount}{two}
\newcommand{\RevFtFewLoraDisp}{21.3}
\newcommand{\RevFtFewFullDisp}{24.0}
\newcommand{\RevFtFewDispDiff}{2.5--3.1}
\newcommand{\RevDeepTestDisp}{3.1}
\newcommand{\RevSdRatioDeep}{2.1--2.5}
\newcommand{\RevSdRatioSim}{1.2--1.5}
\newcommand{\RevSdRatioSimOnly}{1.2}
\newcommand{\RevSdRatioAdapted}{1.4}
\newcommand{\RevSdLoraStress}{25.5}
\newcommand{\RevSdLoraDisp}{18.6}
\newcommand{\RevSdFullStress}{24.6}
\newcommand{\RevSdFullDisp}{17.8}
\newcommand{\RevSdRatioBefore}{1.0--1.1}
\newcommand{\RevSdBeforeStress}{38.3}
\newcommand{\RevSdBeforeDisp}{37.4}
\newcommand{\RevDrawBefore}{41.3}
\newcommand{\RevDrawSmallLastMean}{36.7}
\newcommand{\RevDrawSmallLastRange}{36.0--37.5}
\newcommand{\RevDrawLargeLastMean}{34.7}
\newcommand{\RevDrawLargeLastRange}{33.2--36.5}
\newcommand{\RevDrawSmallLowMean}{34.4}
\newcommand{\RevDrawSmallLowRange}{34.1--34.7}
\newcommand{\RevDrawSmallLastSd}{0.7}
\newcommand{\RevDrawLargeLastSd}{1.2}
\newcommand{\RevDrawSmallLastNewRange}{36.0--37.2}
\newcommand{\RevDrawSmallRise}{1.3--3.0}
\newcommand{\RevDrawPairGain}{0.7--3.1}
\newcommand{\RevDrawSmallLowFirst}{960}
\newcommand{\RevDrawSmallLowLast}{2,520}
\newcommand{\RevDrawLargeLowFirst}{2,760}
\newcommand{\RevDrawLargeLowLast}{4,800}
\newcommand{\RevDrawSpike}{39.1}
\newcommand{\RevDrawSpikeBefore}{35.7}
\newcommand{\RevDrawSpikeAfter}{36.3}
\newcommand{\RevCurSimIou}{0.634}
\newcommand{\RevCurSubIou}{0.807}
\newcommand{\RevCurFullIou}{0.848}
\newcommand{\RevCurSimRtwo}{0.325}
\newcommand{\RevCurSubRtwo}{0.780}
\newcommand{\RevCurFullRtwo}{0.856}
\newcommand{\RevCurDrawIouMean}{0.815}
\newcommand{\RevCurDrawIouSd}{0.006}
\newcommand{\RevCurDrawIouRange}{0.806--0.828}
\newcommand{\RevCurDrawRtwoMean}{0.763}
\newcommand{\RevCurDrawRtwoSd}{0.020}
\newcommand{\RevCurDrawRtwoRange}{0.720--0.803}
\newcommand{\RevCurIouDropSd}{5.3}
\newcommand{\RevCurRtwoDropSd}{4.6}
\newcommand{\RevPreSmallBeforeDisp}{44.0}
\newcommand{\RevPreSmallBeforeStress}{43.3}
\newcommand{\RevPreSmallAfterDisp}{21.8}
\newcommand{\RevPreSmallAfterStress}{29.1}
\newcommand{\RevSimOnlyTestDisp}{24.7}
\newcommand{\RevPeakAbsMedian}{13}
\newcommand{\RevPeakSignedMedian}{\ensuremath{-11}}
\newcommand{\RevPeakTooLow}{81}
\newcommand{\RevPeakWithinTen}{42}
\newcommand{\RevPeakWithinTwenty}{62}
\newcommand{\RevPeakTestCases}{308}
\newcommand{\RevPeakHighStressSdf}{43}
\newcommand{\RevPeakHighStressBinLow}{800}
\newcommand{\RevPeakHighStressBinHigh}{1,600}
\newcommand{\RevPeakHighStressBinMedian}{990}
\newcommand{\RevPeakHighStressBinNodes}{298}
\newcommand{\RevRefineDesigns}{five}
\newcommand{\RevRefineFraction}{5}
\newcommand{\RevRefineVertices}{7--16}
\newcommand{\RevRefineShift}{6.2--12.3}
\newcommand{\RevRefineCases}{ten}
\newcommand{\RevSimjebVariants}{25}
\newcommand{\RevThickNodes}{123,200}
\newcommand{\RevThickPooledBefore}{56.4}
\newcommand{\RevThickPooledAfter}{37.6}
\newcommand{\RevThickPooledRed}{33}
\newcommand{\RevThickCaseBefore}{37.9}
\newcommand{\RevThickCaseAfter}{25.2}
\newcommand{\RevThickCaseRed}{34}
\newcommand{\RevThickRedRange}{32--41}
\newcommand{\RevThickBothPooledRed}{38}
\newcommand{\RevThickBothCaseRed}{33}

\icmltitlerunning{An End-to-End Pipeline for CAE Surrogates}

\begin{document}

\twocolumn[
  \icmltitle{An End-to-End Pipeline for CAE Surrogates:\\
  Out-of-Distribution Detection, Uncertainty Quantification\\
  and Transfer Learning on SimJEB and DeepJEB}

  \begin{icmlauthorlist}
    \icmlauthor{\texorpdfstring{Seunghwan Keum\textsuperscript{\textdagger}}{Seunghwan Keum}}{}
    \icmlauthor{Kaustubh Tangsali}{}
    \icmlauthor{Abouzar Ghasemi}{}
    \icmlauthor{Mohammad Amin Nabian}{}
  \end{icmlauthorlist}
  \vskip 0.06in
  \centerline{NVIDIA Corporation}

  \icmlkeywords{scientific machine learning, structural analysis, surrogate model, out-of-distribution detection,
  uncertainty quantification, transfer learning}
  \vskip 0.15in
]

\makeatletter\global\icml@noticeprintedtrue\makeatother %
{\let\thefootnote\relax\footnotetext{\raggedright\hspace*{-\footnotesep}\textsuperscript{\textdagger}Corresponding author: skeum@nvidia.com.}}

\begin{abstract}
Machine-learned surrogates are reliable only for designs similar to their training data. The role of data curation
for computer-aided engineering (CAE) surrogates is examined with an end-to-end pipeline of training,
out-of-distribution (OOD) detection, uncertainty quantification and transfer learning, whose components are evaluated
separately on two public datasets of the GE jet engine bracket. SimJEB has 381 uncurated designs of widely different
shape, and DeepJEB 2,138 well-curated generated designs of one family. With the same GeoTransolver architecture and a
signed-distance stencil as local geometry encoding, the surrogate trained on SimJEB misses the stress peaks (test
stress-field error \RevSimTestStress\%), whereas the one trained on DeepJEB is accurate within its family
(\RevDeepTestStress\%). Two measures computed
from the data alone order the datasets as the accuracy does, also at an equal number of designs. The datasets also
differ in their meshes and interface positions, counted here as part of the curation, and in their splits and training
settings, which are not. The difference in accuracy is therefore an observation on these two datasets that cannot be
attributed to the curation alone or to any single factor. On SimJEB as a known OOD set, a latent distance of the
DeepJEB surrogate ranks the prediction error, whereas global shape descriptors separate the datasets but hardly rank
it. Monte Carlo dropout uncertainty is too narrow on SimJEB, also for the four validation and test designs that the
latent distance accepts. Low-rank adaptation of the DeepJEB surrogate is more accurate than training on SimJEB alone.
For this problem and architecture family, the results support pre-training on many (here 1,740) well-curated
designs, latent-space screening of new designs with a check of the accuracy that the application requires, and
adaptation with analysed designs of the new family.
\end{abstract}

\section{Introduction}
\label{sec:intro}

Structural analysis is an indispensable part of mechanical design, since every part has to be shown to carry its
loads before it is built. A finite-element (FE) analysis of one design under one load case takes from minutes to hours,
whereas design exploration, by hand or by generative methods, produces thousands of candidates. Machine-learned surrogates trained on past analyses predict the displacement and stress fields in a fraction
of a second, and graph networks, neural operators and transformer surrogates now reach engineering accuracy on meshes of
industrial size \citep{pfaff2021meshgraphnets,li2021fno,lu2021deeponet,wu2024transolver,adams2025geotransolver}. Such
surrogates have been trained on industrial data in vehicle aerodynamics \citep{keum2026suv} and demonstrated on public
models for vehicle crash \citep{nabian2026crash,akhare2026crash} and on public data for the stiffness and stress of hood
inner panels \citep{chavare2026hood}.

In recent years, research on computer-aided engineering (CAE) surrogates, as part of scientific machine learning (SciML),
has concentrated on architectures that give accurate predictions, such as neural operators \citep{li2021fno,lu2021deeponet},
including DoMINO \citep{ranade2025domino}, graph neural networks like MeshGraphNet \citep{pfaff2021meshgraphnets}, and
transformers such as AB-UPT \citep{alkin2025abupt}, Transolver and its variants
\citep{wu2024transolver,luo2025transolverpp,zhou2026transolver3} and GeoTransolver \citep{adams2025geotransolver}. Transformer architectures now achieve scalability and accuracy at the same time \citep{alkin2025abupt,zhou2026transolver3,adams2025geotransolver}.

As transformers have become strong candidates for SciML, the focus of research is shifting towards two problems that
have received comparatively little attention, namely the training data and the guardrails of a trained model. SciML
datasets differ markedly from those of other machine learning domains such as large language models. They are costly
and time-consuming to generate, and each sample is large, whereas the number of samples is small. Consequently, data
efficiency, and the curation that makes a small number of samples usable, are attracting increasing attention. In
engineering practice, moreover, guardrails are required that indicate how far an inferred result can be trusted and
whether the model is extrapolating.

This study examines two datasets of the same structural-analysis problem, the GE jet engine bracket, that were
prepared in different ways. The first, SimJEB
\citep{whalen2021simjeb}, is a collection of designs submitted by many engineers to an open design challenge, like the
large CAE databases that accumulate in industry from many analysis campaigns with little or no coordination among
them. The second, DeepJEB \citep{hong2025deepjeb}, was generated from SimJEB designs in a controlled manner for machine
learning. Curation here means the design of the training data, that is, which designs are included and how they are
generated and analysed for training, rather than the cleaning of each sample. In this sense, SimJEB may be regarded as
uncurated and DeepJEB as well curated. With the two datasets, the accuracy and the data efficiency of a surrogate are
compared between an uncurated and a well-curated dataset. When newly
added data are uncurated, the prediction quality of a surrogate trained on them alone cannot be guaranteed, so it is also examined
whether a surrogate pre-trained on the curated data can be adapted to them by transfer learning, and with how many
designs. Detectors of out-of-distribution (OOD) designs and uncertainty quantification (UQ) \citep{psaros2023uq} are
applied to the trained models to assess whether they indicate when a prediction for a new design can be trusted.
Finally, a simple way to quantify the curation of a dataset is proposed (\cref{sec:curationassessment}). The physics,
the solver cards, apart from the density card, and the architecture family are the same throughout, whereas the
training settings differ between the two datasets (\cref{sec:datasetdiff}).

A comparison of the two datasets has been reported by \citet{hong2025deepjeb}, in which models trained on DeepJEB, also
on a random subset of 381 designs, the size of SimJEB, predicted the maximum displacements under the four load cases
more accurately than models trained on SimJEB, each on the test designs of its own dataset. Whereas scalar maxima were
predicted in that comparison, the full displacement and stress fields are predicted here on both datasets. In addition,
the curation is quantified with two measures computed from the data alone, OOD detection and UQ are evaluated on SimJEB
as a known OOD set, and the transfer from DeepJEB to SimJEB is examined.

\begin{figure}[!b]
\centering
\includegraphics[width=\columnwidth]{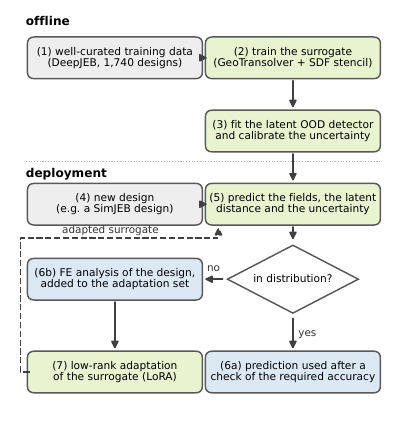}
\caption{The end-to-end pipeline. A surrogate is trained on well-curated data (steps 1--2, \cref{sec:deepjeb}), and an OOD
detector and the uncertainty are fitted on its latents and outputs (step 3, \cref{sec:ood}). A new design (4) is predicted
and screened (5). For an accepted design, the accuracy that the application requires is checked before the prediction
is used (6a). A flagged design is analysed by FE (6b) and added to the
adaptation set, with which the surrogate is adapted by LoRA (7, \cref{sec:transfer}).}
\label{fig:pipeline}
\end{figure}

In this work, GeoTransolver surrogates of the displacement and the von Mises stress at every mesh node are trained on
both datasets, and the end-to-end pipeline from training to deployment on new designs is followed. The contributions
are:
\begin{enumerate}\setlength\itemsep{0pt}
\item an end-to-end pipeline for structural surrogates (\cref{fig:pipeline}), with training, OOD detection, UQ and
transfer learning evaluated separately on one problem and two datasets, and a suggested workflow with a data-curation
checklist;
\item a comparison of full-field surrogates of one architecture family trained on an uncurated and on a well-curated
dataset of the same physical problem, in which none of the tested changes of the model closed the difference in
accuracy between the datasets. The
difference is reported as an observation on these two datasets, with an account of the other differences between them
that were not isolated (\cref{sec:datasetdiff}), an analysis of the factors that limit the accuracy on the uncurated
dataset, and two measures of curation computed from the data alone;
\item a local geometry encoding, a stencil of signed distances to the surface at every node, that was the most accurate
of the tested encodings on both datasets;
\item an evaluation of five OOD detectors, of Monte Carlo (MC) dropout uncertainty and of split conformal bounds on SimJEB as a known OOD set for a
DeepJEB-trained surrogate, including the false positives of the detectors on the designs that the two datasets have
in common;
\item transfer learning from a well-curated to an uncurated dataset as an alternative to training on the uncurated data
alone, in which low-rank adaptation of the DeepJEB surrogate to SimJEB is more accurate than training on SimJEB from
scratch, and a measurement of its data efficiency.
\end{enumerate}

Related work is reviewed in \cref{sec:related}, the use case and the datasets are described in \cref{sec:data}, and the
model, the encodings and the metrics in \cref{sec:model}. The results of training on each dataset are given in
\cref{sec:simjeb,sec:deepjeb}, the OOD and UQ evaluation in \cref{sec:ood} and the transfer learning in
\cref{sec:transfer}. The discussion in \cref{sec:discussion} includes an assessment of the curation of both datasets
and the limitations. A suggested workflow is given in \cref{sec:workflow}, and the conclusions and future work in
\cref{sec:conclusion}. The abbreviations are listed in \cref{app:nomenclature}.

\section{Related work}
\label{sec:related}

\textbf{Neural surrogates for continuum mechanics.} Graph networks on simulation meshes \citep{pfaff2021meshgraphnets},
neural operators \citep{li2021fno,lu2021deeponet}, including the point-cloud operator DoMINO \citep{ranade2025domino}, and
transformers on point clouds and meshes
\citep{wu2024transolver,luo2025transolverpp,zhou2026transolver3,adams2025geotransolver,alkin2025abupt} learn field
solutions from simulation data. In structural mechanics, stress fields of 2D cantilevered structures have been
predicted with convolutional networks \citep{nie2020stress}, and the frontal impact of a kart frame with graph
convolutional networks \citep{kneifl2024crash}. The deformation of a body-in-white in crash simulations, built from a
public vehicle model of the National Highway Traffic Safety Administration (NHTSA), has been predicted with MeshGraphNet
and Transolver surrogates \citep{nabian2026crash}, and the crash of a bumper beam and of a vehicle structure, adapted
from public Altair and NHTSA models, with GeoTransolver \citep{akhare2026crash}. On public data, the deflection, stress
and mass of generated hood inner panels have been estimated with a neural-operator surrogate whose error is comparable
to the differences between the designs it has to rank \citep{chavare2026hood}. The displacement and stress fields of
DeepJEB designs under each of the four load cases have been predicted at 8,192 surface points by transformer,
neural-operator, graph and point-cloud surrogates trained on 20 to 200 designs, in a benchmark that ranks the surrogates
at each number of training designs \citep{lee2026physicsbench}. In this work, the full displacement and stress fields
are predicted at every node of unstructured tetrahedral meshes with GeoTransolver \citep{adams2025geotransolver}, in
which every node attends to physics slices and to a geometry context.

\textbf{Geometry encodings.} Point-cloud networks describe a point by its neighbours within a radius
\citep{qi2017pointnetpp}, and signed distance functions (SDFs) represent shapes \citep{park2019deepsdf} and serve as the
geometry input of flow surrogates on grids \citep{guo2016cnn}. Signed distances are also an input of recent neural
operators and other surrogates on meshes and point clouds. In the geometry-informed neural operator GINO
\citep{li2023gino}, the SDF is evaluated on a regular grid over the domain, a Fourier neural operator \citep{li2021fno}
acts on this grid, and the output at a mesh point is integrated by a graph neural operator over the grid points within a
ball around it. In DoMINO \citep{ranade2025domino}, the SDF is given on a background grid, at the mesh nodes and at
points drawn at random around each node, called a computational stencil there. In Point-DeepONet
\citep{park2026pointdeeponet}, which predicts the displacement and von Mises stress fields of nonlinear static analyses
on DeepJEB geometries, the coordinates and the SDF value of every node are the input of its trunk network. In the
Transolver data pipeline of \pnm{} \citep{physicsnemo2026}, every node receives by default one SDF value and the
direction to its closest surface point. The signed-distance stencil of this work also gives every mesh node signed
distances as input features, but at a fixed set of $3\times3\times3$ points around the node at each of three spacings,
rather than at the node alone, at points drawn at random or at the points of one grid over the domain, so that the
thickness of the material around the node can in principle be read from them. The stencil was not compared with any of
these inputs, so that what it adds to them was not measured.

\textbf{Out-of-distribution detection.} Deep-feature detectors score a sample by its Mahalanobis distance from the
training features \citep{lee2018mahalanobis,ren2021relative} or by the distance to its nearest training features
\citep{sun2022knn}, and one-class support vector machines (SVMs) and support vector data description draw a boundary
around the training data \citep{scholkopf2001ocsvm,tax2004svdd}. These detectors are usually benchmarked on image
datasets with semantic shifts. In this work, a known OOD set of the same physical problem is used, and the detectors are
also scored by how well they rank the prediction error, which is what an engineer needs.

\textbf{Uncertainty quantification in scientific machine learning.} UQ methods for SciML are reviewed by
\citet{psaros2023uq}. Common methods are MC dropout \citep{gal2016dropout}, also with learned rates as concrete dropout
\citep{gal2017concrete}, deep ensembles \citep{lakshminarayanan2017ensembles}, conformal prediction
\citep{gopakumar2026conformal} and UQ for neural operators \citep{ma2024uqno}. A GP output, concrete dropout and deep
ensembles were compared on surrogates of vehicle aerodynamics, airfoil flows and vehicle crash by
\citet{tangsali2026uq}. Distance-aware single-pass methods add a
Gaussian-process (GP) output on learned features \citep{wilson2016dkl,liu2020sngp,vanamersfoort2021due}, built on sparse
variational GPs \citep{titsias2009,hensman2013gp}. MC dropout, a variational GP head and split conformal prediction are evaluated here on
the known OOD set.

\textbf{Transfer learning.} Operator surrogates have been transferred across distribution shifts by fine-tuning
\citep{goswami2022transfer}, and pre-training on related physics reduces the data needed downstream
\citep{subramanian2023foundation}. In vehicle aerodynamics, surrogates have been adapted to new vehicle families, and
low-rank adaptation (LoRA) \citep{hu2022lora} was more accurate than full and partial fine-tuning
\citep{keum2026transfer}. Here, LoRA is used to adapt a surrogate pre-trained on well-curated generated designs to
uncurated designs. It is compared with full and partial fine-tuning, and the number of designs needed is measured.

\section{Use case and datasets}
\label{sec:data}

This section introduces the structural-analysis problem of this study and the two datasets of this problem that are
used to train and to evaluate the surrogates.

\subsection{Structural analysis}

\begin{figure}[!tb]
\centering
\includegraphics[width=\columnwidth]{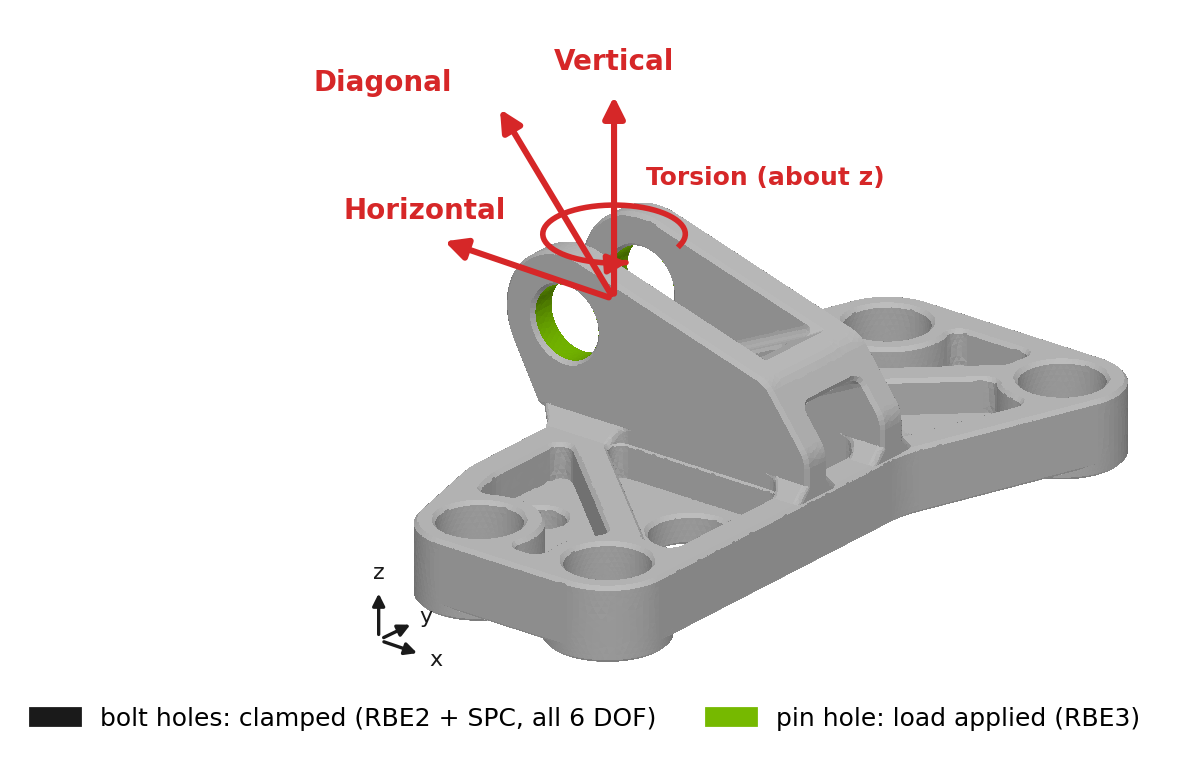}
\caption{The bracket problem on SimJEB design 345. The four bolt holes are clamped, and the four load cases (red) are
applied at the clevis pin holes (green). In the legend, RBE2 is a rigid element that ties each bolt hole to a reference
node, SPC a single-point constraint that fixes all six degrees of freedom (DOF) of that node, and RBE3 an interpolation
element that distributes the load over the pin holes. The original GE design is not part of either dataset.}
\label{fig:problem}
\end{figure}

The use case is the GE jet engine bracket, a part that is bolted to the engine at four holes and carries the loads
applied at a clevis. The bracket was the subject of an open design challenge, and its
structural-analysis problem is common to all the designs considered here. Every bracket is clamped at its four bolt
holes and loaded through the pin holes of its clevis under four load cases. With
$z$ normal to the mounting plane, these are a vertical force of 35.6\,kN in $+z$, a horizontal force of 37.8\,kN in
$-x$, a diagonal force of 42.3\,kN in the direction $(-0.669, 0, 0.743)$ and a torsional moment of 565\,N\,m about $+z$. The
interfaces and the load directions are shown in \cref{fig:problem} on a representative SimJEB design, since the original
GE design is not part of either dataset. The material is Ti-6Al-4V ($E = 113.8$\,GPa, $\nu = 0.342$), and every design
fits the envelope of the original challenge, so that the geometry is the only input that varies. The targets are the
displacement and the von Mises stress at every node of the mesh, from linear static FE analyses. The FE solutions are
taken as the ground truth, and the aim is a surrogate that reproduces them. The discretization error of the analyses
relative to the continuum solution is outside the scope of this work.

\subsection{Training databases}

\begin{figure*}[!tb]
\centering
\includegraphics[width=0.78\textwidth]{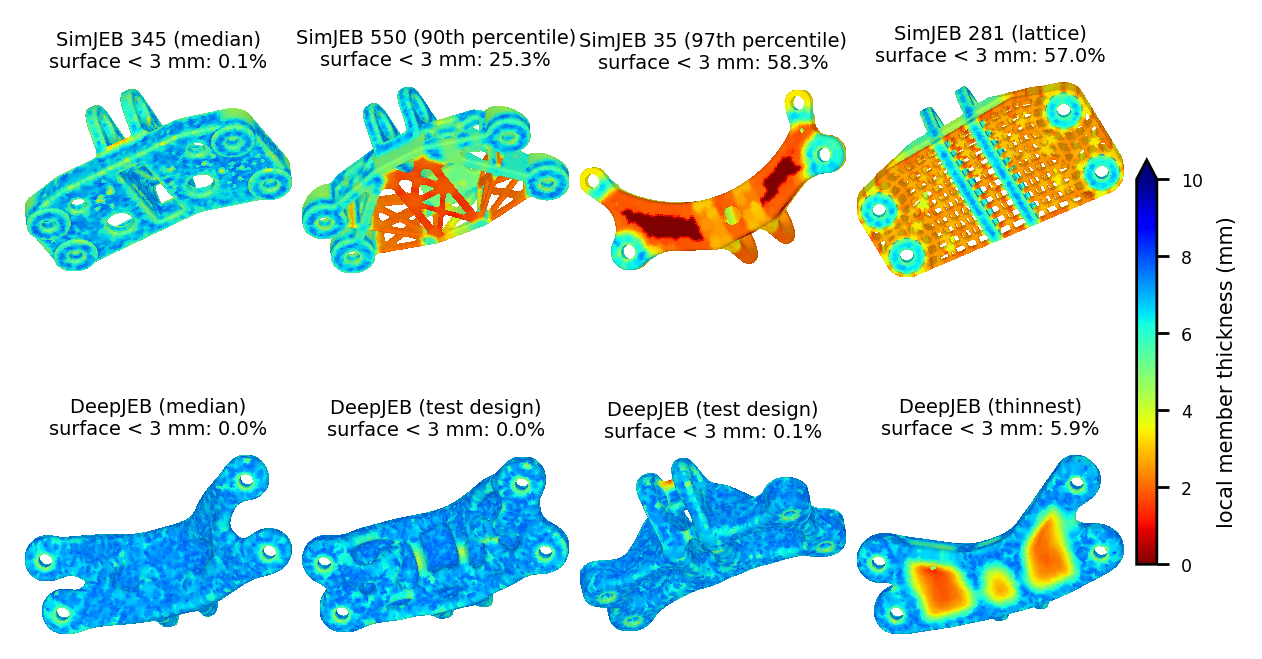}
\caption{Representative designs of SimJEB (top row) and DeepJEB (bottom row), coloured by local member thickness (mm),
with the colour scale saturating at 10\,mm. The SimJEB designs labelled median, 90th and 97th percentile lie at these
percentiles of the share of their 2,000 sampled mesh nodes in members thinner than 3\,mm, and design 281 is a lattice.
Among the DeepJEB designs, the one labelled median has the median share, which is zero, and the thinnest has the
largest share. The other two are test designs. The titles give the share of surface nodes in members thinner than 3\,mm, whereas the
shares of \cref{tab:datasets} are taken over all mesh nodes.}
\label{fig:designs}
\end{figure*}

\begin{figure}[!tb]
\centering
\includegraphics[width=\columnwidth]{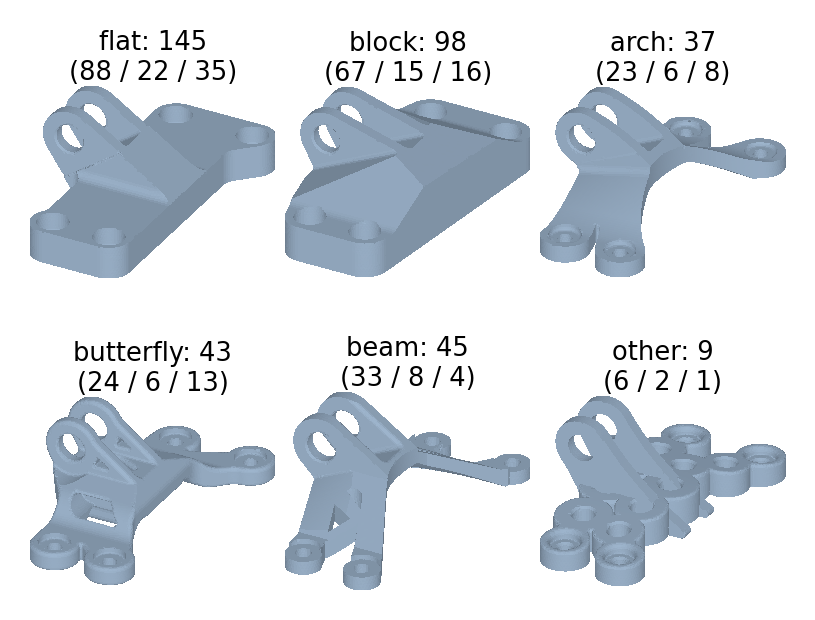}
\caption{The six SimJEB design categories, each shown by its most typical design (the design of smallest mean Chamfer
distance to the others of its category), with the number of used designs and, in parentheses, the numbers of training,
validation and test designs.}
\label{fig:categories}
\end{figure}

The two datasets are compared in \cref{tab:datasets}, and representative designs of both, coloured by their local member
thickness, are shown in \cref{fig:designs}. SimJEB \citep{whalen2021simjeb} collects designs that many engineers
submitted to the challenge, cleaned, meshed and analysed by its authors. It has 381 designs in six categories defined by
the authors, whose representative designs and numbers of designs are shown in \cref{fig:categories}. Four designs with
defects in their mesh or solver deck are excluded\footnote{Designs 124 (part of the load interface defined beside a bolt
hole in the solver deck), 153 and 551 (tetrahedra of negative volume in the mesh) and 293 (empty solver deck).}, which leaves 377 designs. DeepJEB \citep{hong2025deepjeb} has 2,138 designs generated from SimJEB. Each DeepJEB design
interpolates between two SimJEB designs, its generation seeds, in a learned latent space, and most SimJEB designs served
as generation seeds.

The local member thickness at a mesh node is estimated as twice the largest
distance to the surface among the mesh nodes within 4\,mm of it, the distance of a node to the surface being the
distance to its nearest surface node. Where a member is thinner than 8\,mm, the estimate is the thickness of the member,
and elsewhere it is about 8\,mm or more. The estimate is evaluated at 2,000 random mesh nodes of every design for
\cref{tab:datasets} and at the sampled nodes of every case in \cref{sec:transfer}. It depends on the mesh. A member with
one element through its thickness has no interior node, and the DeepJEB meshes carry the mid-side nodes of their 10-node
tetrahedra, about eight times as many nodes per tetrahedron as the 4-node SimJEB meshes.

\begin{table}[!tb]
\caption{The two datasets. The shares of thin and thick members are the mean over the designs of the share of their mesh
nodes (interior and surface, 2,000 random nodes per design) in members thinner than 3\,mm and in members of 6\,mm or
more, by the estimate of the local member thickness defined in the text. A design is called ribbed when more than 5\%
of its nodes lie in members thinner than 3\,mm.}
\label{tab:datasets}
\centering\footnotesize
\setlength\tabcolsep{3pt}
\begin{tabular}{@{}>{\raggedright\arraybackslash}p{2.2cm}>{\raggedright\arraybackslash}p{2.6cm}>{\raggedright\arraybackslash}p{2.6cm}@{}}
\toprule
& SimJEB & DeepJEB \\
\midrule
designs & 381 submitted, 377 used & 2,138 generated \\
curation & uncurated & well curated \\
mesh & 4-node tetrahedra, 18k--642k nodes & 10-node tetrahedra, 121k--381k nodes \\
design types & six categories: flat, block, arch, butterfly, beam, other & one smooth, solid family \\
nodes in members $<$\,3\,mm & 6.2\% & 0.02\% \\
nodes in members $\geq$\,6\,mm & 59\% & 97\% \\
ribbed designs & 89 & none \\
designs with cavities & 14 & none \\
\bottomrule
\end{tabular}
\end{table}

SimJEB can be regarded as an uncurated dataset, and several of its properties are expected to make the training of a
surrogate difficult. Its
designs are few and diverse, from flat plates to
arches, beams and lattices (\cref{fig:categories}). Many of them have thin members (\cref{fig:designs}). On average, 6.2\% of the nodes of a
SimJEB design lie in members thinner than 3\,mm, and 89 designs are ribbed. In addition, 14 SimJEB designs have cavities
hidden inside the part. The stress is also concentrated. In the median over the cases of a load, the peak stress of a
case is 7--10 times its mean stress, depending on the load case, and the peaks lie in few nodes, most of them near the
interfaces.

DeepJEB, in contrast, is a well-curated dataset whose designs are prepared for machine learning. It provides many
designs of one consistent family, generated, meshed and analysed by one automated pipeline. Its members are solid, with 97\% of the
nodes in members of 6\,mm or more and no ribbed designs (\cref{tab:datasets,fig:designs}). Since both datasets solve the same
problem, the comparison of surrogates trained on them is used to compare the accuracy reached on an uncurated and on a
well-curated dataset, with the caveats of \cref{sec:datasetdiff}. Based on these properties, the
two datasets are also used for different purposes. DeepJEB is used to train the surrogate. SimJEB, with its diverse
design categories, is used to evaluate OOD detection and UQ for the DeepJEB-trained surrogate. To assess whether the
trained surrogate can be carried over to new designs, the DeepJEB-trained surrogate is also adapted to SimJEB by transfer
learning. Training on SimJEB alone (\cref{sec:simjeb}) serves as the reference for this adaptation.

\section{Model architecture and training}
\label{sec:model}

This section describes the surrogate and the local geometry encodings that are compared, the training of the
surrogates and the metrics by which the surrogates, the OOD detectors and the uncertainty are evaluated. One
architecture family is used throughout, so that the architecture is not a source of the difference between the SimJEB
and the DeepJEB surrogates, whereas the training settings differ between the two datasets (\cref{sec:datasetdiff}).

\subsection{GeoTransolver}

GeoTransolver \citep{adams2025geotransolver} is a transformer surrogate in which every mesh node is a query point. In
each of its eight blocks (width 192, six heads), the nodes attend to learned physics slices of the state and, by
cross-attention, to a geometry context and a global context. The same width, depth and number of heads are used on both
datasets, with 128 slices on SimJEB and 256 on DeepJEB (5.07\,M and 5.14\,M parameters for the full mesh + SDF model
defined below). A node
enters with its coordinates (in units of 100\,mm) and a one-hot encoding of its region (interior, free surface, clamped
bolt interface or loaded clevis interface). The geometry context consists of all nodes of the mesh, voxel-downsampled at
2\,mm, so that the model sees where the part is solid, and the global context is the one-hot encoding of the load case.
The outputs at each node are the displacement and the von Mises stress, each divided by a scale $s_{f,l}$ per field $f$
and load case $l$, the root mean square of the field over the training cases of that load,
\begin{equation}
s_{f,l}^2 = \frac{1}{N_l}\sum_{c=1}^{N_l}\frac{1}{d_f\,n_c}\sum_{i=1}^{n_c}\lVert f_{c,i}\rVert^2 ,
\label{eq:scale}
\end{equation}
where $N_l$ is the number of training cases of the load, $n_c$ the number of nodes of case $c$, and $d_f$ the number of
components of the field (3 for the displacement, which has one scale for its three components, and 1 for the stress).
No mean is subtracted, and every case has the same weight. The scales of both datasets are listed in \cref{app:recipes}. The fields divided by their scales are called the scaled fields.

\subsection{Local geometry encodings}

\begin{figure*}[!tb]
\centering
\includegraphics[width=0.92\textwidth]{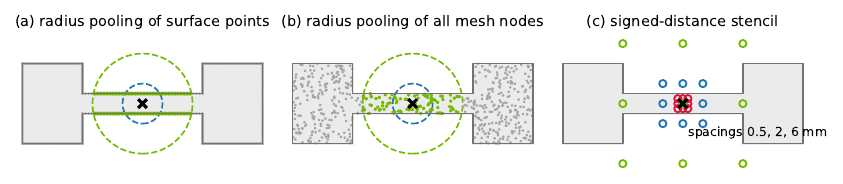}
\caption{Local geometry encodings at a node (cross) in the middle of a 2\,mm rib, in a section through the rib. (a) Radius
pooling of the surface points within 5 and 20\,mm. The dashed circles show the 5\,mm radius in green and, for scale,
2\,mm in blue, whereas the 20\,mm radius is not shown. (b) The same over all mesh nodes. (c) The signed-distance
stencil, with signed distances to the surface at $3\times3\times3$ points around the node and spacings of 0.5\,mm (red),
2\,mm (blue) and 6\,mm (green), one $3\times3$ layer shown per spacing.}
\label{fig:encodings}
\end{figure*}

The node coordinates alone do not tell a node how far it is from the surface or how thick the member it lies in is.
Three local encodings, sketched in \cref{fig:encodings}, are compared. Each is added to the input features of the node.

\textbf{Radius pooling of surface points and of mesh nodes.} For each radius $r_s \in \{5, 20\}$\,mm, up to 64
neighbours are drawn from the candidates within $r_s$ (surface points, or all mesh nodes, voxel-downsampled at 1.5 and
6\,mm), and a shared multilayer perceptron (MLP) of their relative positions divided by $r_s$ is max-pooled. The models
with radius pooling of the surface points and of all mesh nodes are called the surface and the full-mesh models.

\textbf{Signed-distance stencil.} For a node at $x$, the stencil probes the signed distance $\phi$ to the surface
(negative inside the part) at the points of a $3\times3\times3$ grid with spacing $h_j \in \{0.5, 2, 6\}$\,mm,
\begin{equation}
s_{jk}(x) = \phi(x + h_j\, o_k), \qquad o_k \in \{-1, 0, 1\}^3.
\end{equation}
Each value is divided by its spacing $h_j$ and limited to $\pm4$. The 81 values are mapped to the features of the node
by an MLP of width 64 with a zero-initialized output projection, so
that training starts from the model without the stencil. At a node in the middle of a 2\,mm rib, for example, the probes at 2\,mm
lie outside the material on both sides (\cref{fig:encodings}c), so that the local member thickness can in principle be
read from the stencil values. Whether the model uses the values in this way was not examined.
The three spacings and the size of the grid were set once and were not tuned, and the same values are used on both
datasets. The sensitivity of the results to them was not measured.
The stencil is combined with radius pooling of all mesh nodes, and this model is called full mesh + SDF.

\subsection{Training}

The models of each dataset are compared at the same training budget, with the following settings unless a variant of
the ablation study changes them. On SimJEB, every model is trained with one design and load case per update (964 updates per epoch), Muon
\citep{jordan2024muon} for the weight matrices and AdamW \citep{loshchilov2019adamw} for the other parameters at a learning rate of $10^{-3}$ with a
cosine decay to $10^{-4}$, gradient clipping and bfloat16 autocast, on the case-relative squared error of the scaled
fields averaged over displacement and stress. The five variants of the sampled recipe that were trained with a
100-epoch schedule (\cref{sec:simjeb}) are compared at its end, and all other variants at epoch 100 of a 500-epoch
schedule. On DeepJEB, every model is
trained for 100 epochs on four GPUs (NVIDIA H100 with 80\,GB, and H200 for the model trained on 241 designs and for the
second training seed of \cref{sec:variation}), with one design and load case per GPU and update (1,740 updates
per epoch). The loss is the mean squared error of the scaled fields with a weight of 1/3 on each of the three
displacement components and 1 on the stress, so that the two fields have the same weight, and the optimizer is the same, at a learning rate of $2\times10^{-3}$ with a two-epoch warm-up and a cosine
decay to 10\%, with bfloat16 autocast and activation checkpointing. Training the full mesh + SDF model on DeepJEB takes
about 80 hours and up to 75\,GB of memory per GPU on the largest designs, and its evaluation takes about half a second per
design and load case on one GPU.

As a reference, a recipe that uses only the model components of the \pnm{} library \citep{physicsnemo2026}, called the
stock recipe, is also trained on DeepJEB. Its model is the GeoTransolver of the library as released, whose local
features are ball queries of the 8 and 32 nearest nodes of the geometry context within 5 and 20\,mm of a node. Its
training settings are those of the other DeepJEB models. Every mesh node is a query point, and the number of epochs,
the loss, the optimizer, the learning-rate schedule, the precision, the number of layers, the width, the number of
heads and the number of slices are the same. It differs from the three encodings of this work in the neighbour search
(nearest neighbours instead of up to 64 neighbours drawn within each radius and max-pooled), in the implementation of
the model, including the normalization and the temperature bound of its slice weights, and in the data pipeline. Its
comparison with the three encodings is therefore a comparison between recipes and not an ablation of one factor. The
training script of the stock recipe was written for this study and is planned for a future release of \pnm{} (see
Software and data). The stock recipe is distinct
from the sampled recipe of \cref{sec:simjeb}, which trains on sampled query nodes. The settings that differ between the two datasets are
listed side by side in \cref{tab:recipes} in \cref{app:recipes}, and their bearing on the comparison of the datasets is
discussed in \cref{sec:datasetdiff}.

\subsection{Metrics}
\label{sec:metrics}

The metrics measure three things: how accurate the surrogates are, how well an OOD detector separates new designs from
the training designs and ranks them by their prediction error, and how well the uncertainty is calibrated. The field
error of a case is the relative $L_2$ error over all its nodes, $\lVert \hat y - y\rVert / \lVert y\rVert$,
reported in percent. Its mean over the cases (design and load) of a split is reported separately for the displacement
magnitude $u$ and the von Mises stress $\sigma$. Differences and ratios of errors are computed from the unrounded errors.
Also reported are the per-case coefficient of determination $R^2$ of the stress and the error of the peak stress, the
maximum of the von Mises stress over the nodes of a case, $(\max \sigma_{\mathrm{pred}} - \max\sigma)/\max\sigma$, with
$\sigma_{\mathrm{pred}}$ the predicted stress, which is what an engineer checks first. The two maxima can lie at
different nodes. An OOD detector assigns a score to every design and flags the designs whose score exceeds a threshold. Its ability
to separate the SimJEB designs from held-out DeepJEB designs is measured by the receiver operating characteristic (ROC)
curve, which plots the share of SimJEB designs flagged against the share of DeepJEB designs flagged as the threshold
varies, and by the area under this curve (AUC). The AUC equals the probability that a randomly chosen SimJEB design
scores higher than a randomly chosen held-out DeepJEB design. It is 1 for a complete separation and 0.5 for none. How
well a score ranks the SimJEB designs by their prediction error is measured by its Spearman rank correlation $\rho$ with
the stress error. The stress error by which the designs are ranked is the relative $L_2$ error of the stress averaged
over the four load cases of a design, and this definition is used for every rank correlation of a detector score in
this work. A flagged design is counted as a positive, so that a false positive is an in-distribution design that is flagged and
a false negative an out-of-distribution design that is accepted. In distribution refers here to the shape of a design,
with the held-out DeepJEB designs and the SimJEB designs whose shapes lie within the range of DeepJEB
(\cref{sec:ood-twins}) as the two references, and not to the accuracy of its prediction. Uncertainty is scored by the coverage of its 95\% band and by the ratio of the error to the predicted
standard deviation.

\section{Training on SimJEB}
\label{sec:simjeb}

\begin{table*}[!tb]
\caption{The groups of the ablation study on SimJEB, at epoch 100: range of the mean relative $L_2$ error (\%) over the
variants of each group (number in parentheses), for the stress $\sigma$ and the displacement $u$. The sampled recipe
trains on 4,096 sampled query nodes per design, and all other groups are full-node models. Full-node GALE varies the
number of slices and their temperature bound, and FLARE replaces the attention. The denser surface encodings give the
geometry context more surface points or an additional encoder, radius pooling draws the neighbours from the surface points or from all mesh nodes, and the local
encoders replace the 5\,mm radius draw of the full-mesh model by mesh-graph neighbours or add the signed-distance
stencil to it. The variants are defined in \cref{app:simjeb}.}
\label{tab:simjebgroups}
\centering\small
\begin{tabular}{@{}lccccc@{}}
\toprule
& \multicolumn{2}{c}{validation} & \multicolumn{2}{c}{test} & training \\
\cmidrule(lr){2-3}\cmidrule(lr){4-5}\cmidrule(lr){6-6}
group & $\sigma$ & $u$ & $\sigma$ & $u$ & $\sigma$ \\
\midrule
Sampled recipe (6) & 40.2--41.4 & 28.5--30.7 & 38.6--39.9 & 28.9--30.9 & 18.4--24.3 \\
Full-node GALE (6) & 40.6--41.4 & 28.8--31.2 & 39.0--40.3 & 30.2--32.4 & 21.6--23.0 \\
FLARE (1) & 39.7 & 31.9 & 38.5 & 33.1 & 20.7 \\
Denser surface encodings (6) & 41.1--44.2 & 30.3--35.2 & 39.5--40.6 & 30.5--33.6 & 22.0--22.5 \\
Radius pooling (4) & 34.2--35.4 & 26.6--27.8 & 32.1--32.8 & 24.3--26.2 & 18.0--18.7 \\
Local encoders (2) & 31.3--34.6 & 24.9--25.7 & 29.5--32.2 & 24.3--24.7 & 16.4--18.8 \\
\bottomrule

\end{tabular}
\end{table*}

For training, the 377 SimJEB designs are split into the 77 test designs of the first of the three official test splits,
59 validation designs and 241 training designs. To find the best model and training setting, an ablation study was
performed on the training designs. Its \RevSimjebVariants{} variants differ in the local geometry encoding, the
attention mechanism, the number of slices, the regularization or the training schedule. They are summarized in
\cref{tab:simjebgroups} and compared by their validation error. Changes of the regularization, the schedule and the
number of slices (128 to 512), and the replacement of the attention by FLARE \citep{puri2026flare}, were found not to be
effective in improving the accuracy, as they moved the validation stress error by less than 2 percentage points. Adding
information about the neighbourhood of each node, on the other hand, reduced the error most. The validation stress error
falls from 41\% with the sampled recipe, which is built from \pnm{} components and trains on 4,096 query nodes sampled from each design instead of all mesh nodes, to 34\% with
radius pooling of all mesh nodes and to 31\% with the signed-distance stencil, and the full mesh + SDF model reaches
29.5\% on the test designs. The models that take every mesh node as a query point, all variants except those of the
sampled recipe, are called full-node models. All \RevSimjebVariants{} variants are listed and defined in \cref{app:simjeb}.

\begin{figure}[!tb]
\centering
\includegraphics[width=\columnwidth]{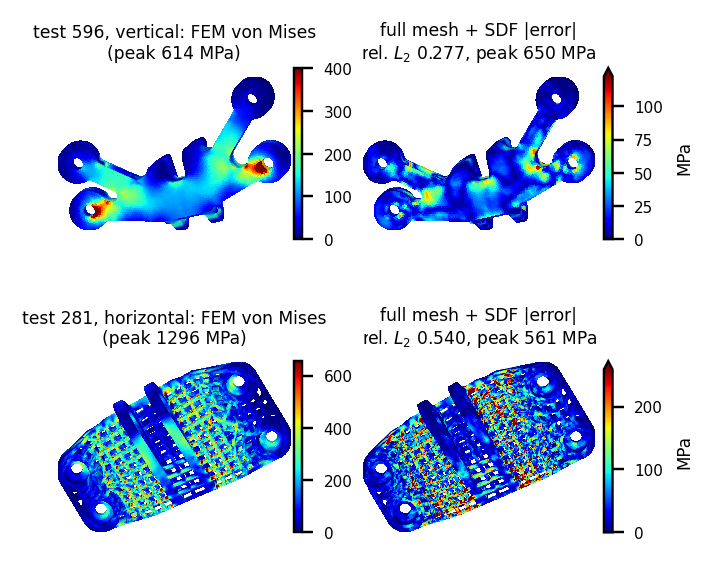}
\caption{Two SimJEB test designs, 596 under the vertical load (top) and 281 under the horizontal load (bottom). Left: von
Mises stress from the FE analysis (FEM in the panels), on a colour scale from 0 to the 99.5th percentile of the case.
Right: absolute error of the full mesh + SDF model trained on SimJEB, on a colour scale from 0 to 20\% of the FE peak
stress that saturates above. In the titles of the error panels, rel.\ $L_2$ is the relative $L_2$ error of the stress
as a fraction (0.277 is 27.7\%), and the peak is the maximum of the predicted stress, not of the error.}
\label{fig:simjebcontours}
\end{figure}

The addition of neighbourhood information was effective, but the accuracy still falls short of what is conventionally
expected from a surrogate. On the \RevPeakTestCases{} test cases, the peak von Mises stress of the best model is off by a
median of \RevPeakAbsMedian\%, and it is too low in \RevPeakTooLow\% of them (median signed error
\RevPeakSignedMedian\%). The peak lies within $\pm10$\% of the analysis for only \RevPeakWithinTen\% of the cases and
within $\pm20$\% for \RevPeakWithinTwenty\%. At the \RevPeakHighStressBinNodes{} sampled nodes of the validation and
test designs whose analysed
stress lies between \RevPeakHighStressBinLow{} and \RevPeakHighStressBinHigh\,MPa (median
\RevPeakHighStressBinMedian\,MPa), the stress is under-predicted by a median of \RevPeakHighStressSdf\%. Two test designs
are shown in \cref{fig:simjebcontours}. On design 596, the error stays local, around the interfaces and the stress
concentrations. On the lattice design 281, it covers the thin members, and the relative error is twice as large.

The error is attributed to two factors. The first lies in the dataset, which offers a limited number of training
designs. The training loss keeps falling while the validation loss levels off (\cref{fig:simjebcurves} in
\cref{app:simjeb}), and at epoch 100 the validation stress error is 1.9 times the error on the training designs. The second lies in
the model architecture, which learns the geometry from point clouds. Many SimJEB designs include thin members and
cavities, and the connectivity of the material has to be known to determine such a geometry correctly. Accordingly, the
error is largest in the ribbed designs and in members thinner than 3\,mm, which few training designs contain. The
signed-distance stencil was introduced for the second factor, since its values indicate where the material around a
node ends. Its gain on SimJEB is, however, about the same in designs with and without thin members (\cref{tab:thingain}
in \cref{app:deepjeb}), and the thin members still carry the largest errors. The number of training designs also
remains a limitation. Both factors are consistent with what is expected of an uncurated dataset, in which few designs of
widely different kinds have to cover the design space.

\section{Training on DeepJEB}
\label{sec:deepjeb}

For training, the DeepJEB designs keep the authors' latent split into 1,933 training and 205 test designs, of which 193
training designs are held out here for validation. The authors' test designs are drawn from the same latent
interpolation space as the training designs, so that this split is easier by construction than the SimJEB split,
whose designs were submitted by many engineers. Of the 205 test designs, 204 interpolate between two generation seeds
that are both seeds of training designs, and the remaining design has one such seed. All 193 validation designs
interpolate between two generation seeds that are both seeds of training designs. The 1,740 training designs use 262
generation seeds, with a median of 13 training designs per seed. The errors on DeepJEB are therefore interpolation
errors within the generated family, and a split by generation seed was not evaluated. Within the test designs, the
error grows as their generation seeds are less represented among the training designs (\cref{tab:seedsupport} in
\cref{app:deepjeb}).
With 1,740 training designs, DeepJEB has far more samples than SimJEB
and is therefore expected to resolve the first of the problems
observed on SimJEB. DeepJEB, however, contains almost no thin members, so that the advantage of the signed-distance
stencil may be diluted. To examine this, an ablation study on the geometric representation was performed, with four
models, namely the stock recipe and the three local encodings of \cref{sec:model}. The three encodings share one model
implementation, with the same size as on SimJEB apart from the encodings and the number of slices, and the stock recipe
uses the model of the
library with the same number of layers, width and number of heads and slices (\cref{sec:model}). The combinations and their results are summarized in \cref{tab:deepjebmain}.

\begin{table*}[!tb]
\caption{The four models trained on DeepJEB: mean relative $L_2$ error (\%) over the cases of each split (displacement
$u$, von Mises stress $\sigma$), median and 90th percentile of the per-case stress error on test, and errors on 200
training designs. The stock recipe was evaluated on the test designs only.}
\label{tab:deepjebmain}
\centering\small
\begin{tabular}{lcccccc}
\toprule
& \multicolumn{2}{c}{validation (772 cases)} & \multicolumn{2}{c}{test (820 cases)} & test $\sigma$ & training (800 cases) \\
model & $u$ & $\sigma$ & $u$ & $\sigma$ & median / P90 & $u$ / $\sigma$ \\
\midrule
Stock recipe & -- & -- & 3.6 & 8.3 & 6.7 / 15.1 & -- \\
Surface & 3.1 & 7.2 & 3.3 & 7.4 & 6.0 / 13.1 & 1.8 / 5.0 \\
Full mesh & 3.0 & 7.8 & 3.2 & 8.1 & 6.7 / 13.7 & 1.8 / 5.6 \\
Full mesh + SDF & \textbf{2.9} & \textbf{6.4} & \textbf{3.1} & \textbf{6.6} & 5.5 / 11.2 & 1.8 / 4.5 \\
\bottomrule

\end{tabular}
\end{table*}

It was found that the full mesh + SDF model is the most accurate in every validation and test column of
\cref{tab:deepjebmain}. Its test
stress error of 6.6\% is 12\% lower than that of the surface model and 18\% lower than that of the full-mesh model, its
control without the stencil, and it is lower than that of the control in 817 of the 820 test cases. This gain is about
twice the gain on SimJEB, where the stencil lowers the stress error by about 8\% in designs with and without thin members
alike (\cref{tab:thingain}). The stock recipe is the least accurate, mostly through a heavier tail of poorly predicted cases. It is notable
that the signed-distance stencil improves the results even though DeepJEB has almost no thin members. One possible
explanation is that the stencil carries implicit connectivity information, since it indicates where the material around
a node ends. This explanation was not tested.

\begin{figure*}[!tb]
\centering
\includegraphics[height=4.0cm]{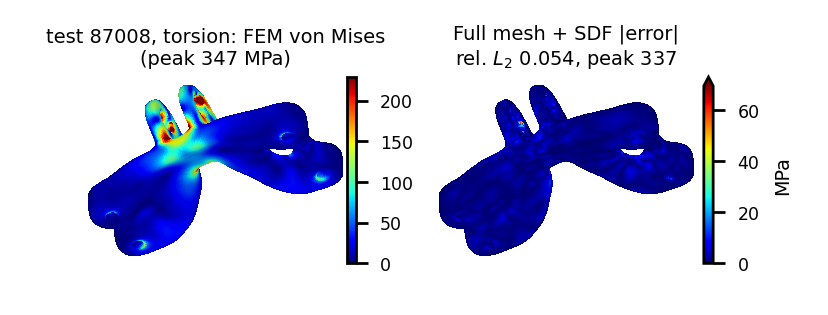}\hspace{5mm}
\includegraphics[height=5.4cm]{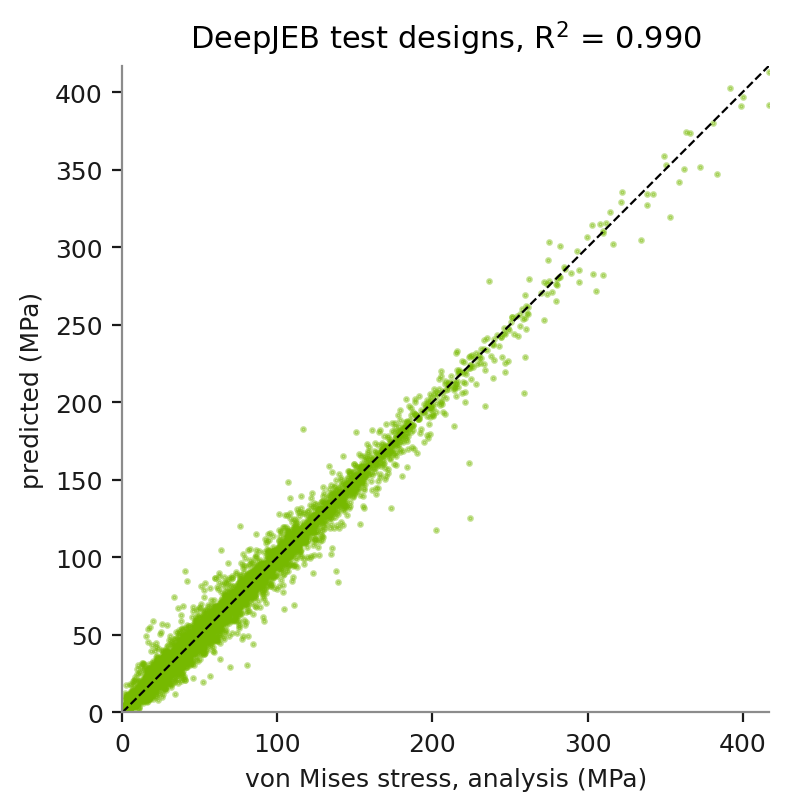}
\caption{Full mesh + SDF model on DeepJEB test designs. Left: von Mises stress from the FE analysis (FEM in the panel) and
absolute error for design 87008 under torsion, with the colour scales of \cref{fig:simjebcontours}. The relative $L_2$
error of 5.4\% is given as a fraction in the panel, and the peak of 337\,MPa in the title of the error panel is the
maximum of the predicted stress. Right: predicted against analysed stress at 20 sampled nodes of every test case.}
\label{fig:deepjebcase}
\end{figure*}

In peak stress (\cref{sec:metrics}), the full mesh + SDF model is off by a median of 3\% on the DeepJEB test
designs, within $\pm10$\% for 82\% of the cases and within $\pm20$\% for 94\%, and its median per-case stress $R^2$ is
0.99. A typical test design is shown in \cref{fig:deepjebcase}. The error is a small fraction of the stress and lies at
the concentrations, and the node-level parity follows the diagonal.

These results are consistent with how DeepJEB was prepared for machine learning (\cref{sec:data}). Its designs form one consistent
family, so that the test designs resemble the training designs, and the validation error is 1.4 times the training
error, against 1.9 times on SimJEB at epoch 100 of its 500-epoch schedule (\cref{sec:datasetdiff}). With the same
architecture, nearly the same model size and the training settings of each dataset (\cref{tab:recipes}), the stress
error on test is \RevDeepTestStress\% on the
well-curated dataset against \RevSimTestStress\% on the uncurated one. Trained on 241 randomly drawn DeepJEB designs, as many as
SimJEB has, the same model reaches a test stress error of \RevSubsetTestStress\%, so that most of the difference remains at an equal
number of designs (\cref{sec:curationassessment}).

\section{OOD detection and uncertainty quantification of the DeepJEB model on SimJEB}
\label{sec:ood}

The GeoTransolver model is accurate on the test designs of its own dataset. As stated in the introduction, however, a
key question of industrial engineering practice is whether a trained model can be used for designs outside its
training dataset, and how much confidence an engineer can place in its predictions. In this section, the
DeepJEB-trained model is the base model and SimJEB is its testbed. The model is applied to the SimJEB designs to test
its applicability, and two guardrails, OOD detection and UQ, are evaluated on them. No SimJEB design is used to train
the model or to fit the detectors and the MC-dropout calibration, although three settings of the detectors were chosen
with the SimJEB errors (\cref{sec:ood-detectors}), and one of the two conformal calibrations uses the SimJEB validation
designs for comparison (\cref{sec:ood-uq}). The designs that the two datasets have in common are identified first
(\cref{sec:ood-twins}) and serve as a litmus test. The accuracy of the model on the SimJEB geometries is then compared
on the near-twins and on the other designs (\cref{sec:ood-accuracy}), followed by the OOD detectors and their results (\cref{sec:ood-detectors}) and the uncertainty
(\cref{sec:ood-uq}).

\subsection{Intersection between SimJEB and DeepJEB}
\label{sec:ood-twins}

Before the model and the guardrails are judged on SimJEB, it has to be known which SimJEB designs the model has in
effect already seen. The two datasets share designs in two ways. By lineage, most SimJEB designs are generation seeds of
DeepJEB designs (\cref{sec:data}), so that the model has already seen smoothed variants of them. The 118 SimJEB designs
that are generation seeds of no DeepJEB training design, 29 of them test designs, are called unseen, and the SimJEB results of this and the next section are repeated
for them in \cref{app:lineage}.

By shape, some SimJEB designs lie as close to a DeepJEB training design as the least similar DeepJEB test designs do. No list of
such designs is provided with the datasets, so they were identified by comparing the geometries. Every SimJEB design was compared with each of the 1,740 DeepJEB training designs in the frame that both
datasets share, without alignment. The voxel intersection over union (IoU) of the solids on 3\,mm voxels was computed
first, and the symmetric Chamfer distance between the surface nodes was then computed for the ten training designs of
highest IoU. The training design of smallest Chamfer distance is taken as the nearest. The same search for the DeepJEB
test designs gives the reference for designs in distribution. The median DeepJEB test design lies 1.5\,mm (IoU 0.85)
from its nearest training design, and 95\% of them lie within 2.0\,mm (IoU of at least 0.77).

\begin{figure*}[!tb]
\centering
\includegraphics[width=0.9\textwidth]{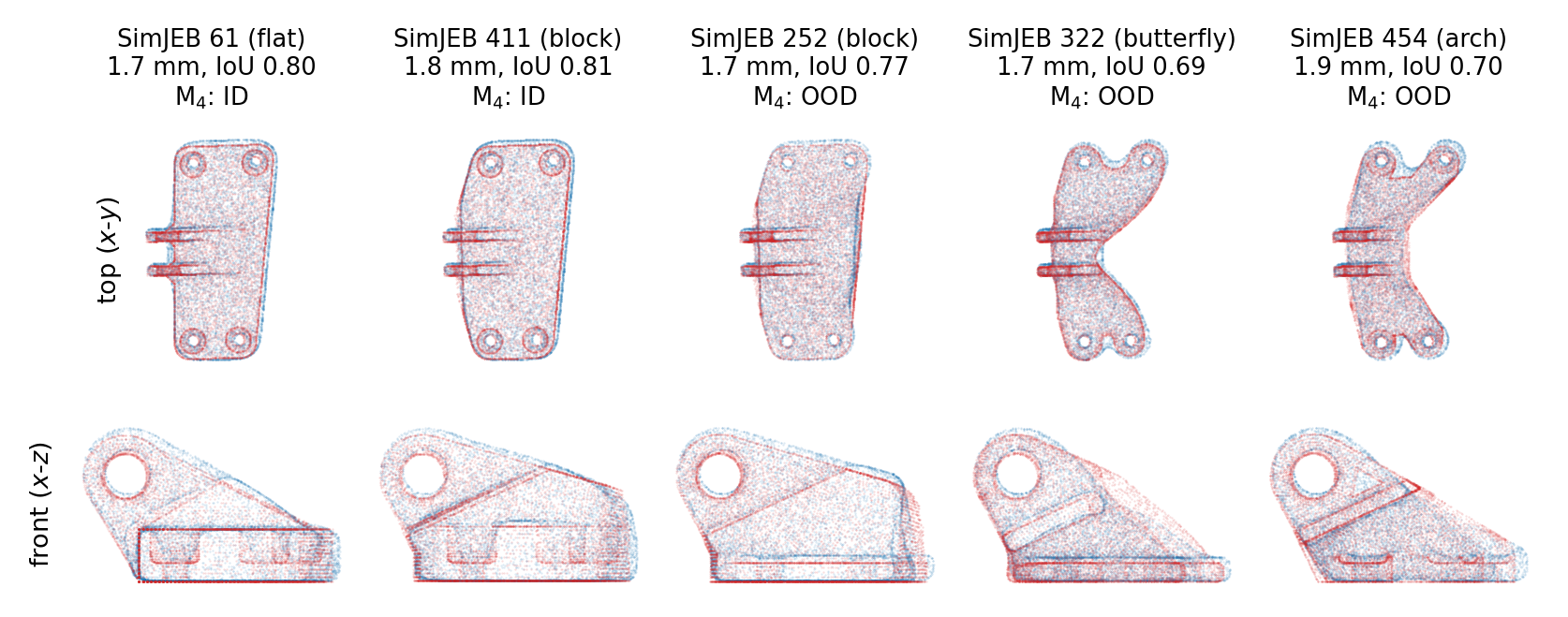}
\caption{Five of the 61 SimJEB near-twins (red), the closest of each category and the block design 411, overlaid on their
nearest DeepJEB training design (blue) in the frame both datasets share, seen from the top and the front, with the
Chamfer distance and the voxel IoU of each pair and the verdict of the block-4 latent Mahalanobis distance (M$_4$,
\cref{sec:ood-detectors}).}
\label{fig:twins}
\end{figure*}

No SimJEB design is as close to a DeepJEB training design as the median DeepJEB test design is, and only five lie
within the 95\% band. A SimJEB design is therefore called a near-twin when it lies within the range of the DeepJEB test
designs, that is, when its Chamfer distance is at most the largest (2.6\,mm) and its IoU at least the smallest (0.68)
that any DeepJEB test design has to its nearest training design. By this criterion, 61 of the 377 SimJEB designs (16\%)
are near-twins, of which 29 are flat, 21 block, 6 butterfly and 5 arch designs. With the 99th, 97.5th and 95th
percentile of the DeepJEB test pairs as limits instead of their range, 14, 10 and 5 near-twins remain. How the errors of
the near-twins and the verdicts of the detectors change with the criterion is stated in \cref{sec:ood-accuracy,sec:ood-detectors}
and given in full in \cref{app:twinsensitivity}. Five of the 61 near-twins are overlaid on their nearest DeepJEB
training designs in \cref{fig:twins}. The rib layouts and the clevis positions coincide, and the DeepJEB envelopes are a
little taller. Of the 61 near-twins, 57 are generation seeds of DeepJEB training designs, so that the near-twins are
largely the SimJEB designs from which DeepJEB was generated.

The near-twins serve as a litmus test in the rest of this section. Their shapes lie within the range of the DeepJEB
test designs, so that they test whether a resemblance in shape is enough for the model to predict a design as
accurately as a DeepJEB test design (\cref{sec:ood-accuracy}) and for the detectors to accept it
(\cref{sec:ood-detectors}).

\subsection{Accuracy of the DeepJEB-trained model on SimJEB geometries}
\label{sec:ood-accuracy}

\begin{figure}[!tb]
\centering
\includegraphics[width=\columnwidth]{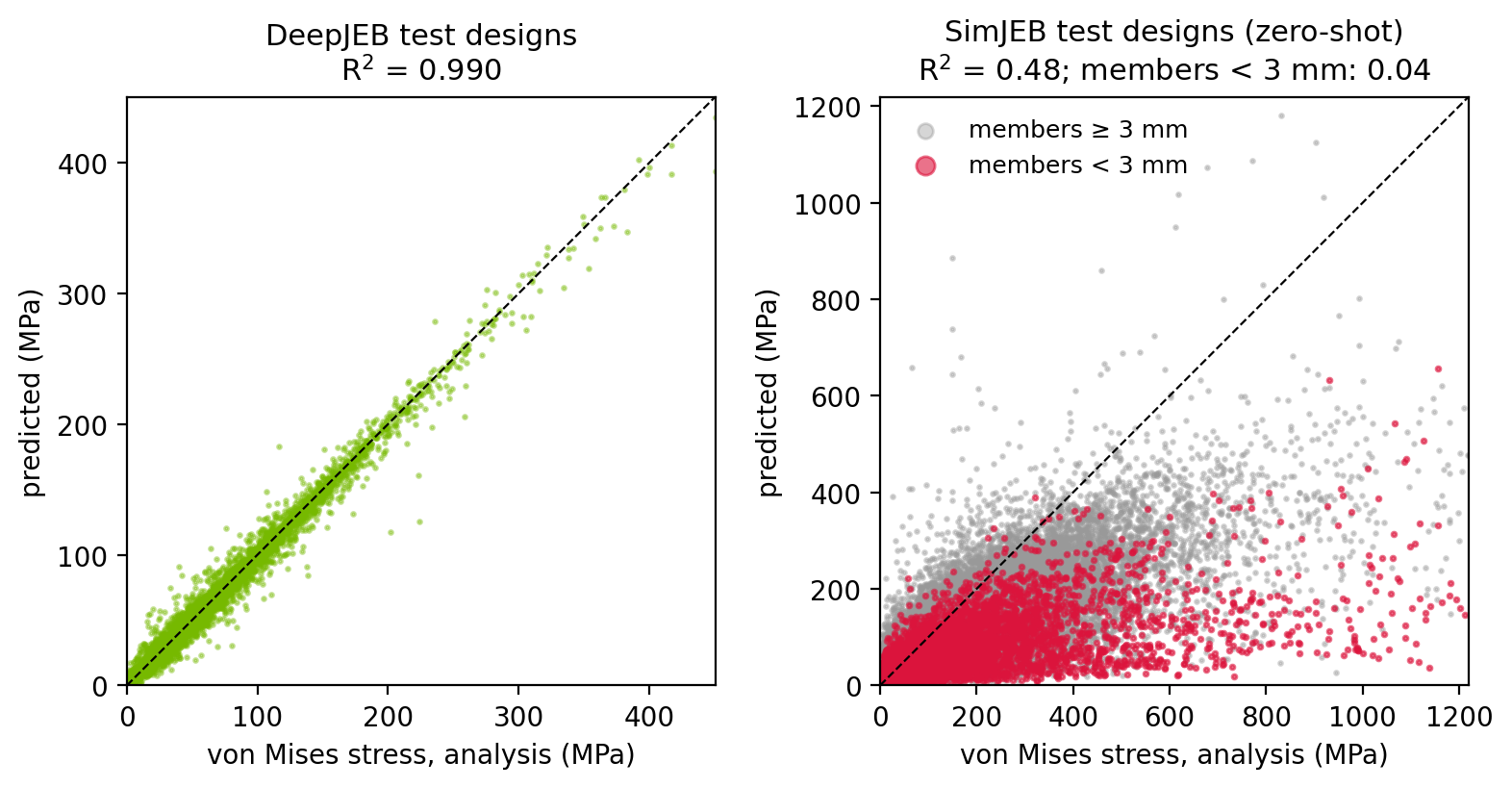}
\caption{Full mesh + SDF model trained on DeepJEB: predicted against analysed von Mises stress at 20 sampled nodes of
every case of the DeepJEB test designs (left) and at 400 of every case of the SimJEB test designs without adaptation
(right, zero-shot in the panel), with the nodes in members thinner than 3\,mm in red. The titles give the $R^2$ over
the drawn nodes and, on the right, over the red ones, and the axes end at the 99.9th percentile of the drawn stresses.}
\label{fig:zeroshotparity}
\end{figure}

To know which errors the guardrails have to report, the DeepJEB models are first applied to the SimJEB designs without
adaptation. Their test stress errors are 5.5 to 5.8 times those on DeepJEB.
The test stress error is 38.3\% for the full mesh + SDF model, 41.0\% for the surface model, 44.4\% for the full-mesh
model and 45.3\% for the stock recipe (\cref{tab:zeroshot} in \cref{app:deepjeb}), and every encoding errs more than
when it is trained on SimJEB alone (29.5\% for the full mesh + SDF model). Where the error arises is shown in
\cref{fig:zeroshotparity} at sampled nodes of every test case. Over these nodes, the node-level parity that
follows the diagonal on DeepJEB test designs ($R^2$ 0.99) scatters on SimJEB test designs ($R^2$ 0.48), and for the 5\%
of the nodes in members thinner than 3\,mm, the stress is mostly under-predicted ($R^2$ 0.04).

The model predicts the 61 near-twins better than the other 316 SimJEB designs, with a mean stress error of 26.5\%
against 42.1\%, but still with about four times the error of the DeepJEB test designs, and stricter near-twin criteria
give
similar errors (25--26\%, \cref{app:twinsensitivity}). Since the shapes of the near-twins lie within the range of the
DeepJEB test designs, the remaining error may come from the differences between the analyses of the two datasets as well
as from the remaining differences in shape, and the two were not separated (\cref{sec:datasetdiff}). When the test
designs are split by lineage instead, the stress error is 42.1\% on the unseen ones, against 36.0\% on those that are
generation seeds of DeepJEB training designs (\cref{tab:lineageerrors}). The model is least accurate on shapes it has not seen, and the guardrails have
to report this.

\begin{table*}[!tb]
\caption{The five OOD detectors. The latents are the node means of the features of the model, computed for the vertical
load.}
\label{tab:detectors}
\centering\small
\begin{tabular}{@{}>{\raggedright\arraybackslash}p{3.3cm}>{\raggedright\arraybackslash}p{9.4cm}>{\raggedright\arraybackslash}p{3.4cm}@{}}
\toprule
detector & what it measures & implementation \\
\midrule
geometry guardrail & density of 22 global shape descriptors of the surface mesh under a Gaussian model, as a percentile
among the training designs & \pnm{} \\
embedded guard & mean chord between the unit-length geometry-encoder latent and its 10 nearest training latents & \pnm{} \\
latent Mahalanobis distance & squared Mahalanobis distance of the latent after a block from the training latents, with
the Ledoit--Wolf covariance \citep{ledoit2004} & this work \\
one-class SVM & distance to the boundary of the whitened training latents under a radial basis function (RBF) kernel &
this work (scikit-learn \citep{pedregosa2011sklearn}) \\
variational GP & predictive variance of a sparse variational GP regression of the log peak stress on the latent & \pnm{} \\
\bottomrule
\end{tabular}
\end{table*}

\subsection{Out-of-distribution detectors}
\label{sec:ood-detectors}

An OOD detector screens a new design before its prediction is used and should flag the designs on which the surrogate
cannot be trusted. Five detectors that work on different representations of a design are compared. They are listed in
\cref{tab:detectors}. All are fitted on the DeepJEB training designs only, and no
SimJEB design is used to fit them. The three settings that were chosen with the SimJEB errors are named below. Two of
the detectors work on the geometry and on the geometry encoder of the model and were taken from \pnm{}. Two work on the features of the model after an intermediate block and are implemented in this work. The
fifth is the variational GP head of \pnm{}, which is fitted to the same features after training. The thresholds of the
latent scores are the 99th percentile of 398 held-out DeepJEB designs, so that 1\% of those are flagged by construction.
The two \pnm{} guards use the default thresholds of that version. The formulations are given in \cref{app:detectors}.

\begin{figure}[!tb]
\centering
\includegraphics[width=\columnwidth]{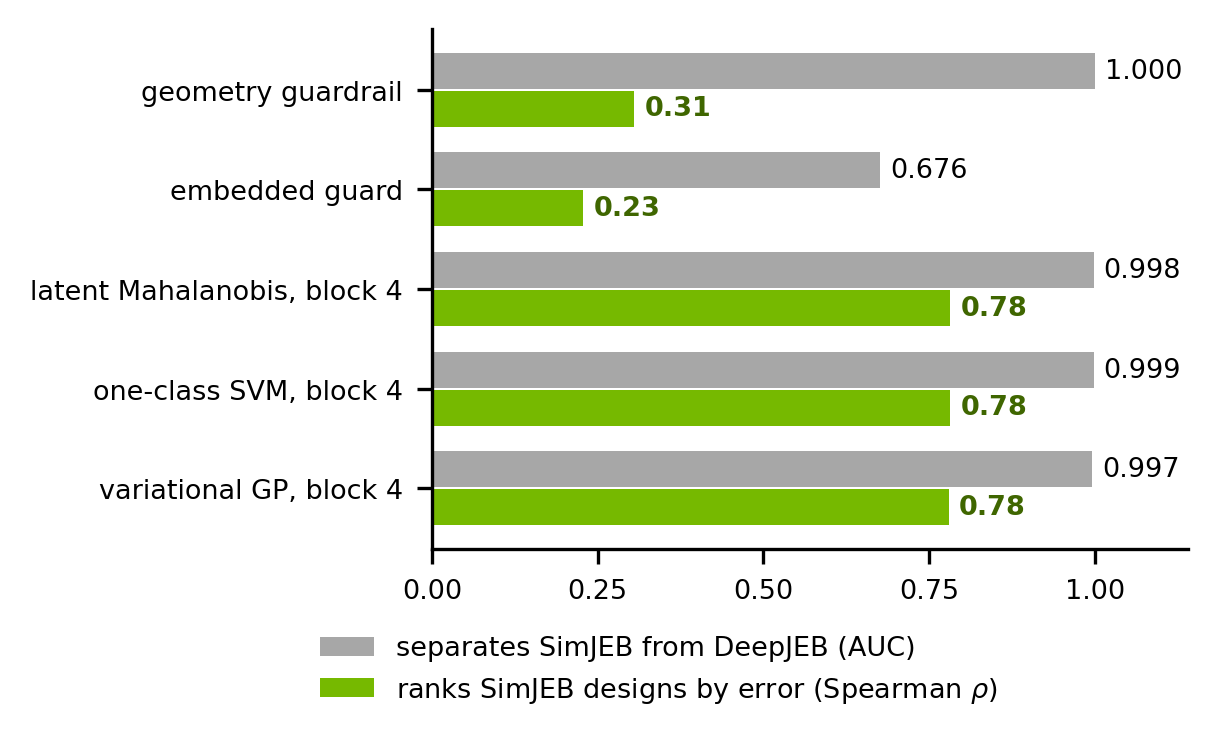}
\caption{Separation of the 377 SimJEB designs from the 398 held-out DeepJEB designs (AUC) and ranking of the SimJEB designs
by their stress error (Spearman $\rho$) for the five detectors, on the full mesh + SDF model. Every detector is shown on
its own representation (\cref{tab:detectors}). The one-class SVM uses $\gamma = 0.1/p$, where $p$ is the latent
dimension, and the variational GP whitened inputs, both chosen by the ranking of the SimJEB errors.}
\label{fig:detectors}
\end{figure}

A detector is useful when it separates the SimJEB designs from the DeepJEB designs and also ranks them by their
prediction error, so that the designs it flags are those that are predicted badly. The detectors are compared on both
measures of \cref{sec:metrics} in \cref{fig:detectors}, by the AUC of the SimJEB designs
against the held-out DeepJEB designs and by the Spearman correlation of the score with the stress error. The geometry
guardrail flags every SimJEB design (AUC 1.000), but its score hardly ranks them by error ($\rho$ 0.31). Most of the
separation comes from size and position, above all from the bounding-box height, which lies 17 standard deviations below
that of DeepJEB (62.5 against $65.01 \pm 0.15$\,mm). Through vertex averages, the descriptors also respond to how the
surface is meshed (\cref{app:guardrail}). The embedded guard misses most of the shift (AUC 0.676) and accepts 371 of the
377 SimJEB designs. The latent Mahalanobis distance after the fourth of the eight blocks, called the block-4 distance in
the following, separates the families (AUC 0.998) and ranks the designs by error ($\rho$ 0.78). The eight SimJEB designs
it accepts have a mean stress error of 23\% against 40\% for the others, and their error is still about 3.5 times the
6.6\% of the DeepJEB test designs (\cref{sec:ood-accuracy}). At the geometry encoder, the same distance separates less and ranks worse (AUC 0.979, $\rho$
0.39). After block 1 it separates the two datasets completely (AUC 1.000), and after blocks 4 and 8 almost completely
(0.998 and 0.997). After blocks 4 and 8 it also ranks the designs better than after block 1 or at the geometry encoder
($\rho$ 0.78 and 0.74 against 0.60 and 0.39, \cref{tab:latentlayers} in \cref{app:detectors}). An intermediate or late
block is therefore preferable. The order of blocks 4 and 8 is not consistent across the models
(\cref{tab:latentencodings}), and block 4 is used for the verdicts of the full mesh + SDF model, where it accepts 8
SimJEB designs against 26 for block 8. Only the geometry encoder and three blocks of one training run of each model were
examined.

The depth of the latent was chosen among the geometry encoder and blocks 1, 4 and 8 by the ranking of the SimJEB stress
errors, whereas the detectors themselves are fitted on DeepJEB designs only. The choice was therefore checked in two
ways (\cref{tab:layerselection} in \cref{app:detectors}). Chosen on the 241 SimJEB training designs alone, the selection
picks block 4, and on the other 136 designs blocks 4 and 8 rank equally ($\rho$ 0.80), so that no inflation by the
selection is seen on them. These designs come from the same challenge as the 241 training designs and are not an
independent sample. Chosen on the held-out DeepJEB designs without any SimJEB error, the selection also excludes the
encoder and block 1 and does not separate blocks 4 and 8. The kernel width of the one-class SVM and the whitening of the
inputs of the variational GP, which are described below, were chosen by the same ranking, and no such check was made for
them. After block 4, the kernel width does not change the ranking. The ranking of the block-4 distance hardly depends on
how the covariance is estimated, although the number of accepted SimJEB designs does, and it needs the whitening of the
latents, including their directions of small variance (\cref{tab:mahasensitivity} in \cref{app:detectors}).

The false positives and false negatives of the detectors, as defined in \cref{sec:metrics}, are counted in
\cref{tab:twins}. Two references for designs in distribution are used, the held-out DeepJEB designs and the SimJEB
near-twins of \cref{sec:ood-twins}. On the held-out DeepJEB designs, the false-positive rate is at most 1\% for every
detector, by construction for the latent scores. On the near-twins, the detectors differ widely. The geometry guardrail
flags all 61, a false-positive rate of 100\% with respect to the shape, because the envelopes of the two datasets differ. The embedded guard has no
false positives on the near-twins, but it accepts 310 of the other 316 SimJEB designs as well, so that 98\% of the
designs that are not near-twins become false negatives. The latent Mahalanobis distance at the geometry encoder lies in
between, with 21 false positives among the near-twins and 91 false negatives among the other designs.

These counts refer to the shape and not to the accuracy. The best-predicted near-twin has a stress error of 19.4\%, and
the near-twins have 26.5\% on average, against 6.6\% on average and 10.6\% at the 90th percentile of the DeepJEB test designs, with the error of a design taken as the mean over its four load cases in both
datasets. Only one of the 205 DeepJEB test designs is predicted worse than the best near-twin (23.7\%, the next 16.9\%),
and no SimJEB design is predicted better than 19.4\%. A flagged near-twin is therefore a false positive with respect to
the shape, and not a design whose prediction would have been as accurate as that of a DeepJEB design.

\begin{table}[!htb]
\caption{Errors of the OOD detectors with respect to the shape, with a flagged design counted as a positive: false
positives among the held-out DeepJEB designs and among the SimJEB near-twins, false negatives among the other SimJEB
designs (accepted although not near-twins), and the mean stress error (\%, mean over the four load cases) of the SimJEB
designs that each detector accepts. OC-SVM: one-class SVM ($\gamma = 1/p$ with the latent dimension $p$, $\nu = 0.05$).}
\label{tab:twins}
\centering\footnotesize
\setlength\tabcolsep{2.5pt}
\begin{tabular}{@{}lcccc@{}}
\toprule
& \multicolumn{2}{c}{false positives} & false neg. & $\sigma$ err. \\
\cmidrule(lr){2-3}\cmidrule(lr){4-4}\cmidrule(lr){5-5}
detector & DeepJEB & near-twins & SimJEB & accepted \\
\midrule
geom.\ guardrail & 2 / 398 & 61 / 61 & 0 / 316 & -- \\
embedded guard & 0 / 398 & 0 / 61 & 310 / 316 & 39.4 \\
Mahal., encoder & 4 / 398 & 21 / 61 & 91 / 316 & 35.1 \\
Mahal., block 4 & 4 / 398 & 54 / 61 & 1 / 316 & 23.0 \\
OC-SVM, block 4 & 4 / 398 & 54 / 61 & 0 / 316 & 22.5 \\
\bottomrule
 
\end{tabular}
\end{table}

The block-4 distance and the one-class SVM at the same depth have the opposite profile. They accept almost no design
that is not a near-twin, one for the block-4 distance (design 493) and none for the one-class SVM, but they
flag 54 of the 61 near-twins, a false-positive rate of 89\% on the near-twins. The seven near-twins they accept are predicted with
a mean stress error of 22.5\% (20.2--24.5\%), and the 54 flagged near-twins with 27.0\% on average and up to 66.0\%. The
eight SimJEB designs that the block-4 distance accepts, these seven and design 493, have stress errors between 20.2\%
and 26.4\%. With the threshold set on the 193 DeepJEB validation designs alone instead of the 398 held-out designs,
seven designs are accepted, and design 493 is flagged. The threshold, set on held-out DeepJEB designs, requires a design
to lie as close to the training latents as 99\% of the held-out DeepJEB designs do, and a resemblance in shape to a
training design ensures neither this nor an accurate prediction (\cref{sec:ood-accuracy}). This profile depends on the
near-twin criterion. With the limits of the 95th percentile, the block-4 distance flags 3 of the 5 near-twins and
accepts 6 of the other 372 designs, whereas the geometry guardrail still flags every near-twin and the embedded guard
none (\cref{app:twinsensitivity}). On the unseen SimJEB designs, the block-4 distance still separates the datasets (AUC
1.000) and ranks the designs by error less well than on the other designs ($\rho$ 0.67 against 0.81,
\cref{tab:lineagedet} in \cref{app:lineage}).

\begin{figure}[!tb]
\centering
\includegraphics[width=0.85\columnwidth]{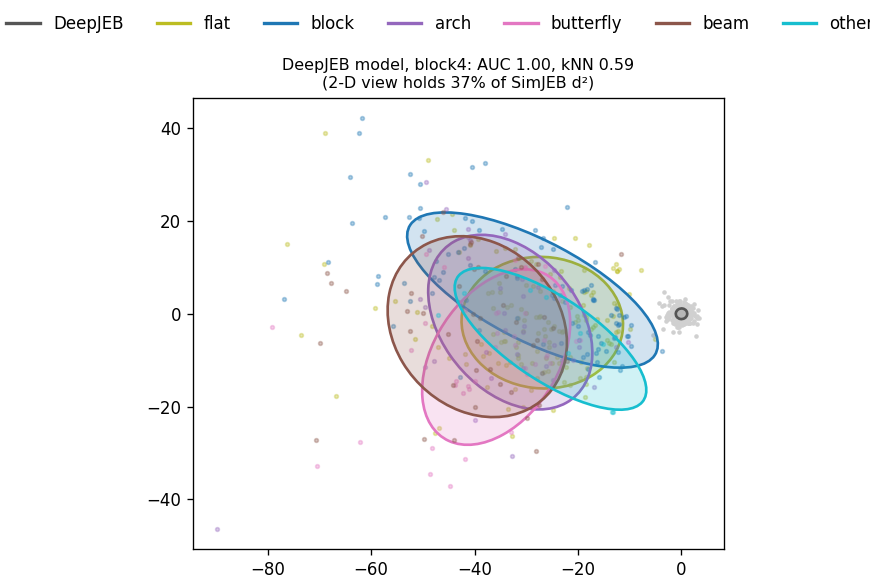}
\caption{Latents after block 4 of the full mesh + SDF model, whitened with the covariance of the DeepJEB training
designs, for the 600 DeepJEB reference and 398 held-out designs (grey, near the origin) and the SimJEB designs by
category. Each ellipse holds 68\%
of a Gaussian (1.51 standard deviations) fitted to the innermost 95\% of the points of its group. The axes are whitened
coordinates in the plane that holds the largest share (37\%) of the squared SimJEB distance. The title gives the AUC
rounded to two decimals (0.998) and the category agreement of the five nearest SimJEB neighbours (kNN,
\cref{tab:latentlayers}).}
\label{fig:latent}
\end{figure}

Other scores on the same latents agree with the block-4 distance rather than improve on it, once their settings are
chosen by the same ranking of the SimJEB errors (\cref{app:detectors}). The one-class SVM gives the same ranking (AUC
0.999, $\rho$ 0.78). With the default width, its score saturates for 14\% of the SimJEB designs after block 4, but the
ranking there is the same for both widths ($\rho$ 0.78). The variance of the variational GP matches the block-4 distance
once its inputs are whitened (AUC 0.997, $\rho$ 0.78) and ranks worse on standardized inputs ($\rho$ 0.69), because its
axis-aligned kernel ignores the correlations between features (\cref{tab:vgp}). The nearest-neighbour score of the
embedded guard, applied to the features after block 4, separates and ranks the designs less well than the block-4
distance on unit-length latents (AUC 0.975, $\rho$ 0.72, with 67 SimJEB designs accepted against 8) and as well on
whitened latents (\cref{tab:knndensity}). With the same reference designs, the AUC of the nearest-neighbour score on
unit-length latents is 0.649 at the geometry encoder and 0.972--0.999 after the blocks, whereas on the encoder latent
the Mahalanobis distance and the nearest-neighbour score on whitened latents reach 0.979 and 0.992. The weak separation
of the embedded guard thus belongs to the combination of its unit-length score with the encoder latent, and not to the
nearest-neighbour score or to the encoder latent alone. \Cref{fig:latent} illustrates why a distance in the latent space separates the datasets. In the whitened
latent space after block 4, the DeepJEB designs fill a small region around the origin, and every SimJEB category lies
outside it.

In summary, the geometry guardrail is an inexpensive screen for a new design family. Since its descriptors respond to the
envelope and to the surface mesh, its verdicts on individual designs can be read as statements about the designs only
when the datasets are prepared in one convention. The features of the model itself rank the designs by their
prediction error, but an accepted design is not thereby shown to be predicted accurately (\cref{sec:thresholds}).

\begin{table*}[!tb]
\caption{MC-dropout uncertainty of the three DeepJEB models (dropout fine-tunes, 20 stochastic passes), evaluated on 48
DeepJEB validation designs and on the 136 SimJEB validation and test designs: calibration factor $k$,
stress error of the MC mean (\%) and relative predicted standard deviation (\%) on DeepJEB validation / SimJEB, coverage of
the calibrated 95\% band on the SimJEB stress nodes, counted over the sampled nodes of all cases, and Spearman correlation
of $\hat\sigma$ with the error over the nodes and over the SimJEB cases. $\hat\sigma$: predicted standard deviation of
the stress. For the three models with a fixed rate at the attention outputs and for the surface and full-mesh models
with concrete dropout, the checkpoint after 9 epochs of the fine-tune was evaluated.}
\label{tab:uqcompare}
\centering\small
\begin{tabular}{@{}llcccccc@{}}
\toprule
model & dropout & $k$ & $\sigma$ error & relative $\hat\sigma$ & coverage & node $\rho$ & case $\rho$ \\
\midrule
Surface & 0.1, attention & 2.42 & 6.6 / 42.1 & 2.7 / 5.0 & 53\% & 0.44 & $-$0.24 \\
Full mesh & 0.1, attention & 2.41 & 7.2 / 45.1 & 2.9 / 4.4 & 47\% & 0.43 & $-$0.38 \\
Full mesh + SDF & 0.1, attention & 2.24 & 5.9 / 39.2 & 2.6 / 4.4 & 50\% & 0.46 & $-$0.13 \\
\midrule
Surface & 0.1, every layer & 1.05 & 17.7 / 44.5 & 19.2 / 17.8 & 67\% & 0.40 & $-$0.76 \\
Full mesh & 0.1, every layer & 1.05 & 18.9 / 47.5 & 19.8 / 15.6 & 60\% & 0.40 & $-$0.80 \\
Full mesh + SDF & 0.1, every layer & 1.00 & 17.2 / 43.0 & 19.7 / 18.3 & 68\% & 0.42 & $-$0.74 \\
\midrule
Surface & concrete & 4.25 & 6.6 / 42.6 & 1.6 / 2.8 & 52\% & 0.44 & $-$0.30 \\
Full mesh & concrete & 4.40 & 7.3 / 45.6 & 1.6 / 2.5 & 47\% & 0.43 & $-$0.45 \\
Full mesh + SDF & concrete & 3.78 & 5.9 / 39.4 & 1.6 / 2.7 & 51\% & 0.45 & $-$0.25 \\
\bottomrule

\end{tabular}
\end{table*}

\subsection{Uncertainty quantification with MC dropout and conformal prediction}
\label{sec:ood-uq}

Whereas an OOD detector judges a design as a whole, the uncertainty should show where within a design and by how much a
prediction may be wrong. To estimate it, each of the three DeepJEB models was fine-tuned with dropout for up to 10
epochs, and predictions were made with 20 stochastic passes (MC dropout). Three placements of the dropout were
compared. The first is concrete dropout \citep{gal2017concrete}, in which the dropout rates are learned, at the sites
that \pnm{}'s GeoTransolver provides. The second and the third use a fixed rate of 0.1, at the eight attention outputs
or before every linear layer. The uncertainty was evaluated on 48 of the 193 DeepJEB validation designs, drawn at random
once without replacement (192 cases), and on all 59 validation and 77 test designs of SimJEB (544 cases). The same
designs were used for every model. The predicted standard deviation $\hat\sigma$ is scaled by a factor $k$ such that
95\% of the sampled stress nodes of these 48 DeepJEB designs (a random sample of at most 20,000 nodes per case) lie
within $1.96\,k\hat\sigma$. The factor is fitted and reported on the same designs, so that the DeepJEB coverage of 95\%
holds by construction. The results are given in \cref{tab:uqcompare}. On SimJEB, the band
covers only 47--53\% of the stress nodes for every encoding with concrete dropout or with the fixed rate at the attention outputs. Dropout before
every layer raises the coverage to 60--68\%, but only by raising the stress error on DeepJEB about threefold
(17.2--18.9\% against 5.9--7.3\%).

\begin{figure}[!tb]
\centering
\includegraphics[width=\columnwidth]{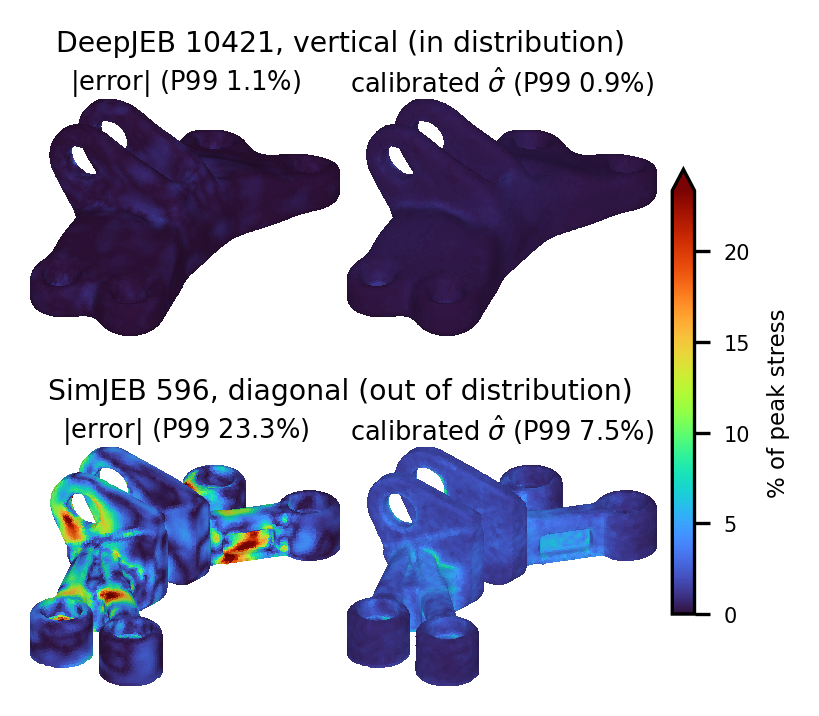}
\caption{Absolute stress error (left) and calibrated MC-dropout $\hat\sigma$ (right) of the full mesh + SDF model with
concrete dropout, in \% of the peak analysis stress, on a DeepJEB validation design in distribution (top) and on a SimJEB
design out of distribution (bottom). All four maps share one colour scale, and the titles give the 99th percentile of
each map (P99).}
\label{fig:uqmaps}
\end{figure}

Two cases of the concrete-dropout full mesh + SDF model are shown in \cref{fig:uqmaps}, one in distribution (a DeepJEB
validation design) and one out of distribution (a SimJEB design). All four maps are drawn on one colour scale. On the
DeepJEB design, the calibrated $\hat\sigma$ is of the same size as the error, and the 99th percentile over the nodes of
either map is about 1\% of the peak stress. On the SimJEB design, both maps light up at the same members, so that
$\hat\sigma$ still shows where to check, but the 99th percentile of the error is 23\% of the peak stress while that of
$\hat\sigma$ is only 7.5\%. The same holds over the 136 SimJEB validation and test designs (\cref{tab:uqcompare}). Within a design, $\hat\sigma$ is large where the error is large (node-level $\rho$ 0.40--0.46), but across
designs, $\hat\sigma$ does not rank the error, as its case-level correlation is negative.

Split conformal prediction \citep{papadopoulos2002icm,lei2018conformal} was evaluated as a distribution-free
alternative, on the relative stress error of a case. Two nonconformity scores were used, the error of the deterministic prediction itself
(plain) and the error of the MC mean divided by the relative $\hat\sigma$ of the case (normalized). The bound is a
single number per case that limits the relative $L_2$ error of the whole stress field. It is not a band on the nodal
values, and it does not state where in a design the error is. The band of \cref{tab:uqcompare} is the nodewise
counterpart. It is calibrated with one factor on the pooled nodes, and its coverage is counted over nodes and not over
fields. The 95\% bound is the
$\lceil (n+1)\,0.95\rceil$-th smallest score of $n$ calibration cases. The results for the full mesh + SDF model are given
in \cref{tab:conformal}. Calibrated on the DeepJEB validation cases, the plain bound is an error of 10.8\% for concrete
dropout and for the fixed rate at the attention outputs, and it covers none of the SimJEB validation and test cases,
whose mean error is 39\%. With dropout before every layer, the bound is 26.0\% and covers 6\% of them. The normalized
bound fails in the same way, with a coverage of at most 1\%. Calibrated on the SimJEB validation cases instead, both bounds cover 97--99\% of the SimJEB test
cases, but the plain bound is then an error of 73--78\%, and the normalized bound is 121--160\% on average.

The four loads of a design are not independent cases, whereas split conformal prediction requires exchangeable
calibration and test cases. The intraclass correlation of the logarithm of the plain score over the four loads of a
design is 0.76--0.83 for concrete dropout and for the fixed rate at the attention outputs, and 0.56--0.73 for dropout
before every layer (\cref{tab:conformalicc} in \cref{app:conformal}). The calibration was therefore repeated by design,
with the largest score over the four loads as the score of a design, so that a design is covered only when all four of
its cases are within the bound (\cref{tab:conformaldesign}). Calibrated on the 48 DeepJEB designs, the plain bound is
21--29\% and covers at most one of the 136 SimJEB designs. Calibrated on the 59 SimJEB validation designs, it is
78--82\% and covers 76 of the 77 test designs. In both forms of the calibration, the observed coverage is thus close to
the nominal level when the calibration designs come from the target family, but the bounds are then too wide to be
informative, and bounds calibrated on the training family do not transfer to the new family. This agrees with
\citet{gopakumar2026conformal}, who name the exchangeability between the calibration and the prediction regime, and not
the similarity to the training data, as the key requirement. The other two encodings behave in the same way. Calibrated
on DeepJEB, their case-level coverage is 0--29\% for the plain bound and 0--4\% for the normalized bound, the largest
value being that of the full-mesh model with dropout before every layer, and calibrated on SimJEB it is 97--99\%.
Conformal bands on the nodal values, which cover each node of a grid shared by the calibration and the test fields with
the nominal probability \citep{gopakumar2026conformal} or a prescribed share of the nodes of a field with a prescribed
probability \citep{ma2024uqno}, were not evaluated.

\begin{table}[!tb]
\caption{Split conformal 95\% bounds on the per-case relative stress error of the full mesh + SDF model, calibrated on
192 DeepJEB validation cases (48 designs with four loads each) and evaluated on 544 SimJEB validation and test cases
(136 designs), or calibrated on 236 SimJEB validation cases (59 designs) and evaluated on 308 SimJEB test cases (77
designs): plain bound
(\%) and its coverage, mean normalized bound (\%) and its coverage.}
\label{tab:conformal}
\centering\footnotesize
\setlength\tabcolsep{2.5pt}
\begin{tabular}{@{}llcccc@{}}
\toprule
& & \multicolumn{2}{c}{plain} & \multicolumn{2}{c}{normalized} \\
\cmidrule(lr){3-4}\cmidrule(lr){5-6}
dropout & calibration & bound & cover. & bound & cover. \\
\midrule
0.1, attention & DeepJEB val. & 10.8 & 0\% & 15.8 & 0\% \\
 & SimJEB val. & 77.8 & 98\% & 121.2 & 98\% \\
\midrule
0.1, every layer & DeepJEB val. & 26.0 & 6\% & 20.9 & 1\% \\
 & SimJEB val. & 72.8 & 97\% & 160.1 & 99\% \\
\midrule
concrete & DeepJEB val. & 10.8 & 0\% & 16.5 & 0\% \\
 & SimJEB val. & 78.0 & 98\% & 126.1 & 98\% \\
\bottomrule
 
\end{tabular}
\end{table}

The OOD verdicts and the calibration agree in direction, since the ratio of the error to $\hat\sigma$ is largest for the
designs that the detector flags (\cref{tab:oodxuq}). An in-distribution verdict, however, does not make the uncertainty
calibrated. In \cref{tab:oodxuq}, the ratio of the stress error to the calibrated $\hat\sigma$ is compared by design
group for the concrete-dropout full mesh + SDF model. On the 48 DeepJEB validation designs, on which the factor $k$ was
fitted, the median ratio is 0.91. On the SimJEB designs that the block-4 distance flags, it is 3.5, and every one of
them is over-confident. On the four SimJEB validation and test designs that it accepts, it is 2.3, again with every
design over-confident. An accepted SimJEB design is among the closest to DeepJEB, but the error of these designs is
still about four times the error on the 48 DeepJEB validation designs of the same table (22.8\% against 5.9\%) and more
than twice their calibrated uncertainty. Outside the training family, the MC-dropout uncertainty is
two to four times too small, even for designs that the block-4 distance accepts.

\begin{table}[!htb]
\caption{Ratio of the stress error to the calibrated $\hat\sigma$ (relative stress error of the MC mean over relative
$\hat\sigma$, mean over the four loads of a design) by design group, concrete-dropout full mesh + SDF model: number of
designs, median ratio over the designs, share of the designs with a ratio above 1, and mean stress error over the cases
of the group. SimJEB validation and test designs, split by the verdict of the latent Mahalanobis distance after block
4 (block-4 distance).}
\label{tab:oodxuq}
\centering\footnotesize
\setlength\tabcolsep{3pt}
\begin{tabular}{@{}lcccc@{}}
\toprule
& & median & share over- & stress \\
designs & $n$ & ratio & confident & error (\%) \\
\midrule
DeepJEB validation & 48 & 0.91 & 42\% & 5.9 \\
SimJEB, flagged OOD & 132 & 3.5 & 100\% & 39.9 \\
SimJEB, accepted & 4 & 2.3 & 100\% & 22.8 \\
\bottomrule

\end{tabular}
\end{table}

\begin{table*}[!tb]
\begin{minipage}[t]{0.62\textwidth}
\caption{SimJEB errors of the DeepJEB models before and after adaptation with rank-16 adapters: displacement / stress
relative $L_2$ error (\%) on the validation (59 designs) and test designs (77 designs), four loads each, and the median
per-case stress $R^2$ on test.}
\label{tab:lora}
\centering\small
\begin{tabular}{llccc}
\toprule
& & validation & test & test \\
model & & $u$ / $\sigma$ & $u$ / $\sigma$ & $R^2_\sigma$ \\
\midrule
Surface & DeepJEB model & 39.9 / 44.6 & 36.7 / 41.0 & 0.62 \\
 & + LoRA $r{=}16$ & 23.4 / 32.0 & 20.7 / 29.2 & 0.81 \\
\midrule
Full mesh & DeepJEB model & 46.3 / 46.7 & 42.4 / 44.4 & 0.55 \\
 & + LoRA $r{=}16$ & 23.8 / 31.1 & 20.2 / 28.4 & 0.82 \\
\midrule
Full mesh + SDF & DeepJEB model & 40.8 / 41.3 & 37.4 / 38.3 & 0.67 \\
 & + LoRA $r{=}16$ & 19.3 / 27.4 & 18.6 / 25.5 & 0.86 \\
\midrule
Stock recipe & DeepJEB model & 42.6 / 47.2 & 39.6 / 45.3 & 0.52 \\
 & + LoRA $r{=}16$ & 24.8 / 34.3 & 22.4 / 32.6 & 0.76 \\
\bottomrule

\end{tabular}
\end{minipage}\hfill
\begin{minipage}[t]{0.34\textwidth}
\caption{Rank sweep on the full mesh + SDF model: trainable parameters and validation relative $L_2$ error (\%) after 30
epochs of adaptation.}
\label{tab:lorarank}
\centering\small
\begin{tabular}{rccc}
\toprule
$r$ & param. & $u$ & $\sigma$ \\
\midrule
4 & 0.16\,M & 21.7 & 29.4 \\
8 & 0.33\,M & 20.4 & 28.1 \\
\textbf{16} & 0.65\,M & 19.3 & 27.4 \\
32 & 1.30\,M & 19.8 & 27.1 \\
64 & 2.61\,M & 19.8 & 27.1 \\
\bottomrule

\end{tabular}
\end{minipage}
\end{table*}

\begin{figure*}[!tb]
\centering
\includegraphics[height=6.0cm]{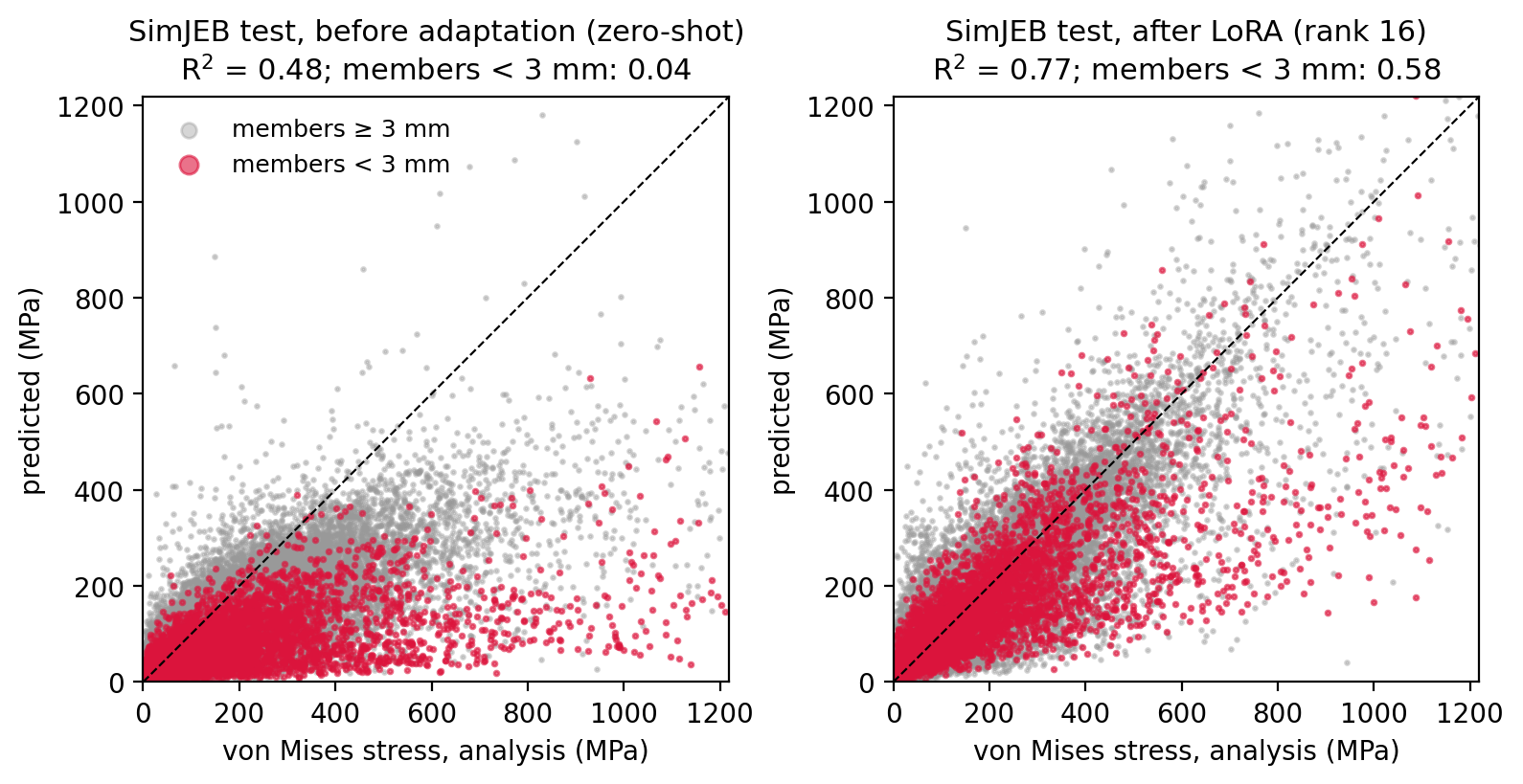}\hspace{4mm}
\includegraphics[height=4.8cm]{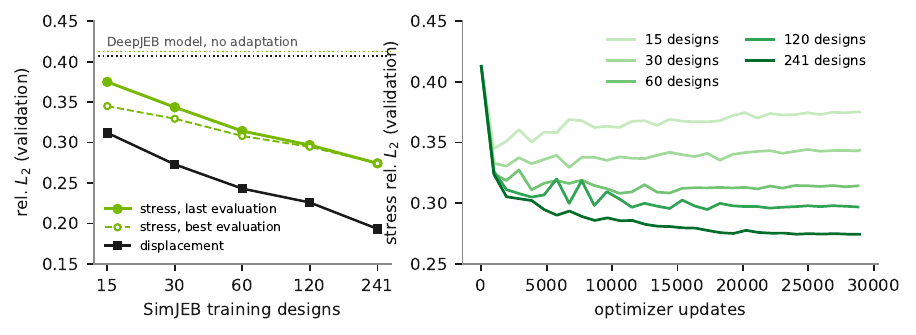}
\caption{Adaptation of the full mesh + SDF model to SimJEB. Top: predicted against analysed von Mises stress at 400
random nodes of every case of the SimJEB test designs, before adaptation (left, zero-shot in the panel) and after
adaptation with rank-16 adapters (right). The nodes in members thinner than 3\,mm are drawn in red, and the titles give
the $R^2$ over all drawn nodes and over the red ones. Bottom left: validation relative $L_2$ error, as a fraction,
against the number of SimJEB training designs used for the adaptation (15 to 241), for the stress at the last and at the
lowest evaluation of the schedule (best evaluation in the panel) and for the displacement at the last evaluation. The
dotted lines are the stress (green) and displacement (black) errors of the DeepJEB model without adaptation. Bottom
right: validation stress error, as a fraction, against the number of optimizer updates for each number of training
designs, all trained with about 29,000 updates. One subset per number of designs is shown, and four more draws of the
subsets of 15 and 30 designs are summarized in \cref{tab:loradraws}.}
\label{fig:loraparity}
\end{figure*}

\section{Transfer learning from DeepJEB to SimJEB}
\label{sec:transfer}

The block-4 distance of \cref{sec:ood-detectors} flags the designs whose latents lie farther from the training latents
of an existing model than those of 99\% of held-out designs, and the accuracy of an accepted design still has to be
checked against the requirement of the application. The
next question is what to do when the existing model is judged not applicable to a new design family. Building a new
training database is the most straightforward solution, but it is computationally expensive, and building a training
database for every problem is not practical. The possibility of transferring an existing model to a new design family
with a minimum of data is therefore examined. With its diversity of shapes and its limited number of samples, SimJEB is
well suited to test transfer learning, and the DeepJEB models are adapted to it. Of full fine-tuning, partial
fine-tuning and LoRA, LoRA was the most effective in a previous study on vehicle aerodynamics \citep{keum2026transfer}.
Here, the models are adapted with LoRA, and the adaptation is compared with full and partial fine-tuning.

Low-rank adapters \citep{hu2022lora} of rank 16 are added to every linear layer of the model, that is, to the 108 linear
layers of the attention and slice projections, the feed-forward layers, the tokenizers, the input and output layers, the
SDF stencil and the radius pooling, and not only to the attention projections as in the original recipe. Adapting all
linear layers rather than the attention alone has been found to matter more than the rank \citep{dettmers2023qlora,
schulman2025lora}. This gives 0.65\,M trainable parameters of the 5.14\,M of the full mesh + SDF model, while the
pre-trained weights stay frozen. The adapters are trained with all
241 SimJEB training designs under the four loads (964 cases) for 30 epochs with one case per update, that is, 28,920
updates, with AdamW at a learning rate of $10^{-3}$, a one-epoch warm-up and a cosine decay to 10\%. The adaptation of
the full mesh + SDF model takes 3.4 hours on one H100 GPU. The errors before and after adaptation are given in
\cref{tab:lora}, and the predicted stress is compared with the analysed one in \cref{fig:loraparity}. The test stress
error of the full mesh + SDF model falls from 38.3\% to 25.5\%, and its median stress $R^2$ rises from 0.67 to 0.86.
Each encoding ends below the same encoding trained on SimJEB alone, the surface model at 29.2\% against 32.3--32.8\%,
the full-mesh model at 28.4\% against 32.1--32.4\% (over the two ways of drawing the neighbours in
\cref{tab:simjebresults}) and the full mesh + SDF model at 25.5\% against 29.5\%. The stock recipe, adapted with the
same settings, ends behind them at 32.6\%.

The rank was chosen in a sweep on the full mesh + SDF model, summarized in \cref{tab:lorarank}. Ranks 32 and 64 give a
validation error within 0.5 percentage points of rank 16 (stress 27.1\% against 27.4\%, displacement 19.8\% against
19.3\%), and ranks 4 and 8 a higher one, by 2.0 and 0.7 percentage points in stress, so that rank 16 suffices.

Low-rank adapters, full fine-tuning and partial fine-tuning were compared on the full mesh + SDF model with the same
30-epoch schedule (\cref{tab:loraft} in \cref{app:transfer}). With a learning rate of $3\times10^{-4}$, full
fine-tuning, whose checkpoint is about eight times as large as that of the adapters, reaches a test stress error of
\RevFtFullSeedsMean\% on average over three training seeds (\RevFtFullSeedsRange\%), against \RevFtLoraSeedsMean\%
(\RevFtLoraSeedsRange\%) for the adapters with the same seeds. The learning rate of full fine-tuning was varied over
three values, and $3\times10^{-4}$, run with three training seeds, is reported, although $10^{-3}$ gave a slightly lower
validation error (\RevFtFullSelVal\% against \RevFtFullMidVal\%), a difference below the spread over the seeds
(\cref{app:transfer}). The learning rate of the adapters was not tuned, so that a part of the difference of
\RevFtFullGainSeeds{} percentage points may be due to the learning rate. With this reservation, the lower error of full
fine-tuning is in contrast to the result of the previous study on vehicle aerodynamics, in which a surrogate of another
architecture, AB-UPT \citep{alkin2025abupt}, with 61\,M parameters, was adapted with 20 samples. When the model was
adapted with \RevFtFewUpdates{} updates on \RevFtFewDesigns{} designs, drawn at random \RevFtFewDraws{} times from the
\RevFtFewPool{} \RevFtFewCategory{} designs among the SimJEB training designs (any two draws share \RevFtFewShared{}
designs), the stress error of full fine-tuning on the \RevFtFewTestDesigns{} \RevFtFewCategory{} test designs was lower
than that of the adapters by \RevFtFewStressDiffRange{} percentage points in every draw and by \RevFtFewStressDiff{}
on average over the draws (\RevFtFewFullStress\% against \RevFtFewLoraStress\%), below the difference of
\RevFtFewThreshold{} percentage points that had been set before the runs as the smallest to be reported. The learning rate of full fine-tuning was the larger of
\RevFtFewFullLrCount{} values, chosen on the \RevFtFewCategory{} validation designs, on which the error was still
falling as the learning rate rose, and that of the adapters was not tuned. The displacement error was lower with the
adapters in every draw, by \RevFtFewDispDiff{} percentage points (\RevFtFewLoraDisp\% against \RevFtFewFullDisp\% on
average over the draws). With \RevFtFewDesigns{} designs, the displacement result thus agrees in direction with the
previous study, in which LoRA was the most effective, but full fine-tuning did not lose accuracy to the extent reported
there, and the stress result does not separate the two methods. Full fine-tuning was not run on the subsets of 15 to 120 designs with
which the adapters were also trained (\cref{fig:loraparity}). With all 241 designs, partial
fine-tuning of the last block and the output head, with \RevFtPartialParams{} trained parameters against \RevFtLoraParams{} for the adapters,
reaches \RevFtPartialTest\%, about five percentage points above the adapters, with one training seed, at the largest
learning rate of the grid, where its validation error was still falling as the learning rate rose, and with one untuned
choice of the trained layers. In this comparison, the adapters were more accurate than the fine-tuning of the last block at about
the same number of trained parameters, as in the previous study.

The adapters train 12.7\% of the parameters and are stored in 2.7\,MB instead of 20.6\,MB, and the trainings of the
adapters and of full fine-tuning take about three hours each. Adapters on the attention projections alone are less
accurate at the same number of parameters (27.6\%). Adapters are used in the rest of this section because the
pre-trained model stays unchanged and one small adapter per design family can be kept, at this small cost in accuracy.

The adaptation lowers the error in the thin members by about as much as elsewhere (\cref{tab:lorathickness} in
\cref{app:transfer}), although they keep the largest errors. The node-level parity on the SimJEB test designs before and
after adaptation is compared in \cref{fig:loraparity} (top), at 400 random nodes of every case. The stress $R^2$ rises
from 0.48 to 0.77 over these nodes and from 0.04 to 0.58 at the nodes in members thinner than 3\,mm, and the share of
cases with a stress $R^2$ of at least 0.9 over their sampled nodes rises from 8\% to 38\%.

The error already falls with few designs. The adapters were also trained on subsets of 15 to 120 SimJEB training
designs with the same number of updates (\cref{fig:loraparity}, bottom, and \cref{tab:loracurve} in \cref{app:transfer}),
and the subsets of 15 and 30 designs were drawn five times by the same rule (\cref{tab:loradraws}). With 15 designs, the
validation stress error at the end of the schedule is \RevDrawSmallLastMean\% on average over the five draws
(\RevDrawSmallLastRange\%), below the \RevDrawBefore\% before adaptation in every draw. With 30 designs, it is \RevDrawLargeLastMean\% (\RevDrawLargeLastRange\%), and with more designs it keeps falling
up to the 241 training designs. The ranges of the two sizes overlap, but within each draw, where the 15 designs are a
subset of the 30, the error with 30 designs is the lower one, by \RevDrawPairGain{} percentage points. With 15 designs,
the validation error is lowest within the first \RevDrawSmallLowLast{} of the 28,920 updates in every draw, and the
error at the end of the schedule lies \RevDrawSmallRise{} points above the lowest of the evaluations common to the five
draws, so that most of the schedule does not lower the validation error (\cref{app:transfer}).

Pre-training on the 1,740 well-curated designs and adapting with the uncurated ones was more accurate than training on
the uncurated designs alone. The advantage also holds on the unseen SimJEB test designs, with a test stress error of 30.6\%
after adaptation against 33.6\% for the model trained on SimJEB alone, although it is smaller than on the other test
designs (22.5\% against 27.0\%, \cref{tab:lineageerrors} in \cref{app:lineage}). When the model trained on the 241
DeepJEB designs of \cref{sec:deepjeb} is adapted in the same way instead, it reaches a test stress error of
\RevPreSmallAfterStress\%, against \RevSimTestStress\% for the model trained on SimJEB alone, and a displacement error
of \RevPreSmallAfterDisp\% against \RevSimOnlyTestDisp\% (one run each, \cref{tab:pretrainsize} in \cref{app:transfer}).
In stress, an advantage of pre-training was therefore observed with 1,740 pre-training designs, whereas with 241 the
error after adaptation lies within half a percentage point of that of training on SimJEB alone.
Whether such an adaptation can replace the curation of a new training database was not examined. The model adapted
from all 1,740 DeepJEB designs has a test stress error of 25.5\%, against \RevDeepTestStress\% for the DeepJEB model,
each on the test designs of its own dataset.

\section{Discussion and limitations}
\label{sec:discussion}

This section places the results in context. The results hold for one problem, a family of brackets under four loads
in linear elasticity, and for one architecture family. The section discusses what the comparison of the two datasets
means for engineering practice and how far it is controlled, assesses the curation of the two datasets with two simple
measures, compares the errors of the stress and the displacement, and gives the limits of the variation between
training runs, the uncertainty results and the detector thresholds.

\subsection{Curation in engineering practice}

The comparison of the two datasets raises a concern for engineering practice. The data that accumulate in engineering
practice are likely to resemble the uncurated SimJEB rather than DeepJEB, since they are produced for design decisions
and not for machine learning. On the two datasets of this work, the results suggest that training a surrogate on
such accumulated data alone may not reach the accuracy that the same architecture reaches on curated data, and that
curation, or a curated source of many designs for pre-training (\cref{sec:transfer}), is worth planning as part of the
pipeline.

\subsection{Differences between the two datasets}
\label{sec:datasetdiff}

The comparison of the two datasets is not a controlled experiment on a single factor. The material (Ti-6Al-4V with
$E = 113.8$\,GPa and $\nu = 0.342$), the loads and the solver cards apart from the density card are the same in both
datasets. The density card (4.43 against $4.47\times10^{-9}$\,t/mm$^3$) does not enter the linear static analysis
without body forces. Besides the designs, however, two properties of the analyses differ, which belong to the curation in the sense
of this work but not to the shapes. First, the element order and the mesh
density differ. SimJEB uses 4-node tetrahedra with a median of 75k nodes per design and DeepJEB 10-node tetrahedra with
205k nodes, so that the stress peaks of DeepJEB are sharper (the stress falls to half of the peak within a median 1.1\,mm,
against 2.5--3.3\,mm in SimJEB). Part of the error of the DeepJEB model on SimJEB may therefore come from the
discretization of the labels rather than from the designs, and this part was not isolated. No SimJEB design was
re-analysed with the element order and the mesh density of DeepJEB.
Second, the interfaces
differ. In DeepJEB, the bolt holes and the clevis pin lie at the same positions in every design, whereas about 10\% of
the SimJEB designs place them differently. The bolt pattern of DeepJEB is also 1.0--2.6\% larger than the common SimJEB
pattern, and its pin lies 2\,mm higher. The transfer to SimJEB thus also has to absorb a systematic shift of the boundary
conditions. In addition, DeepJEB has seven times more training designs than SimJEB, its designs span a narrower range of
shapes, its test split is drawn from the same interpolation space as its training designs, and most SimJEB evaluation
designs served as generation seeds of DeepJEB training designs.

The training settings also differ between the datasets (\cref{tab:recipes} in \cref{app:recipes}), namely the loss,
the learning rate and its schedule, the number of cases per update and the number of slices. On SimJEB, the full-node
models are compared at epoch 100 of a cosine schedule of 500 epochs, at which the learning rate is still 91\% of its
initial value, whereas the DeepJEB models are trained to the end of a 100-epoch schedule. No model was trained on both
datasets with the same settings. Instead, three groups of settings were varied on SimJEB, one group at a time and
partly on variants other than the final model, with the validation designs as the measure. These are the loss together
with the output scales, the schedule and the number of slices (\cref{app:controls}). The tested settings moved the mean
validation stress error by at most \RevLargestChange{} percentage points, much less than the difference between the
datasets, but the displacement error by up to \RevLossDispChange{} points and the stress error of a group of designs by
up to \RevSchedGroupChange{} points. The learning rate of $2\times10^{-3}$ with a warm-up and the four cases per update
of the DeepJEB models were not used on SimJEB, no setting was changed on DeepJEB, and the settings were not changed
together. A part of the difference between the datasets may therefore be due to the training settings.

In this work, the number, the consistency and the quality of the
designs and of their analyses are considered together as the curation of a dataset, and their separate effects were
not isolated. The training settings and the construction of the splits do not belong to the curation in this sense, but
they differ as well. The difference in accuracy between the two datasets is therefore an observation on these two
datasets, and it cannot be attributed to the curation alone or to any single factor. A comparison at an equal number
of designs is given in \cref{sec:curationassessment}.

\subsection{Assessment of curation}
\label{sec:curationassessment}

If the curation of the training data limits the accuracy of a surrogate, the curation of a dataset should be assessed
before a surrogate is trained on it. When a new dataset is generated, measures of curation
could indicate how many designs and how uniform a preparation a design space needs. When existing CAE data are reused,
which is the common case in engineering practice, such measures are a way to judge the data before the cost of training
is spent, since the analyses were made for design decisions and their curation is rarely documented. A diverse dataset
is not necessarily uncurated. It can be well curated if it holds enough designs for its diversity, was prepared in one
convention and has accurate labels. With only two datasets, no general criterion can be established here, but two simple measures that are
computed from the data alone, without a trained model, were compared.

The first measure is the coverage of the design space. For every design, the intersection over union (IoU) of its solid
with the most similar other design of the same set is computed on 3\,mm voxels in the frame that both datasets share, as
for the near-twins of \cref{sec:ood-twins}, and the median over the designs is reported. A high value means that every
design has a close neighbour among the others. The second measure is the predictability of the response from the
neighbours. The response of a design and load case is summarized by its high-percentile stress, the 99.9th percentile
of the von Mises stress over the nodes. It is used instead of the peak stress of \cref{sec:metrics}, the maximum over
the nodes, because the maximum is the value of a single node. Over the cases, the maximum is a median of 1.9 times the
99.9th percentile on DeepJEB and 1.4 times on SimJEB. The percentile depends on the number of nodes of a mesh, which
differs between the two datasets. The high-percentile stress is predicted from the five most similar other designs of
the set, weighted by their IoU. The leave-one-out
$R^2$ of the logarithm, averaged over the four load cases, is reported. A high value means that similar shapes have
similar responses.

The two measures are compared in \cref{tab:curation} at an equal number of designs, with the 241 SimJEB training
designs and 241 DeepJEB training designs drawn at random, and for all 1,740 DeepJEB training designs. At an equal number
of designs, the SimJEB designs lie farther from each other (median IoU \RevCurSimIou{} against \RevCurSubIou), and their
stress is much less predictable from their neighbours ($R^2$ \RevCurSimRtwo{} against \RevCurSubRtwo). The two measures
were repeated on 20 other random subsets of 241 DeepJEB training designs. Over these subsets, the median IoU is
$\RevCurDrawIouMean \pm \RevCurDrawIouSd$ (range \RevCurDrawIouRange) and the stress $R^2$ is
$\RevCurDrawRtwoMean \pm \RevCurDrawRtwoSd$ (\RevCurDrawRtwoRange), so that even the lowest subset lies far above the
241 SimJEB designs (\RevCurSimIou{} and \RevCurSimRtwo). Reducing DeepJEB from 1,740 to 241 designs lowers the median
IoU from \RevCurFullIou{} to \RevCurDrawIouMean{} and the $R^2$ from \RevCurFullRtwo{} to \RevCurDrawRtwoMean{} on
average, by \RevCurIouDropSd{} and \RevCurRtwoDropSd{} standard deviations of the random draw and by much less than the
difference from SimJEB. The full mesh + SDF model trained on the 241 DeepJEB
designs has a test stress error of \RevSubsetTestStress\%
(\cref{sec:deepjeb}), against \RevDeepTestStress\% with all training designs and \RevSimTestStress\% for the model trained on SimJEB. The error of
\RevSubsetTestStress\% belongs to one subset and one training run. Both measures
thus order the three sets as the accuracy of the surrogate does, and the difference between the datasets remains at an
equal number of designs. The test errors are measured on the test split of each dataset, and the DeepJEB split is
easier by construction (\cref{sec:deepjeb}), whereas the two measures are computed from the training designs alone and
do not depend on the splits.

\begin{table}[!tb]
\caption{Two measures of curation, computed from the data alone, and the test stress error of the full mesh + SDF model
trained on each set (on the test designs of its own dataset). The stress of the second measure is the high-percentile
stress. DeepJEB, 241: the random subset of the training designs on which a model was trained. 20 random subsets: mean
$\pm$ standard deviation (range) over 20 other random draws of 241 DeepJEB training designs, on which no model was
trained. The model errors are from one training run each.}
\label{tab:curation}
\centering\footnotesize
\setlength\tabcolsep{2pt}
\resizebox{\columnwidth}{!}{%
\begin{tabular}{@{}>{\raggedright\arraybackslash}p{2.1cm}cccc@{}}
\toprule
& SimJEB & DeepJEB & DeepJEB, 20 random & DeepJEB \\
training designs & 241 & 241 & subsets of 241 & 1,740 \\
\midrule
nearest-design IoU (median) & 0.634 & 0.807 & 0.815 $\pm$ 0.006 (0.806--0.828) & 0.848 \\
stress from 5 neighbours ($R^2$) & 0.325 & 0.780 & 0.763 $\pm$ 0.020 (0.720--0.803) & 0.856 \\

test stress error of the model (\%) & 29.5 & 10.2 & -- & 6.6 \\
\bottomrule

\end{tabular}}
\end{table}

\begin{figure*}[!tb]
\centering
\includegraphics[width=0.8\textwidth]{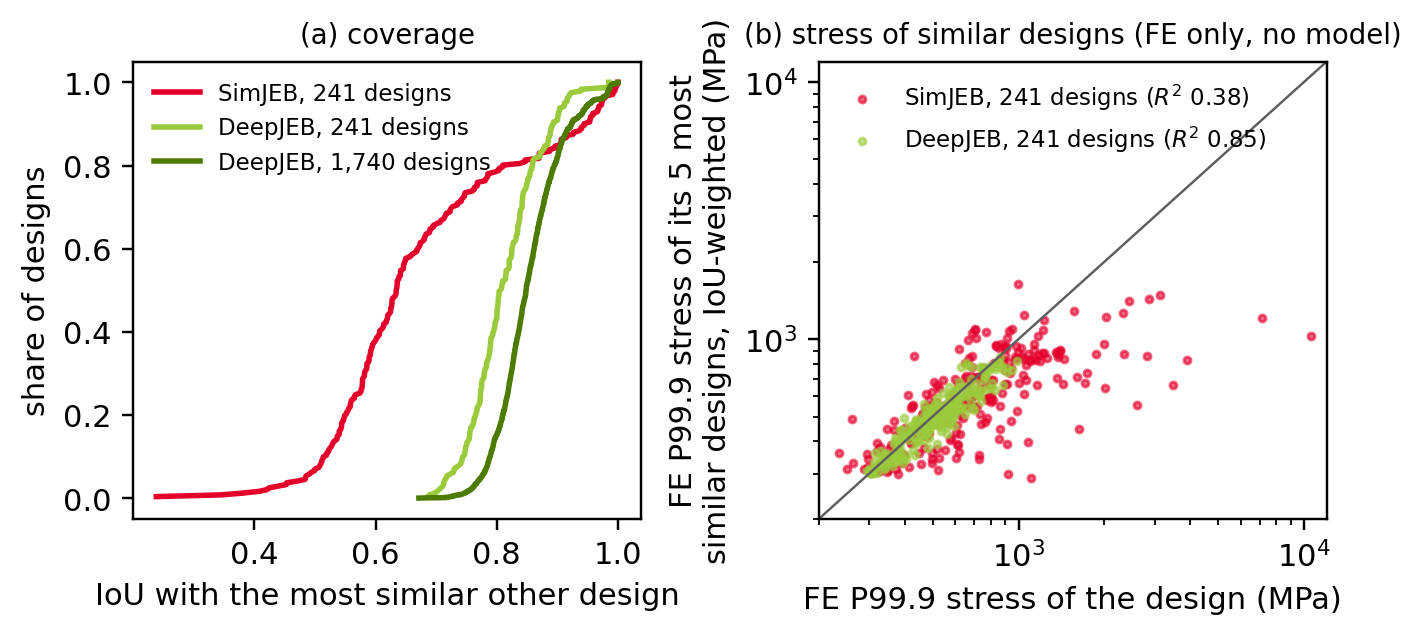}
\caption{The two measures of curation design by design. (a) Cumulative distribution of the IoU of every design with the
most similar other design of its set. (b) For every design, the FE high-percentile stress (99.9th percentile over the
nodes, P99.9 in the panel) of the vertical load case against the IoU-weighted mean of the FE high-percentile stresses of
its five most similar other designs in the same set, with no surrogate involved. The $R^2$ is that of the logarithm for
this load case. Points near the diagonal mean that designs of similar shape have similar stress.}
\label{fig:curation}
\end{figure*}

\Cref{fig:curation} shows the two measures design by design. Half of the SimJEB designs have no other design with an
IoU above \RevCurSimIou, whereas 95\% of the 241 DeepJEB designs have a neighbour above 0.72 (\cref{fig:curation}a). The
stress of the vertical load case is compared in \cref{fig:curation}b with that of the five most similar other designs.
Unlike the parity plots of the previous sections, this plot involves no surrogate. Both axes are FE results of the
dataset, and a point lies on the diagonal when the designs most similar in shape to a design also have its stress. The
points follow the diagonal closely for DeepJEB and scatter widely for SimJEB, above all for the designs of high stress.
By these two measures, the SimJEB designs are few for their diversity, so that a new design rarely has a close
neighbour whose response it shares.

The two measures are a first step. They do not separate the lack of designs for a given diversity from inconsistent
conventions or labels, and two datasets do not allow thresholds to be set. The voxels of 3\,mm do not resolve the thinner
members that are frequent in SimJEB, and only this voxel size was evaluated. The occupancy of a design is built from its
mesh nodes and element centroids, so that it can depend on the mesh density, which differs between the two datasets.
This dependence was not quantified at 3\,mm, and it grows as the voxels become smaller than the elements. Whether the
order of the datasets holds at a finer resolution was therefore not examined.
Evaluated on more datasets whose surrogate accuracy is known, measures of
this kind could indicate before any training whether a dataset is sufficient for a surrogate.

\subsection{Stress and displacement errors}
\label{sec:stressdisp}

The von Mises stress was the harder of the two fields to predict. For every model trained or adapted on the dataset on
which it is evaluated, the stress error exceeds the displacement error on every split of every table that gives both
errors. On the DeepJEB test designs, the stress error is about twice the displacement error, \RevSdRatioDeep{} times
for the four models of \cref{tab:deepjebmain} (\RevDeepTestStress\% against \RevDeepTestDisp\% for the full mesh + SDF
model). On the SimJEB test designs, the ratio of the two errors is smaller, \RevSdRatioSim{} for the models trained or
adapted on SimJEB. It is \RevSdRatioSimOnly{} for the full mesh + SDF model trained on SimJEB alone
(\RevSimTestStress\% against \RevSimOnlyTestDisp\%) and \RevSdRatioAdapted{} for the same encoding pre-trained on
DeepJEB and adapted, with the adapters (\RevSdLoraStress\% against \RevSdLoraDisp\%) as with full fine-tuning
(\RevSdFullStress\% against \RevSdFullDisp\%), each with training seed 1 (\cref{tab:loraft}).

Without adaptation, the two errors of the DeepJEB models on SimJEB are close. Their stress error is \RevSdRatioBefore{}
times their displacement error (\RevSdBeforeStress\% against \RevSdBeforeDisp\% for the full mesh + SDF model on the
test designs, \cref{tab:zeroshot}), and the displacement error is even the larger one for the model pre-trained on 241
DeepJEB designs (\cref{tab:pretrainsize}). The displacement error is also the larger one in some groups of SimJEB
designs without adaptation, and after adaptation only for the single test design of the category other
(\cref{tab:lineageerrors,tab:loracategory}).

The same order has been reported for other surrogates on DeepJEB. In the benchmark described in \cref{sec:related}
\citep{lee2026physicsbench}, every surrogate had a lower relative error in the displacement than in the stress in all 16
combinations of the four load cases and the four numbers of training designs from 20 to 200. With 200 training
designs, the best surrogate reached an $R^2$ of 0.93--0.98 for the displacement against 0.76--0.83 for the stress. The
evaluation points and the metrics of that benchmark differ from those of this work, so that only the order of the two
errors is compared. One possible explanation, which was not tested in this work, is that the stress follows from the
derivatives of the displacement and concentrates at small features such as holes and fillets.

\subsection{Variation between training runs}
\label{sec:variation}

Most comparisons of \cref{sec:simjeb,sec:deepjeb,sec:ood,sec:transfer} rest on one training run per model, so it has
to be checked whether the differences interpreted there exceed the spread between repeated runs. Repeated training of one
SimJEB variant with three training seeds changed the validation stress error by 0.2 percentage points. The DeepJEB full
mesh + SDF model was trained a second time with another training seed. On the DeepJEB test designs, a stress error of
6.63\% and a displacement error of 3.02\% were obtained, against 6.58\% and 3.07\% for the first seed. Without
adaptation, the SimJEB test stress error of the second model is 39.1\%, against 38.3\%. The adaptation of the first
model was repeated with two more training seeds, which gave SimJEB test stress errors of 25.6\% and 25.7\%, and a rerun
with the same seed again gave 25.5\%. These spreads are smaller than most of the differences interpreted here, but the
spread of the other models was not measured. The difference of \RevFtFullGainSeeds{} percentage points between full
fine-tuning and the adapters (\cref{sec:transfer}) was measured on one pre-trained model and is as large as the
difference between the two DeepJEB training seeds without adaptation, so that it is not known whether it holds for
another pre-trained model.

\subsection{Limits of the uncertainty results}

The uncertainty results come from dropout fine-tunes of trained models over 9 or 10 epochs (\cref{sec:ood-uq}) and not
from models trained with dropout from the start. Concrete dropout before every layer did not fit into GPU memory and was
not evaluated. The variational GP was fitted to frozen features. Trained jointly with the backbone, it might learn
features that rank the error better. MC dropout is the only predictive uncertainty of the surrogate that was evaluated,
and deep ensembles \citep{lakshminarayanan2017ensembles} were not evaluated. On aerodynamic surrogates,
\citet{tangsali2026uq} observed the same behaviour for a GP output, concrete dropout and a deep ensemble: under a change
of the vehicle body style that raised the pressure error by up to 35\%, the predicted standard deviation of each method
fell relative to the error, and the same held for the first two under an extrapolation in the angle of attack of airfoil
flows. The narrow uncertainty outside the training family is therefore unlikely to be specific to dropout, although this
was not tested on the brackets, whose shift is larger (\cref{tab:uqcompare}). The conformal bounds were calibrated on 48 and 59
designs (192 and 236 cases), fewer than the 1,000 or more calibration samples that \citet{gopakumar2026conformal}
report as typically needed for a reliable coverage, and they limit the error of a case and not the nodal values. The uncertainty of the
adapted models was not evaluated, and no conformal bound was calibrated after adaptation.

\subsection{Errors and thresholds of the OOD detectors}
\label{sec:thresholds}

The false positives and false negatives of an OOD detector have different costs in practice. A false positive sends a
design whose prediction would have been adequate to an FE analysis that was not needed, which costs computing time but
no accuracy. A false negative lets a wrong prediction pass as trusted, which can lead to a wrong design decision. The
detectors of this work make these errors in different proportions (\cref{tab:twins}). The errors are counted there with
respect to the shape, and the 54 near-twins that the block-4 distance flags are predicted with a mean stress error of
27.0\%, so that their analyses are not shown to be unnecessary. For engineering use, where a false negative is more
costly than a false positive, the conservative profile of the block-4 distance is preferable, with one false negative
among the 316 SimJEB designs that are not near-twins and six among 372 with the strictest near-twin criterion
(\cref{app:twinsensitivity}), but its rate of false positives determines how many additional analyses the detector
requests.

The thresholds of the latent detectors are set at the 99th percentile of held-out DeepJEB designs, which asks whether a
design lies as close to the training latents as 99\% of the held-out DeepJEB designs do, and not whether its prediction
is accurate enough for an application. A threshold set on the error of a few labelled target designs would trade false positives against false negatives directly, at the
cost of analyses of the new design family. Refitted on the latents of the adapted model of \cref{sec:transfer} with the
same DeepJEB reference designs, the block-4 distance still separates the datasets (AUC 0.998) but ranks the designs by
the error of the adapted model less well. On the 136 SimJEB validation and test designs, which were not used for the
adaptation, $\rho$ is 0.71 against 0.80 before the adaptation, and over all 377 designs, 241 of which were used for the
adaptation, it is 0.64 against 0.78 (\cref{tab:latentlayers}).

\section{Suggested workflow}
\label{sec:workflow}

The findings of this work suggest the following workflow for deploying a structural surrogate, which follows the
pipeline of \cref{fig:pipeline}.
\begin{enumerate}\setlength\itemsep{0pt}
\item Assemble or select a well-curated training dataset, using the checklist below, and split it by design family or
by generation seed rather than at random. Such a split was not evaluated in this study (\cref{sec:deepjeb}).
\item Train the surrogate with a local geometry encoding that gives every node signed distances to the nearby surface,
such as the signed-distance stencil, the most accurate of the tested encodings.
\item Fit a latent-space OOD detector, here the Mahalanobis distance after an intermediate or late block, on the training
designs, and set its threshold on held-out designs, or against the required accuracy once analyses of the new design
family are available. Calibrate the uncertainty on held-out designs.
\item Screen every new design with the detector before its prediction is used. Acceptance means that a design lies as
close to the training latents as 99\% of the held-out designs do, and it is not a statement about the accuracy of its
prediction. State the accuracy that the application requires, and verify it on analysed designs of the new family
before the predictions of accepted designs are used. In this study, the SimJEB designs that the detector accepts are
still predicted with about 3.5 times the stress error of the DeepJEB test designs (\cref{sec:ood-detectors}), and the
uncertainty of the accepted validation and test designs is too narrow (\cref{tab:oodxuq}). Inspect the uncertainty map
for the regions to check. The verification of the accuracy, and a threshold set against a stated tolerance, were not
evaluated in this study.
\item Analyse flagged designs by FE, together with a sample of the accepted designs for the verification of step 4 of
this workflow.
Collect them as an adaptation set, and do not rely on the calibrated MC-dropout uncertainty or
conformal bounds of the training family for them.
\item Adapt the surrogate to the new design family with the analysed designs, by LoRA or by full fine-tuning, and
refit the detector on the adapted model. In this study, the error fell with the number of designs up to 241, and
with 15 designs, the validation error fell below that of the model without adaptation in each of five draws. Both
results were obtained with LoRA, and full fine-tuning was compared with LoRA only for adaptations with all 241
designs and with \RevFtFewDesigns{} designs of one category. The refitted
detector ranked the errors less well than before the adaptation,
and the uncertainty of the adapted model was not evaluated.
\end{enumerate}

The checklist for the curation of a training dataset follows from the differences between the two datasets.
\begin{itemize}\setlength\itemsep{0pt}
\item Consistent boundary conditions: the same interface positions and sizes in every design, or interfaces given to
the model explicitly as inputs.
\item Consistent analyses: one mesher, one element order and one target element size, with the solver settings
recorded.
\item Validated decks: no elements of negative volume, no empty or truncated files, and load and support nodes on the
intended regions.
\item One coordinate frame and envelope for all designs, as used in deployment.
\item Coverage: enough designs of every design family expected in deployment, with the family of each design recorded.
\item Provenance: the origin of every design recorded, including generation seeds, so that splits without leakage can be
defined.
\end{itemize}

\section{Conclusion}
\label{sec:conclusion}

An end-to-end pipeline for surrogates of the displacement and stress fields of the GE jet engine bracket was built, and
its components were evaluated separately, from training on an uncurated and on a well-curated dataset to deployment on
designs that the surrogate had not seen. For the surrogates trained or adapted on each dataset, the stress was the
harder of the two fields to predict, with a test error of about twice that of the displacement on DeepJEB and
\RevSdRatioSim{} times on SimJEB. The results hold for this problem and for one architecture family.

With the same architecture, nearly the same model size and the training settings of each dataset, the surrogate trained
on the uncurated SimJEB, whose design variation is large for its number of designs, falls short of the stress peaks,
whereas the surrogate trained on the well-curated DeepJEB is accurate within its family (test stress error
\RevSimTestStress\% against \RevDeepTestStress\%, each on the test designs of its dataset). None of the tested changes
of the model closed this difference on SimJEB. Two measures computed from the data alone order the datasets as the
accuracy of the surrogates does, also at an equal number of designs. Besides the designs, the datasets differ in their
meshes and interface positions, which are counted here as part of the curation but whose effects were not isolated, and
in their splits and training settings, which are not part of it (\cref{sec:datasetdiff}). The difference in accuracy is
therefore an observation on these two datasets and cannot be attributed to the curation alone or to any single factor.

A stencil of signed distances to the surface was the most accurate of the tested local encodings on both datasets. On
SimJEB, its gain is about the same in designs with and without thin members, so that it is not established that the
gain comes from resolving the member thickness.

Outside the training family, the surrogate is inaccurate. Of five detectors, a distance in the features of the
surrogate after an intermediate or late block ranks the designs by their prediction error, whereas global shape
descriptors separate the datasets but hardly rank the error. The distance after block 4 flags 54 of the 61 SimJEB near-twins of
DeepJEB training designs. These are false positives with respect to the shape, but the near-twins are also predicted
with about four times the stress error of the DeepJEB test designs, so that a resemblance in shape alone is not a
sufficient reference for judging an OOD detector. MC-dropout uncertainty shows where to check within a design, but it is
too narrow outside the training family, even for the four SimJEB validation and test designs that the detector accepts, and
split conformal bounds calibrated on the training family cover almost none of the SimJEB cases.

When only uncurated data are available for a new design family, transfer learning from a surrogate trained on many
(here 1,740) well-curated designs of the same problem was more accurate than training on the uncurated data alone.
Adapted with LoRA to all 241 uncurated target designs, the DeepJEB surrogate reaches a test stress error of 25.5\%,
against \RevSimTestStress\% for training on these designs alone, and with 15 designs, the validation error already fell
below that of the model without adaptation in each of five draws (\RevDrawSmallLastRange\% against \RevDrawBefore\%).
Pre-trained on 241 DeepJEB designs instead, the surrogate reaches a stress error after adaptation within half a
percentage point of that of training on SimJEB alone (one run each). Since DeepJEB was generated from SimJEB, this
transfer is a favourable case, and the advantage is smaller on the SimJEB designs that did not seed DeepJEB. On average
over three training seeds and on one pre-trained model, the test stress error of full fine-tuning with all 241 target
designs was lower than that of the adapters by \RevFtFullGainSeeds{} percentage points, with all parameters trained
instead of 13\%. The learning
rate of the adapters was not tuned. Fine-tuning of the last block and the output head alone was less accurate
than the adapters by about five percentage points, with one seed per learning rate, at the largest learning rate of the
grid and with a single choice of the trained layers.

Together, these results suggest an end-to-end pipeline (\cref{fig:pipeline,sec:workflow}) in which a surrogate is
pre-trained on
many well-curated designs, new designs are screened with the features of the surrogate, the accuracy of accepted
designs is verified against the requirement of the application, and the surrogate is adapted with the target designs
that the analyses produce. Since the data available in engineering organizations are often not curated for machine
learning, active and adaptive learning will be investigated next to make the best use of existing, uncurated data. In
such a loop, the OOD score and the uncertainty of the surrogate select the designs whose analyses add the most
information, the selected designs are analysed and added to the adaptation set, and the surrogate is adapted again. The
detectors and the low-rank adaptation of this work provide the components of this loop, and the number of analyses
needed to reach a target accuracy on a new design family will be measured. For the uncertainty, conformal bands on the
nodal values \citep{gopakumar2026conformal,ma2024uqno} that are calibrated on designs of the new family, also after
adaptation, together with the number of designs that such a calibration needs, and deep ensembles as a second estimate,
remain to be evaluated. \pnm{} provides such bands since release 2.3.0, including bands that contain all nodes of a field with a prescribed probability or that bound the expected share of
uncovered nodes, both of which apply when, as here, the mesh differs between designs.

\section*{Software and data}

Both datasets are public. SimJEB (\url{https://doi.org/10.7910/DVN/XFUWJG}) is made available under the Open Data
Commons Attribution License according to its README, whereas the licence field of its Dataverse record states CC0 1.0;
its CAD files are licensed by GrabCAD for non-commercial use. DeepJEB
(\url{https://huggingface.co/datasets/KAIST-SmartDesignLab/DeepJEB}) is made available under the Open Data Commons
Attribution License 1.0 (\url{https://opendatacommons.org/licenses/by/1-0/}).

The models, the OOD detectors and the adaptation were implemented with \pnm{} \citep{physicsnemo2026}, GPyTorch
\citep{gardner2018gpytorch} and scikit-learn \citep{pedregosa2011sklearn}. The current release of \pnm{} (2.3.0) includes
the GeoTransolver model, low-rank adaptation, the variational GP head, concrete dropout, OOD scores based on the density
of and the distance to the training designs, and conformal uncertainty bands. The signed-distance stencil, the model
with this encoding and a bracket example that covers the training, the evaluation and the low-rank adaptation of this
paper are planned for a future release. The trained weights may be made available by the corresponding author upon
reasonable request.

\bibliography{references}
\bibliographystyle{icml2026}

\newpage
\appendix
\crefalias{section}{appendix}
\crefalias{subsection}{subappendix}
\onecolumn

\section{Nomenclature}
\label{app:nomenclature}

The abbreviations used in this paper are listed in \cref{tab:nomenclature}.

\begin{table}[!ht]
\caption{Abbreviations.}
\label{tab:nomenclature}
\centering\small
\begin{tabular}{@{}ll@{\hspace{1cm}}ll@{}}
\toprule
AUC & area under the ROC curve & MAPE & mean absolute percentage error \\
BIC & Bayesian information criterion & MC & Monte Carlo \\
CAE & computer-aided engineering & MLP & multilayer perceptron \\
CV & coefficient of variation & OC-SVM & one-class support vector machine \\
DKL & deep kernel learning & OOD & out of distribution \\
DOF & degree of freedom & P$x$ & $x$th percentile \\
FE & finite element & RBE2, RBE3 & rigid and interpolation elements \\
FEM & finite element method & RBF & radial basis function \\
GALE & Geometry-Aware Latent Embeddings (GeoTransolver block) & ROC & receiver operating characteristic \\
GP & Gaussian process & SciML & scientific machine learning \\
ID & in distribution & SDF & signed distance function \\
IoU & intersection over union & SPC & single-point constraint \\
kNN & $k$ nearest neighbours (5-NN for $k = 5$) & SVM & support vector machine \\
LoRA & low-rank adaptation & UQ & uncertainty quantification \\
\bottomrule
\end{tabular}
\end{table}

\section{Training settings of the two datasets}
\label{app:recipes}

The training settings that differ between the SimJEB and the DeepJEB models are listed in \cref{tab:recipes}. The loss,
the learning rate, its schedule, the number of cases per update and the number of slices differ, and the SimJEB model
is compared at epoch 100 of a 500-epoch schedule, whereas the DeepJEB models are trained to the end of a 100-epoch
schedule. The DeepJEB model trained on 241 designs differs from the one trained on all 1,740 designs only in its
training designs and in the GPU model (H200). Its output scales are those of all 1,740 training designs and were not
recomputed from the 241. The settings that were varied on SimJEB are described in \cref{app:controls}, and their bearing
on the comparison of the datasets is discussed in \cref{sec:datasetdiff}.

\begin{table}[!ht]
\caption{Training settings that differ between the two datasets for the full mesh + SDF model. The architecture, the
width, depth and number of heads, the optimizer, gradient clipping and bfloat16 autocast are the same. The seed is the
training seed of the initialization.}
\label{tab:recipes}
\centering\small
\begin{tabular}{@{}>{\raggedright\arraybackslash}p{4.4cm}>{\raggedright\arraybackslash}p{5.6cm}>{\raggedright\arraybackslash}p{5.6cm}@{}}
\toprule
& SimJEB & DeepJEB \\
\midrule
loss & relative squared error of each case, mean of the two fields & mean squared error of the scaled fields, weight 1/3 per component of $u$ and 1 for $\sigma$ \\
learning rate & $1.0\times10^{-3}$ & $2.0\times10^{-3}$ \\
schedule & cosine over 500 epochs to $1.0\times10^{-4}$, no warm-up & 2-epoch warm-up, cosine over 100 epochs to $2.0\times10^{-4}$ \\
epoch compared & 100 of 500 (learning rate $9.1\times10^{-4}$) & 100 of 100 (end of the schedule) \\
cases per update & 1 (one GPU) & 4 (one per GPU) \\
updates per epoch & 964 & 1,740 (241 with 241 designs) \\
cases processed to epoch 100 & 96,400 & 696,000 (96,400 with 241 designs) \\
slices & 128 & 256 \\
activation checkpointing & no & yes \\
seed & 20260920 & 20261003 \\
\bottomrule

\end{tabular}
\end{table}

The output scales of \cref{eq:scale} are listed in \cref{tab:scales}. The responses of SimJEB are larger than those of
DeepJEB by a factor of 6.1 to 8.5 in displacement and 2.4 to 3.0 in stress. A DeepJEB model that is applied to SimJEB
without adaptation predicts in the scales of DeepJEB, and the adapted models of \cref{sec:transfer} keep these scales.

\begin{table}[!ht]
\caption{Output scales per load case: root mean square over the training cases of the displacement components (mm) and
of the von Mises stress (MPa), and the ratio of the SimJEB to the DeepJEB scale (displacement / stress).}
\label{tab:scales}
\centering\small
\begin{tabular}{@{}lccccc@{}}
\toprule
& \multicolumn{2}{c}{DeepJEB (1,740 designs)} & \multicolumn{2}{c}{SimJEB (241 designs)} & ratio \\
load case & $u$ & $\sigma$ & $u$ & $\sigma$ & $u$ / $\sigma$ \\
\midrule
vertical & 0.0923 & 87.0 & 0.7816 & 253.9 & 8.5 / 2.9 \\
horizontal & 0.0714 & 74.4 & 0.5796 & 222.5 & 8.1 / 3.0 \\
diagonal & 0.0453 & 55.0 & 0.3853 & 156.3 & 8.5 / 2.8 \\
torsion & 0.0144 & 38.0 & 0.0869 & 92.5 & 6.1 / 2.4 \\
\bottomrule

\end{tabular}
\end{table}

\subsection{Settings varied on SimJEB}
\label{app:controls}

Three groups of training settings were varied on SimJEB, one group at a time, with one training run per setting unless
stated otherwise and with the validation designs as the measure. The loss was varied for the sampled recipe. This model
was trained once with the mean squared error of the scaled fields, with the field weights of the DeepJEB models (1/3
and 1), and once with the case-relative loss, from the same initial parameters and with the same training seed, split
and 100-epoch schedule. Both runs of this pair were trained in 32-bit floating point, and neither is among the variants
of \cref{tab:simjebresults}. The sampled recipe of that table (training seed 1) is a separate run with the case-relative
loss and has validation errors of \RevSampledSeedStress\% in stress and \RevSampledSeedDisp\% in displacement. In the
pair, the validation stress error is \RevLossMseStress\% with the mean squared error and \RevLossRelStress\% with the
case-relative loss, and the displacement error is \RevLossMseDisp\% and \RevLossRelDisp\%. The change is largest under
torsion, where the stress error falls from \RevLossTorMseStress\% to \RevLossTorRelStress\% and the displacement error
from \RevLossTorMseDisp\% to \RevLossTorRelDisp\%. The output scales were changed together with the loss, from one scale
per field to one scale per field and load case, so that the loss was not varied alone, and neither run has the
combination of the DeepJEB models, the mean squared error with one scale per field and load case. The loss was not
varied for the full-node models.

The schedule was varied in two ways. The sampled recipe was trained with both schedules. At the end of a 100-epoch
schedule, its validation stress error is 40.9--41.1\% over three training seeds, against 41.4\% at epoch 100 of the
500-epoch schedule, whereas its training error is 18.4--18.5\% against 24.3\% (\cref{tab:simjebresults}). The final
SimJEB model, full mesh + SDF, was trained to the end of its 500-epoch schedule. Its validation stress error is
\RevSchedSdfStart\% at epoch 100 and \RevSchedSdfEnd\% at epoch 500, and it stays between \RevSchedSdfMin\% and
\RevSchedSdfMax\% at the evaluations in between, made every 50 epochs. For its control without the stencil, it is
\RevSchedCtlStart\% at epoch 100 and \RevSchedCtlEnd\% at epoch 500. The displacement error falls from
\RevSchedSdfDispStart\% to \RevSchedSdfDispEnd\% for the final model and from \RevSchedCtlDispStart\% to
\RevSchedCtlDispEnd\% for the control. The unchanged mean of the stress error hides two opposite changes. For the
\RevSchedVarDesigns{} validation designs whose nearest training design, by Chamfer distance, was submitted by the same
engineer, the stress error of the final model falls from \RevSchedSdfVarStart\% to \RevSchedSdfVarEnd\%, and for the
other \RevSchedNewDesigns{} designs it rises from \RevSchedSdfNewStart\% to \RevSchedSdfNewEnd\% (control:
\RevSchedCtlVarStart\% to \RevSchedCtlVarEnd\%, and \RevSchedCtlNewStart\% to \RevSchedCtlNewEnd\%). The group closest
to the situation of the DeepJEB test designs, which are drawn from the same space as their training designs, thus gained
from the longer schedule. These are two epochs of one run, so that the learning rate and the number of updates change
together, and a 100-epoch schedule was not trained for the full-node models.

The number of slices was varied for the full-node model without radius pooling and without the SDF stencil (full-node
GALE in \cref{tab:simjebresults}). Its validation stress error is 41.0\%, 40.6\% and 41.1\% with 128, 256 and 512
slices. The number of slices was not varied on the final model.

Each of the three groups of settings thus moved the validation stress error on SimJEB, as a mean over the validation
designs and the load cases, by at most \RevLargestChange{} percentage points, where it was varied. This bound holds for
the mean stress error only. The mean displacement error moved by \RevLossDispChange{} points with the loss and the output
scales and by up to \RevOtherDispChange{} points with the schedule and the number of slices, and the stress error of a
group of designs moved by up to \RevSchedGroupChange{} points with the schedule. Since the settings were not changed
together, neither dataset was trained with the settings of the other. The DeepJEB model trained on 241 designs matches
only the number of processed cases of the SimJEB models (96,400), in a quarter of the updates.

\section{Ablation study on SimJEB: all variants}
\label{app:simjeb}

The \RevSimjebVariants{} variants of the ablation study on SimJEB are listed in \cref{tab:simjebresults}, in the groups of
\cref{tab:simjebgroups}. The sampled recipe trains on 4,096 query nodes sampled from each design, and all other
variants are full-node models, in which every mesh node is a query point. GALE (Geometry-Aware Latent Embeddings)
denotes the attention block of GeoTransolver, and $\tau_{\min}$ the lower bound of its slice temperature. It is 0.5 in
the sampled recipe and in the full-node GALE models unless stated otherwise, and 0.3 in all variants from the denser
surface encodings on, as in the models of the three encodings trained on DeepJEB.
The sampled recipe and the full-node GALE models use 2,048 surface points as the geometry context and,
as local features, the 8 and 32 nearest of them within 5 and 20\,mm of a node. FLARE \citep{puri2026flare} is an
alternative attention mechanism with 256 learned global queries per head instead of the slices, so that it has no slice
temperature.

The denser surface encodings use 16,384 surface points or all surface nodes as the geometry context instead of 2,048.
With 8 and 32 neighbours, the local features of 16,384 points reach only 2.6 and 4.4\,mm, and with 64 and 256
neighbours, they keep the reach of those of 2,048 points (4.5 and 10.9\,mm). The geometry-token transformer adds three transformer layers (width 192, six heads) over the
geometry tokens. The supernode encoder encodes the 32 points around each of 1,024 farthest-point supernodes (256 points
with 64 and 256 neighbours) with a max-pooled MLP, passes these patches through three transformer layers and reads
them into the geometry tokens by cross-attention. Radius pooling (\cref{sec:model}) draws its neighbours either once per design in the data
pipeline, with a fixed seed, or on the GPU anew at every update (GPU draw). With mesh-graph neighbours, the neighbours
of the 5\,mm scale are the up to 64 nearest nodes within two tetrahedron edges of a node instead of a radius draw.

\begin{figure}[!ht]
\centering
\includegraphics[width=0.45\textwidth]{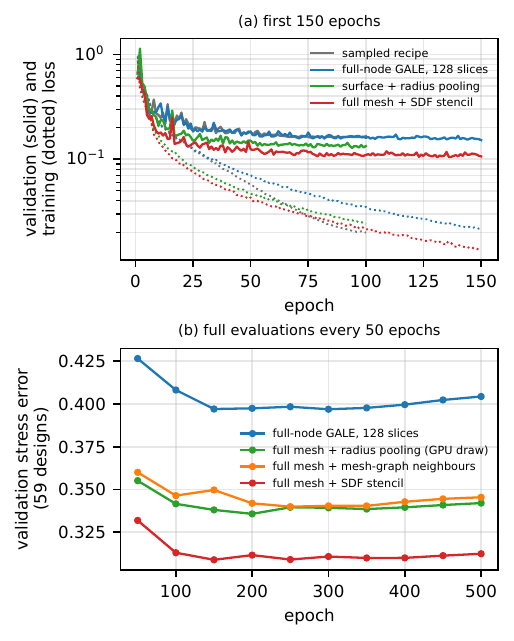}
\caption{Training on SimJEB. (a) Training (dotted) and validation (solid) loss of four variants over the first 150
epochs (100 for the sampled recipe and surface + radius pooling), as logged during training. From about epoch 20 on, the
validation loss of the sampled recipe lies close to that of full-node GALE, which hides most of it. The validation loss
includes design 124, which is excluded from all other results (\cref{sec:data}). (b) Validation stress error of four 500-epoch runs at the evaluations every 50 epochs, as a fraction.
In both panels, full-node GALE, 128 slices is the variant with $\tau_{\min}$ 0.3. Surface + radius pooling in (a) is the
variant without the GPU draw, and full mesh + radius pooling in (b) the variant with it (\cref{tab:simjebresults}).}
\label{fig:simjebcurves}
\end{figure}

The training and validation losses of four variants and the validation stress error of the four longest runs are shown
in \cref{fig:simjebcurves}. The training loss keeps falling while the validation loss levels off, which indicates that
the number of training designs limits the accuracy.

\begin{table}[!ht]
\caption{The \RevSimjebVariants{} variants of the ablation study on SimJEB, at epoch 100: mean relative $L_2$ error (\%) of the stress $\sigma$ and
the displacement $u$.}
\label{tab:simjebresults}
\centering\small
\begin{tabular}{@{}lccccc@{}}
\toprule
& \multicolumn{2}{c}{validation} & \multicolumn{2}{c}{test} & training \\
\cmidrule(lr){2-3}\cmidrule(lr){4-5}\cmidrule(lr){6-6}
variant & $\sigma$ & $u$ & $\sigma$ & $u$ & $\sigma$ \\
\midrule
Sampled recipe, seed 1 & 41.1 & 28.7 & 39.9 & 29.3 & 18.4 \\
Sampled recipe, seed 2 & 41.1 & 29.0 & 39.8 & 29.4 & 18.5 \\
Sampled recipe, seed 3 & 40.9 & 28.7 & 39.5 & 29.0 & 18.4 \\
Sampled + weight decay 0.05 & 40.2 & 28.5 & 38.6 & 29.4 & 19.7 \\
Sampled + dropout 0.1 & 40.4 & 29.0 & 38.9 & 28.9 & 18.6 \\
Sampled recipe, 500-epoch schedule & 41.4 & 30.7 & 39.7 & 30.9 & 24.3 \\
\midrule
Full-node GALE, 128 slices & 41.0 & 29.1 & 39.3 & 30.2 & 23.0 \\
Full-node GALE, 128 slices, $\tau_{\min}$ 0.3 & 40.8 & 28.8 & 39.0 & 30.2 & 21.9 \\
Full-node GALE, 256 slices & 40.6 & 31.2 & 39.3 & 32.1 & 21.6 \\
Full-node GALE, 256 slices, $\tau_{\min}$ 0.3 & 41.4 & 29.3 & 40.3 & 31.9 & 22.2 \\
Full-node GALE, 512 slices & 41.1 & 31.0 & 40.0 & 32.4 & 22.0 \\
Full-node GALE, 512 slices, $\tau_{\min}$ 0.3 & 41.2 & 29.1 & 39.8 & 30.9 & 22.2 \\
\midrule
FLARE, 256 global queries & 39.7 & 31.9 & 38.5 & 33.1 & 20.7 \\
\midrule
16,384 surface points & 43.8 & 35.2 & 40.6 & 33.6 & 22.4 \\
All surface nodes & 44.2 & 33.3 & 39.9 & 30.7 & 22.0 \\
16,384 surface points + geometry-token transformer & 43.7 & 34.7 & 39.6 & 30.7 & 22.3 \\
16,384 surface points + supernode encoder & 43.0 & 33.1 & 39.5 & 30.5 & 22.3 \\
16,384 surface points, 64 and 256 neighbours & 41.3 & 31.1 & 39.6 & 30.5 & 22.1 \\
16,384 surface points, 64 and 256 neighbours + supernode encoder & 41.1 & 30.3 & 39.8 & 30.7 & 22.5 \\
\midrule
Surface + radius pooling & 35.4 & 26.8 & 32.3 & 24.3 & 18.0 \\
Full mesh + radius pooling & 34.7 & 27.8 & 32.4 & 26.2 & 18.2 \\
Surface + radius pooling, GPU draw & 35.4 & 27.8 & 32.8 & 25.7 & 18.6 \\
Full mesh + radius pooling, GPU draw & 34.2 & 26.6 & 32.1 & 24.9 & 18.7 \\
\midrule
Full mesh + mesh-graph neighbours & 34.6 & 25.7 & 32.2 & 24.3 & 18.8 \\
Full mesh + radius pooling + SDF stencil & 31.3 & 24.9 & 29.5 & 24.7 & 16.4 \\
\bottomrule

\end{tabular}
\end{table}

\section{Training on DeepJEB: details}
\label{app:deepjeb}

The test errors on DeepJEB are broken down by load in \cref{tab:perload}, and the error of the peak stress is given in
\cref{tab:peakstress}. The full mesh + SDF model has the lowest stress error under every load, and the peak stress is
predicted least well under torsion. The gain of the stencil over its full-mesh control is broken down by the thinness of
the designs in \cref{tab:thingain}. On SimJEB, the gain is about 8\% in every thinness group. DeepJEB has few thin
regions. In a sample of 2,000 random nodes per design (estimate of \cref{sec:data}), \RevDeepThinDesigns{} of its 2,138 designs
have at least one node in members thinner than 3\,mm, at most \RevDeepThinMaxShare\% of the sampled nodes of a design,
and the 5th-percentile thickness of a design is \RevDeepMinPfive\,mm or more. Its validation and test designs are therefore grouped by the terciles of their 5th-percentile thickness,
and the gain is 18--19\% in every group. The errors of the DeepJEB models on the three SimJEB splits are given in
\cref{tab:zeroshot}. All of them are higher than those of the same encoding trained on SimJEB.

The test designs are grouped in \cref{tab:seedsupport} by how well their generation seeds are represented among the
training designs. Each DeepJEB design interpolates between two generation seeds, and the groups are formed by the number
of training designs that share the rarer of the two generation seeds of a test design, with limits at the terciles of
this number. The stress error is 8.0\% for the 57 designs whose rarer seed has fewer than ten training designs and 5.6\%
for the 86 designs with 13 or more (Spearman correlation $-0.41$ between the error and the number). The single test
design with a generation seed that is absent from the training designs has an error of 8.5\%. The error thus grows as
the generation seeds of a design are less represented, which is a partial indication only, since no test design has two
generation seeds that are absent from the training designs.

\begin{table}[!ht]
\caption{DeepJEB test designs grouped by the number of training designs that share the rarer of their two generation
seeds: number of designs and mean relative $L_2$ error (\%) of the displacement $u$ and the stress $\sigma$ of the full
mesh + SDF model.}
\label{tab:seedsupport}
\centering\small
\begin{tabular}{@{}lccc@{}}
\toprule
training designs with the rarer seed & designs & $u$ & $\sigma$ \\
\midrule
fewer than 10 & 57 & 3.5 & 8.0 \\
10--12 & 62 & 3.1 & 6.6 \\
13 or more & 86 & 2.8 & 5.6 \\
\midrule
all test designs & 205 & 3.1 & 6.6 \\
\bottomrule

\end{tabular}
\end{table}

\begin{table}[!ht]
\caption{Test relative $L_2$ error (\%) on DeepJEB by load (205 designs each) for the surface (surf.), full-mesh (mesh)
and full mesh + SDF (SDF) models.}
\label{tab:perload}
\centering\small
\begin{tabular}{lcccccc}
\toprule
& \multicolumn{3}{c}{displacement} & \multicolumn{3}{c}{von Mises stress} \\
load & surf. & mesh & SDF & surf. & mesh & SDF \\
\midrule
vertical & 2.7 & 2.7 & 2.6 & 7.5 & 8.1 & \textbf{6.6} \\
horizontal & 2.9 & 2.8 & 2.6 & 7.2 & 7.7 & \textbf{6.4} \\
diagonal & 3.4 & 3.4 & 3.2 & 8.6 & 9.3 & \textbf{7.5} \\
torsion & 4.1 & 4.0 & 3.9 & 6.4 & 7.0 & \textbf{5.8} \\
\bottomrule

\end{tabular}
\end{table}

\begin{table}[!ht]
\caption{Peak von Mises stress on the DeepJEB test designs: $R^2$ over the 205 designs and mean absolute percentage
error (MAPE).}
\label{tab:peakstress}
\centering\small
\begin{tabular}{lcccccc}
\toprule
& \multicolumn{3}{c}{$R^2$} & \multicolumn{3}{c}{MAPE (\%)} \\
load & surf. & mesh & SDF & surf. & mesh & SDF \\
\midrule
vertical & 0.926 & 0.921 & 0.924 & 3.8 & 3.9 & 3.9 \\
horizontal & 0.963 & 0.965 & 0.966 & 3.4 & 3.5 & 3.4 \\
diagonal & 0.782 & 0.759 & 0.759 & 6.2 & 6.4 & 6.4 \\
torsion & 0.369 & 0.249 & 0.328 & 10.2 & 11.1 & 10.4 \\
\bottomrule

\end{tabular}
\end{table}

\begin{table}[!ht]
\caption{Stress relative $L_2$ error (\%) of the full-mesh control and of the full mesh + SDF model by thinness of the
designs (validation and test designs of each dataset, DeepJEB in terciles with rounded limits), relative gain, and
share of cases improved.}
\label{tab:thingain}
\centering\small
\begin{tabular}{@{}lccccc@{}}
\toprule
group & designs & control & SDF & gain & improved \\
\midrule
\multicolumn{6}{l}{\textit{SimJEB: share of nodes thinner than 3\,mm}} \\
$<$1\% & 88 & 30.6 & 28.0 & 8.3\% & 82.1\% \\
1--10\% & 25 & 35.7 & 32.6 & 8.6\% & 77.0\% \\
$\geq$10\% & 23 & 39.5 & 36.3 & 8.2\% & 85.9\% \\
\midrule
\multicolumn{6}{l}{\textit{DeepJEB: 5th-percentile thickness}} \\
$<$6.30 mm & 132 & 10.1 & 8.3 & 17.7\% & 99.6\% \\
6.30--6.40 mm & 133 & 7.2 & 5.8 & 19.1\% & 100.0\% \\
$\geq$6.40 mm & 133 & 6.6 & 5.4 & 17.7\% & 99.6\% \\
\bottomrule
 
\end{tabular}
\end{table}

\begin{table}[!ht]
\caption{Mean relative $L_2$ error (\%) on the SimJEB designs of the DeepJEB models without adaptation and of the full
mesh + SDF model trained on SimJEB.}
\label{tab:zeroshot}
\centering\small
\begin{tabular}{@{}lcccccc@{}}
\toprule
& \multicolumn{2}{c}{training (241)} & \multicolumn{2}{c}{validation (59)} & \multicolumn{2}{c}{test (77)} \\
\cmidrule(lr){2-3}\cmidrule(lr){4-5}\cmidrule(lr){6-7}
model (trained on) & $\sigma$ & $u$ & $\sigma$ & $u$ & $\sigma$ & $u$ \\
\midrule
Surface (DeepJEB) & 42.6 & 39.0 & 44.6 & 39.9 & 41.0 & 36.7 \\
Full mesh (DeepJEB) & 45.8 & 44.4 & 46.7 & 46.3 & 44.4 & 42.4 \\
Full mesh + SDF (DeepJEB) & 39.6 & 39.3 & 41.3 & 40.7 & 38.3 & 37.4 \\
Stock recipe (DeepJEB) & 46.6 & 41.6 & 47.2 & 42.6 & 45.3 & 39.6 \\
\midrule
Full mesh + SDF (SimJEB) & -- & -- & 31.3 & 24.9 & 29.5 & 24.7 \\
\bottomrule

\end{tabular}
\end{table}

\section{Results on the SimJEB designs that did not seed DeepJEB}
\label{app:lineage}

The SimJEB results are split in \cref{tab:lineageerrors,tab:lineagedet} by whether a design is a generation seed of at
least one DeepJEB training design (seen) or not (unseen). The DeepJEB model is less accurate on the unseen designs, before and after
adaptation, and the model trained on SimJEB alone is too, so that the seen designs are also easier designs. The
adaptation is more accurate than training on SimJEB alone on both groups. The block-4 distance separates the unseen
designs almost completely (AUC 1.000 when rounded to three decimals) and ranks them by error with $\rho$ 0.67.

\begin{table}[!ht]
\caption{SimJEB errors (displacement / stress relative $L_2$, \%) by lineage group: the full mesh + SDF model trained on
DeepJEB, after LoRA $r = 16$, and the same encoding trained on SimJEB alone.}
\label{tab:lineageerrors}
\centering\small
\begin{tabular}{@{}llcccc@{}}
\toprule
split & group & designs & DeepJEB model & + LoRA & SimJEB only \\
\midrule
validation & seen & 37 & 36.3 / 38.8 & 17.7 / 25.6 & 23.2 / 29.6 \\
 & unseen & 22 & 48.2 / 45.4 & 22.1 / 30.6 & 27.6 / 34.3 \\
 & all & 59 & 40.7 / 41.3 & 19.3 / 27.4 & 24.9 / 31.3 \\
\midrule
test & seen & 48 & 35.8 / 36.0 & 14.8 / 22.5 & 21.7 / 27.0 \\
 & unseen & 29 & 39.9 / 42.1 & 25.0 / 30.6 & 29.5 / 33.6 \\
 & all & 77 & 37.4 / 38.3 & 18.6 / 25.5 & 24.7 / 29.5 \\
\bottomrule
 
\end{tabular}
\end{table}

\begin{table}[!ht]
\caption{OOD detectors by lineage group of the 377 SimJEB designs (259 seen, 118 unseen): AUC against the 398 held-out
DeepJEB designs and Spearman correlation with the stress error.}
\label{tab:lineagedet}
\centering\small
\begin{tabular}{@{}lcccccc@{}}
\toprule
& \multicolumn{3}{c}{AUC} & \multicolumn{3}{c}{Spearman $\rho$} \\
\cmidrule(lr){2-4}\cmidrule(lr){5-7}
detector & seen & unseen & all & seen & unseen & all \\
\midrule
geometry guardrail & 1.000 & 1.000 & 1.000 & 0.27 & 0.25 & 0.31 \\
embedded guard & 0.654 & 0.725 & 0.676 & 0.27 & 0.03 & 0.23 \\
Mahalanobis, encoder & 0.976 & 0.985 & 0.979 & 0.36 & 0.33 & 0.39 \\
Mahalanobis, block 4 & 0.998 & 1.000 & 0.998 & 0.81 & 0.67 & 0.78 \\
\bottomrule
 
\end{tabular}
\end{table}

\section{Sensitivity to the near-twin criterion}
\label{app:twinsensitivity}

The near-twin criterion of \cref{sec:ood-twins} is compared in \cref{tab:twinsensitivity} with stricter ones, in which the
Chamfer distance and the IoU of a SimJEB design must lie within the 95th, 97.5th or 99th percentile of the DeepJEB test
pairs instead of their range. The number of near-twins changes from 5 to 61, but their mean stress error stays at
25--26\%. The geometry guardrail and the embedded guard keep their profiles under every criterion. The guardrail flags
every near-twin, and the embedded guard flags none but accepts most other designs. The profile of the block-4 distance
depends on the criterion. From the range to the 95th percentile, the share of the near-twins that it flags falls from
89\% (54 of 61) to 60\% (3 of 5), and its false negatives among the other designs rise from one to six, so that a
single false negative is found only with the loosest criterion. The one-class SVM behaves in the same way.

The stress errors of the near-twins are given by criterion in \cref{tab:twinerrors}. The best-predicted near-twin has an
error of 19--22\% under every criterion, above the 90th percentile of the DeepJEB test designs (10.6\%), and the near-twins
that the block-4 distance accepts are predicted with a mean error of 22--24\%, against 26--27\% for those it flags. Under
no criterion do the near-twins reach the accuracy of the DeepJEB test designs.

\begin{table}[!ht]
\caption{Near-twins of SimJEB by criterion (percentile of the DeepJEB test pairs, or max for their range): Chamfer limit
(mm), IoU limit, number and mean stress error (\%, mean over the four load cases) of the near-twins, and for each
detector the false positives among the near-twins / the false negatives among the other SimJEB designs. OC-SVM:
one-class SVM ($\gamma = 1/p$ with the latent dimension $p$, $\nu = 0.05$).}
\label{tab:twinsensitivity}
\centering\small
\begin{tabular}{@{}lccccccccc@{}}
\toprule
criterion & Chamfer & IoU & near-twins & $\sigma$ error & guardrail & embedded & Mahal., enc. & Mahal., block 4 & OC-SVM \\
\midrule
95\% & 2.00 & 0.77 & 5 & 26.0 & 5 / 0 & 0 / 366 & 2 / 128 & 3 / 6 & 3 / 5 \\
97.5\% & 2.06 & 0.75 & 10 & 24.9 & 10 / 0 & 0 / 361 & 3 / 124 & 6 / 4 & 6 / 3 \\
99\% & 2.29 & 0.74 & 14 & 25.0 & 14 / 0 & 0 / 357 & 5 / 122 & 9 / 3 & 9 / 2 \\
max & 2.64 & 0.68 & 61 & 26.5 & 61 / 0 & 0 / 310 & 21 / 91 & 54 / 1 & 54 / 0 \\
\bottomrule
 
\end{tabular}
\end{table}

\begin{table}[!ht]
\caption{Stress error (\%, mean over the four load cases) of the SimJEB near-twins by criterion (percentile of the
DeepJEB test pairs, or max for their range): number, mean, smallest and largest error of the near-twins, number and mean error of the near-twins
that the block-4 distance accepts and of those it flags, and mean error of the other SimJEB designs. For
comparison, the stress error of the DeepJEB test designs (mean over the four load cases of a design) is 6.6\% on average
and 10.6\% at the 90th percentile.}
\label{tab:twinerrors}
\centering\small
\begin{tabular}{@{}lccccccccc@{}}
\toprule
& \multicolumn{4}{c}{near-twins} & \multicolumn{2}{c}{accepted} & \multicolumn{2}{c}{flagged} & others \\
\cmidrule(lr){2-5}\cmidrule(lr){6-7}\cmidrule(lr){8-9}\cmidrule(lr){10-10}
criterion & number & mean & min. & max. & number & mean & number & mean & mean \\
\midrule
95\% & 5 & 26.0 & 22.0 & 35.4 & 2 & 24.1 & 3 & 27.4 & 39.7 \\
97.5\% & 10 & 24.9 & 20.8 & 35.4 & 4 & 23.3 & 6 & 25.9 & 40.0 \\
99\% & 14 & 25.0 & 20.4 & 35.4 & 5 & 22.7 & 9 & 26.3 & 40.1 \\
max & 61 & 26.5 & 19.4 & 66.0 & 7 & 22.5 & 54 & 27.0 & 42.1 \\
\bottomrule
 
\end{tabular}
\end{table}

\section{Detector details}
\label{app:detectors}

\textbf{Geometry guardrail.} The geometry guardrail, taken from \pnm{}, describes a surface mesh by 22 global descriptors
(centroid, principal extents and moments, bounding box, surface area, volume and others), fits a one-component Gaussian
mixture to the descriptors of the training designs, and reports the percentile of $-\log p$ of a new design among the
training designs. Above the 99th percentile a design is flagged (WARN), and above the 99.9th it is rejected.

\textbf{Embedded guard.} The embedded guard, also taken from \pnm{}, takes the output of the geometry encoder of the model,
averaged over heads and slices (32 values), normalizes it to unit length and scores a design by the mean chord to its 10
nearest training latents. It flags designs above 1.5 times the 99th percentile of the training designs.

\textbf{Latent Mahalanobis distance.} With $z$ the node mean of the features after block $b$ (288 values), and $\mu$ and
$\Sigma$ the mean and the Ledoit--Wolf shrinkage covariance \citep{ledoit2004} of 600 DeepJEB training designs, the score
is $d^2(z) = (z - \mu)^\top \Sigma^{-1} (z - \mu)$ \citep{lee2018mahalanobis}. The depths are compared in
\cref{tab:latentlayers} for the full mesh + SDF model before and after adaptation, and in \cref{tab:latentencodings}
for the three DeepJEB models. For the full mesh + SDF model, the distance separates the two datasets completely after
block 1 (AUC 1.000) and almost completely after blocks 4 and 8 (0.998 and 0.997), and the
SimJEB designs are ranked by error better after blocks 4 and 8 than after block 1 or at the geometry encoder. Blocks 4
and 8 are not ordered consistently. For the full mesh + SDF model, the 95\% bootstrap interval of the difference of
their rank correlations is $0.02$ to $0.07$ on all SimJEB designs, and for the surface and the full-mesh models it
includes zero ($-0.04$ to $0.03$ and $-0.06$ to $0.03$). The verdicts differ more than the ranking. Block 4 accepts 8,
9 and 0 SimJEB designs for the three models, and block 8 accepts 26, 24 and 4. The latents were extracted at the geometry encoder and after blocks 1, 4 and 8 of one
training run of each model, so that the other blocks and the variation between training runs are not covered.

\begin{table}[!ht]
\caption{Latent Mahalanobis distance at four depths of the DeepJEB model before and after adaptation: dimension,
effective dimension $(\sum_k \lambda_k)^2 / \sum_k \lambda_k^2$ of the eigenvalues $\lambda_k$ of the covariance of the
reference latents, AUC of SimJEB against held-out DeepJEB designs, share of SimJEB outside the threshold, Spearman
correlation with the stress error of the same model (mean over the four load cases), and agreement of the categories of
the 5 nearest SimJEB neighbours (5-NN). For the adapted model, 241 of the 377 SimJEB designs were used for the
adaptation.}
\label{tab:latentlayers}
\centering\small
\begin{tabular}{llcccccc}
\toprule
model & latent & dim. & eff.\ dim. & AUC & outside & Spearman & category 5-NN \\
\midrule
DeepJEB model & geometry & 32 & 1.9 & 0.979 & 65\% & 0.39 & 0.52 \\
 & block 1 & 288 & 4.5 & 1.000 & 100\% & 0.60 & 0.55 \\
 & block 4 & 288 & 5.7 & 0.998 & 98\% & 0.78 & 0.59 \\
 & block 8 & 288 & 1.4 & 0.997 & 93\% & 0.74 & 0.57 \\
\midrule
+ LoRA $r{=}16$ & geometry & 32 & 1.9 & 0.977 & 58\% & 0.20 & 0.50 \\
 & block 1 & 288 & 4.7 & 1.000 & 100\% & 0.48 & 0.53 \\
 & block 4 & 288 & 8.2 & 0.998 & 94\% & 0.64 & 0.57 \\
 & block 8 & 288 & 1.8 & 0.997 & 93\% & 0.60 & 0.52 \\
\bottomrule

\end{tabular}
\end{table}

\begin{table}[!ht]
\caption{Latent Mahalanobis distance at four depths of the three DeepJEB models: AUC of SimJEB against held-out DeepJEB
designs, share of SimJEB outside the threshold, number of SimJEB designs accepted, and Spearman correlation with the
stress error of the same model (mean over the four load cases).}
\label{tab:latentencodings}
\centering\small
\begin{tabular}{@{}llcccc@{}}
\toprule
model & latent & AUC & outside & accepted & Spearman \\
\midrule
full mesh + SDF & geometry & 0.979 & 65\% & 131 & 0.39 \\
 & block 1 & 1.000 & 100\% & 0 & 0.60 \\
 & block 4 & 0.998 & 98\% & 8 & 0.78 \\
 & block 8 & 0.997 & 93\% & 26 & 0.74 \\
\midrule
surface & geometry & 0.997 & 94\% & 22 & 0.39 \\
 & block 1 & 1.000 & 100\% & 0 & 0.54 \\
 & block 4 & 0.999 & 98\% & 9 & 0.71 \\
 & block 8 & 0.997 & 94\% & 24 & 0.71 \\
\midrule
full mesh & geometry & 0.953 & 48\% & 195 & 0.31 \\
 & block 1 & 1.000 & 100\% & 0 & 0.47 \\
 & block 4 & 1.000 & 100\% & 0 & 0.65 \\
 & block 8 & 0.999 & 99\% & 4 & 0.66 \\
\bottomrule
 
\end{tabular}
\end{table}

\textbf{Choice of the depth.} The depth was chosen by the ranking of the SimJEB stress errors, which are not available
when a detector is deployed. The rank correlations are therefore split in \cref{tab:layerselection}. On the 241 SimJEB
training designs, block 4 ranks best (0.77), and on the other 136 designs it reaches 0.80, as block 8 does (95\%
bootstrap interval of the difference $-0.04$ to $0.03$). On the 398 held-out DeepJEB designs, on which no SimJEB error
is used, blocks 4 and 8 both reach 0.84 (95\% bootstrap interval of the difference $-0.02$ to $0.01$), against 0.73 for
block 1 and 0.15 for the geometry encoder. Either selection leads to an intermediate or late block. The selection on the
SimJEB training designs prefers block 4, and on the other 136 SimJEB designs and on the held-out DeepJEB designs blocks
4 and 8 rank equally.

\begin{table}[!ht]
\caption{Spearman correlation of the latent Mahalanobis distance of the full mesh + SDF model with the stress error
(mean over the four load cases), by depth: on all 377 SimJEB designs, on the 241 SimJEB training designs on which the
depth can be selected, on the other 136 SimJEB designs, and, without any SimJEB design, on the 398 held-out DeepJEB
designs with the error of the model on those designs.}
\label{tab:layerselection}
\centering\small
\begin{tabular}{@{}lcccc@{}}
\toprule
& \multicolumn{3}{c}{SimJEB} & DeepJEB \\
\cmidrule(lr){2-4}\cmidrule(lr){5-5}
latent & all & training & validation + test & held-out \\
\midrule
geometry & 0.39 & 0.34 & 0.47 & 0.15 \\
block 1 & 0.60 & 0.64 & 0.53 & 0.73 \\
block 4 & 0.78 & 0.77 & 0.80 & 0.84 \\
block 8 & 0.74 & 0.70 & 0.80 & 0.84 \\
\bottomrule
 
\end{tabular}
\end{table}

\textbf{Sensitivity of the latent Mahalanobis distance.} The distance after block 4 was recomputed with other covariance
estimates, without whitening and on a reduced number of components (\cref{tab:mahasensitivity}). The ranking of the
SimJEB designs hardly depends on the covariance estimate ($\rho$ 0.77--0.79 for the shrinkage estimates, the sample
covariance, fixed shrinkage intensities and either half of the reference designs), whereas the number of accepted
SimJEB designs does (8 to 40). The ranking depends on the whitening and on the directions of small variance. Without
whitening, $\rho$ falls to 0.61--0.63 and the AUC to 0.951--0.959. On the leading principal components, $\rho$ is
0.60--0.64 for up to 32 components and reaches 0.78 with the 98 components that hold 99\% of the variance, with which
36 SimJEB designs are accepted instead of 8. After a random projection to 64 or 128 dimensions, $\rho$ is 0.74 and 0.77
on average over five projections. These statements hold for block 4. After block 8, the 39 components that hold 99\% of
the variance give $\rho$ 0.63 against 0.74 for the full latent, and after block 1 the sample covariance gives 0.67
against 0.60 for the Ledoit--Wolf estimate.

\begin{table}[!ht]
\caption{Latent Mahalanobis distance after block 4 of the full mesh + SDF model with other covariance estimates, without
whitening, on the leading principal components and after a random projection: AUC of SimJEB against held-out DeepJEB
designs, share of SimJEB outside the threshold, number of SimJEB designs accepted, and Spearman correlation with the
stress error (mean over the four load cases).}
\label{tab:mahasensitivity}
\centering\small
\begin{tabular}{@{}llcccc@{}}
\toprule
& variant & AUC & outside & accepted & Spearman \\
\midrule
covariance estimate & Ledoit--Wolf (used) & 0.998 & 98\% & 8 & 0.78 \\
 & oracle-approximating shrinkage & 0.998 & 98\% & 8 & 0.78 \\
 & sample covariance & 0.999 & 97\% & 10 & 0.77 \\
 & sample covariance, pseudo-inverse & 0.999 & 97\% & 10 & 0.77 \\
 & fixed shrinkage 0.1 & 0.997 & 94\% & 21 & 0.79 \\
 & fixed shrinkage 0.5 & 0.991 & 89\% & 40 & 0.77 \\
 & Ledoit--Wolf, first half of the reference designs & 0.998 & 97\% & 12 & 0.78 \\
 & Ledoit--Wolf, second half of the reference designs & 0.997 & 92\% & 32 & 0.78 \\
\midrule
whitening & none (Euclidean distance) & 0.951 & 75\% & 95 & 0.63 \\
 & variances only (diagonal covariance) & 0.959 & 74\% & 97 & 0.61 \\
\midrule
leading components & 2 & 0.905 & 70\% & 114 & 0.60 \\
 & 5 & 0.928 & 75\% & 96 & 0.64 \\
 & 10 & 0.924 & 54\% & 175 & 0.61 \\
 & 20 & 0.934 & 40\% & 226 & 0.61 \\
 & 32 & 0.961 & 56\% & 166 & 0.61 \\
 & 64 & 0.982 & 84\% & 60 & 0.73 \\
 & 98 (99\% of the variance) & 0.992 & 90\% & 36 & 0.78 \\
 & 128 & 0.995 & 92\% & 31 & 0.79 \\
 & 200 & 0.999 & 98\% & 9 & 0.76 \\
 & residual beyond the first 98 & 0.999 & 98\% & 7 & 0.77 \\
\midrule
random projection & 64 dimensions (mean of 5 projections) & 0.993 & 89\% & 37--49 & 0.74 \\
 & 128 dimensions (mean of 5 projections) & 0.996 & 94\% & 20--32 & 0.77 \\
\bottomrule
 
\end{tabular}
\end{table}

\textbf{One-class SVM.} On the whitened latents $\Sigma^{-1/2}(z - \mu)$, a one-class SVM \citep{scholkopf2001ocsvm} with
an RBF kernel of width $\gamma^{-1/2}$ scores a design by its distance $-f(z)$ to the boundary that holds most of the
training designs. With the default $\gamma = 1/p$, where $p$ is the latent dimension, the score saturates outside the
support for part of the designs, whereas a kernel with a ten times smaller $\gamma$ ($\sqrt{10}$ times wider) does not.
The verdicts of \cref{tab:twins,tab:twinsensitivity} use the default width.

\textbf{Variational GP.} A sparse variational GP \citep{titsias2009,hensman2013gp} with a Matérn-5/2 kernel with one
lengthscale per latent coordinate, 64 inducing points and a Gaussian likelihood is fitted to the log peak stress of the
vertical load of the 600 training designs by maximizing the evidence lower bound (3,000 steps of Adam
\citep{kingma2015adam}). The score is its
predictive variance, which rises towards the prior variance far from the inducing points. Whitening the latents as above
makes the metric of the kernel the Mahalanobis metric. The variants are compared in \cref{tab:vgp}, where DKL denotes a
deep-kernel-learning MLP \citep{wilson2016dkl} in front of the kernel. With whitened inputs, the GP variance ranks the
designs as well as the Mahalanobis distance ($\rho$ 0.78 for both), and none of the variants ranks them better.

\begin{table}[!ht]
\caption{Variational GP fitted after training to the latents of the full mesh + SDF model, compared with the latent
Mahalanobis distance on the same features: number of runs (seeds) averaged, AUC, share of SimJEB flagged, Spearman
correlation with the stress error (mean over the four load cases), and $R^2$ of the prediction of the log peak stress by
the GP (held-out DeepJEB / SimJEB). The Mahalanobis rows are computed on the standardized features that the GP receives,
so that they differ slightly from \cref{tab:latentlayers} (by 0.01 in the rank correlation at most).}
\label{tab:vgp}
\centering\small
\begin{tabular}{@{}llccccc@{}}
\toprule
features & score & runs & AUC & SimJEB flagged & Spearman & GP $R^2$ \\
\midrule
geometry encoder (32) & Mahalanobis & -- & 0.983 & 63\% & 0.40 & -- \\
 & GP variance, standardized & 1 & 0.919 & 52\% & 0.35 & 0.90 / 0.30 \\
 & GP variance, whitened & 1 & 0.993 & 84\% & 0.35 & 0.92 / 0.27 \\
\midrule
block 4 (288) & Mahalanobis & -- & 0.999 & 98\% & 0.78 & -- \\
 & GP variance, standardized & 3 & 0.988 & 86\% & 0.69 & 0.96 / 0.23 \\
 & GP variance, standardized, 128 inducing & 1 & 0.988 & 86\% & 0.68 & 0.96 / 0.21 \\
 & GP variance, standardized, DKL MLP & 1 & 0.943 & 52\% & 0.28 & 0.91 / 0.24 \\
 & GP variance, whitened & 2 & 0.997 & 93\% & 0.78 & 0.94 / 0.25 \\
\midrule
block 8 (288) & Mahalanobis & -- & 0.997 & 94\% & 0.75 & -- \\
 & GP variance, standardized & 1 & 0.992 & 91\% & 0.66 & 0.96 / 0.21 \\
 & GP variance, whitened & 1 & 0.996 & 89\% & 0.71 & 0.95 / 0.19 \\
\bottomrule
 
\end{tabular}
\end{table}

\textbf{Nearest-neighbour and density scores.} The scores of the two \pnm{} guards were also applied to the latents on
which the Mahalanobis distance is computed, with the same 600 reference designs and the same threshold
(\cref{tab:knndensity}). The scores were reimplemented for this comparison. The nearest-neighbour score is the mean chord
distance from the unit-length latent of a design to those of its 10 nearest reference designs, and, as a variant, the
mean distance to the 10 nearest reference designs in the whitened space. A
one-component Gaussian density with the sample covariance is the Mahalanobis distance up to the covariance estimate
(block 4: AUC 0.999, $\rho$ 0.77, 10 SimJEB designs accepted). A kernel density and a Gaussian mixture with the number
of components chosen by the Bayesian information criterion (BIC), both on the 10 leading principal components, rank the designs worse at block 4
($\rho$ 0.65 and 0.57). From the geometry encoder to the blocks, the AUC of the nearest-neighbour score on unit-length
latents rises from 0.649 to 0.972--0.999. Its ranking relative to the Mahalanobis distance depends on the depth. It is
better after block 1 ($\rho$ 0.69 against 0.60) and worse after blocks 4 and 8 (0.72 against 0.78, and 0.60 against
0.74).

\begin{table}[!ht]
\caption{Nearest-neighbour and density scores on the latents of the full mesh + SDF model, by depth: AUC of SimJEB
against held-out DeepJEB designs, share of SimJEB outside the threshold, number of SimJEB designs accepted, and Spearman
correlation with the stress error (mean over the four load cases). All scores use the 600 DeepJEB reference designs and
a threshold at the 99th percentile of the 398 held-out DeepJEB designs, so that the nearest-neighbour score at the
geometry encoder differs from the embedded guard of \cref{tab:detectors}, which uses its own reference set and
threshold. The kernel density and the Gaussian mixture are fitted on the 10 leading principal components, and the
mixture has three or four components by the BIC.}
\label{tab:knndensity}
\centering\small
\begin{tabular}{@{}llcccc@{}}
\toprule
latent & score & AUC & outside & accepted & Spearman \\
\midrule
geometry & Mahalanobis (Ledoit--Wolf) & 0.979 & 65\% & 131 & 0.39 \\
 & Gaussian density (sample cov.) & 0.987 & 76\% & 89 & 0.39 \\
 & $k$-NN, unit-length latents & 0.649 & 9\% & 342 & 0.22 \\
 & $k$-NN, whitened latents & 0.992 & 85\% & 56 & 0.41 \\
 & kernel density, 10 leading components & 0.913 & 51\% & 184 & 0.43 \\
 & Gaussian mixture (BIC), 10 leading components & 0.910 & 48\% & 196 & 0.39 \\
\midrule
block 1 & Mahalanobis (Ledoit--Wolf) & 1.000 & 100\% & 0 & 0.60 \\
 & Gaussian density (sample cov.) & 1.000 & 100\% & 0 & 0.67 \\
 & $k$-NN, unit-length latents & 0.999 & 98\% & 9 & 0.69 \\
 & $k$-NN, whitened latents & 1.000 & 100\% & 0 & 0.60 \\
 & kernel density, 10 leading components & 0.990 & 92\% & 32 & 0.59 \\
 & Gaussian mixture (BIC), 10 leading components & 0.984 & 90\% & 37 & 0.55 \\
\midrule
block 4 & Mahalanobis (Ledoit--Wolf) & 0.998 & 98\% & 8 & 0.78 \\
 & Gaussian density (sample cov.) & 0.999 & 97\% & 10 & 0.77 \\
 & $k$-NN, unit-length latents & 0.975 & 82\% & 67 & 0.72 \\
 & $k$-NN, whitened latents & 0.998 & 98\% & 8 & 0.78 \\
 & kernel density, 10 leading components & 0.948 & 57\% & 162 & 0.65 \\
 & Gaussian mixture (BIC), 10 leading components & 0.944 & 58\% & 158 & 0.57 \\
\midrule
block 8 & Mahalanobis (Ledoit--Wolf) & 0.997 & 93\% & 26 & 0.74 \\
 & Gaussian density (sample cov.) & 0.997 & 95\% & 17 & 0.75 \\
 & $k$-NN, unit-length latents & 0.972 & 83\% & 64 & 0.60 \\
 & $k$-NN, whitened latents & 0.996 & 93\% & 28 & 0.74 \\
 & kernel density, 10 leading components & 0.970 & 82\% & 69 & 0.66 \\
 & Gaussian mixture (BIC), 10 leading components & 0.967 & 78\% & 83 & 0.68 \\
\bottomrule
 
\end{tabular}
\end{table}

\FloatBarrier
\section{Mesh dependence of the geometry guardrail}
\label{app:guardrail}

The descriptors of the geometry guardrail average over the vertices of the surface mesh, so that they depend on how the
surface is meshed as well as on its shape. The surface meshes of the two datasets are compared in \cref{tab:meshing}.
DeepJEB surfaces have about twice as many vertices as SimJEB surfaces, and SimJEB surfaces are meshed far less
uniformly. The vertex-averaged centroid of a SimJEB surface lies a median 2.40\,mm from its area-weighted centroid,
against 0.85\,mm for DeepJEB. The SimJEB shift is as large as the spread of the DeepJEB centroids themselves
(1.0--3.1\,mm per axis). The meshing alone can therefore change the verdict. In \RevRefineDesigns{} DeepJEB test designs
whose guardrail scores lie at the 50th percentile of the training designs, the surface triangles within
\RevRefineFraction\% of the length of the longest axis from one end were split into four, which adds
\RevRefineVertices\% vertices but leaves the surface unchanged. This moves the vertex-averaged centroid by
\RevRefineShift\,mm, and all \RevRefineCases{} meshes, refined at either end of each design, are rejected. Splitting
every triangle of one of these designs instead leaves its verdict unchanged.

\begin{table}[!ht]
\caption{Surface meshes of the two datasets (300 random DeepJEB designs and the 377 SimJEB designs) and their effect on
the vertex-averaged descriptors of the geometry guardrail: median number of surface vertices, median coefficient of
variation (CV) of the triangle areas and median ratio of the 95th to the 5th percentile of the triangle areas of a
design, distance between the vertex-averaged and the area-weighted centroid of a design (shift, median / 90th percentile
/ maximum over the designs), standard deviation of the vertex-averaged centroid over the designs along each axis
(centroid spread), and range over the designs and the three principal axes of the ratio of the standard deviation
$\sqrt{\lambda_k}$ along a principal axis computed from the vertices to that computed with area weights.}
\label{tab:meshing}
\centering\small
\begin{tabular}{@{}lcc@{}}
\toprule
& DeepJEB & SimJEB \\
\midrule
surface vertices, median & 67,118 & 31,487 \\
CV of triangle areas, median & 0.33 & 0.65 \\
triangle area, p95 / p5 & 3.4 & 9.8 \\
shift, mm (median / p90 / max) & 0.85 / 1.4 / 2.1 & 2.40 / 5.5 / 12.0 \\
centroid spread, mm ($x,y,z$) & 3.1, 1.0, 1.9 & 5.9, 1.2, 3.7 \\
$\sqrt{\lambda_k}$ vertex / area, range & 0.97--1.04 & 0.75--1.26 \\
\bottomrule

\end{tabular}
\end{table}

\FloatBarrier %
\section{Split conformal calibration by design}
\label{app:conformal}

The four loads of a design enter the calibration of \cref{tab:conformal} as four cases. Their scores are correlated
(\cref{tab:conformalicc}). The intraclass correlation of the logarithm of the score over the four loads of a design is
0.72--0.83 for concrete dropout and for the fixed rate at the attention outputs, for the plain and for the normalized
score. The calibration was therefore repeated with one score per design, the largest of its four loads
(\cref{tab:conformaldesign}). The bounds are wider than those calibrated by case, as they have to hold for all four loads
of a design, and the conclusion is the same for both scores. Bounds calibrated on the 48 DeepJEB designs cover at most
7 of the 136 SimJEB designs, and bounds calibrated on the 59 SimJEB validation designs cover 75 or 76 of the 77 test
designs, with a plain bound of 78--82\% and a mean normalized bound of 129--189\%.

\begin{table}[!ht]
\caption{Intraclass correlation of the logarithm of the conformal scores over the four loads of a design, full mesh +
SDF model: plain score and normalized score on the DeepJEB validation designs of the uncertainty evaluation (DJ val.,
48 designs), the SimJEB validation designs (SJ val., 59) and the SimJEB test designs (SJ test, 77).}
\label{tab:conformalicc}
\centering\small
\begin{tabular}{@{}lcccccc@{}}
\toprule
 & \multicolumn{3}{c}{plain} & \multicolumn{3}{c}{normalized} \\
\cmidrule(lr){2-4}\cmidrule(lr){5-7}
dropout & DJ val. & SJ val. & SJ test & DJ val. & SJ val. & SJ test \\
\midrule
0.1, attention & 0.77 & 0.82 & 0.82 & 0.75 & 0.78 & 0.73 \\
0.1, every layer & 0.56 & 0.72 & 0.73 & 0.53 & 0.82 & 0.80 \\
concrete & 0.76 & 0.82 & 0.83 & 0.72 & 0.77 & 0.74 \\
\bottomrule

\end{tabular}
\end{table}

\begin{table}[!ht]
\caption{Split conformal 95\% bounds calibrated by design for the full mesh + SDF model. The score of a design is its
largest score over the four loads, and a design is covered when all four of its cases are within the bound. $n$: number
of calibration designs. Plain bound (\%) and mean normalized bound (\%), each with the number of covered designs among
the 136 SimJEB validation and test designs (DeepJEB calibration) or among the 77 SimJEB test designs (SimJEB
calibration).}
\label{tab:conformaldesign}
\centering\small
\begin{tabular}{@{}llccccc@{}}
\toprule
 & & & \multicolumn{2}{c}{plain} & \multicolumn{2}{c}{normalized} \\
\cmidrule(lr){4-5}\cmidrule(lr){6-7}
dropout & calibration & $n$ & bound & covered & bound & covered \\
\midrule
0.1, attention & DeepJEB val. & 48 & 20.5 & 0/136 & 21.6 & 1/136 \\
 & SimJEB val. & 59 & 81.7 & 76/77 & 129.4 & 75/77 \\
\midrule
0.1, every layer & DeepJEB val. & 48 & 28.8 & 1/136 & 25.5 & 7/136 \\
 & SimJEB val. & 59 & 77.7 & 76/77 & 189.4 & 76/77 \\
\midrule
concrete & DeepJEB val. & 48 & 20.8 & 0/136 & 22.3 & 5/136 \\
 & SimJEB val. & 59 & 82.0 & 76/77 & 133.4 & 76/77 \\
\bottomrule

\end{tabular}
\end{table}

\section{Transfer learning: details}
\label{app:transfer}

The adapters on all linear layers are compared in \cref{tab:loraft} with adapters on fewer layers, with partial
fine-tuning and with full fine-tuning. All rows were trained on one H200 GPU with the same schedule of 30 epochs, and
with the same training seed except where a second and a third seed are given. Among the adapters, the error falls as
more layers are adapted, and at an equal number of parameters, a higher rank on the attention projections alone
(27.6\%) does not replace the adaptation of all linear layers (25.5\%). For partial fine-tuning, the last transformer
block and the output head were trained and all other parameters were kept frozen, which gives \RevFtPartialParams{}
trained parameters (\RevFtPartialShare\% of the model) against \RevFtLoraParams{} for the adapters.

For full fine-tuning, learning rates of $10^{-4}$, $3\times10^{-4}$ and $10^{-3}$ were each run with one training seed,
and $3\times10^{-4}$ with two more, whereas the learning rate of the adapters was not tuned. The validation stress
errors at the end of the schedule are not distinguished between the two larger values (\RevFtFullMidVal\% with
$3\times10^{-4}$ and \RevFtFullSelVal\% with $10^{-3}$), as their difference is below the standard deviation of the
validation error of full fine-tuning at $3\times10^{-4}$ over three seeds (\RevFtFullValSd{} points), and
$3\times10^{-4}$, which was run with three seeds, is reported. With
$3\times10^{-4}$, the standard deviation of the test stress error over the three seeds is \RevFtFullSeedsSd{} points for
full fine-tuning and \RevFtLoraSeedsSd{} points for the adapters, so that the difference of \RevFtFullGainSeeds{}
percentage points between them is larger than the spread over the seeds. A higher learning rate did not change this
result. With $10^{-3}$, the test stress error of full fine-tuning is \RevFtFullSelTest\% in the one run that was made,
within the range of the three seeds. With $10^{-4}$, full fine-tuning is not more accurate than the adapters
(\RevFtFullLowTest\%), and no learning rate above $10^{-3}$ was tried. Full fine-tuning at the two larger learning rates
thus gives the rows with the lowest test stress error (\RevFtFullBestRange\%), with about eight times the stored size.

For partial fine-tuning, $10^{-3}$ was chosen among the same three values by the validation stress error, with one
seed, and it is the largest of the three values. The test stress error there is \RevFtPartialTest\%, about five
percentage points above the adapters with the same seed and \RevFtPartialOverFull{} points above full fine-tuning at the
same learning rate ($10^{-3}$) and seed. At each of the three learning rates, partial fine-tuning has a higher test
error than every adapter row, also than the adapters on the attention projections alone with half as many trained
parameters, and than every run of full fine-tuning (stress \RevFtPartialRange\% against \RevFtOthersRange\% for the
adapters on all linear layers and full fine-tuning). Its validation stress error fell with the learning rate up to the
largest value of the grid, so that a higher learning rate may reduce the difference. The choice of the layers to be
trained is itself a hyperparameter of partial fine-tuning. A single choice was evaluated here, and it was not tuned.

\begin{table}[!ht]
\caption{Adaptation of the full mesh + SDF DeepJEB model to SimJEB with low-rank adapters on different sets of layers
and with partial and full fine-tuning, with the same 30-epoch schedule: trained parameters (share of the model), size
of the stored checkpoint (the adapters alone for LoRA, the whole model for partial and for full fine-tuning), learning
rate, training seed (1 is the seed of the other experiments of this section), displacement / stress relative $L_2$
error (\%) on the validation and test designs, and training time on one H200 GPU without the evaluations. Every row is
one run. The rows were run in three series with versions of the training script whose default settings are the same.
The first row repeats the run of \cref{tab:lora} with the same seed, in the series of the adapters on fewer layers, so
that its validation displacement error differs by 0.3 percentage points from the value given there. For partial
fine-tuning, the last transformer block and the output head are trained. The learning rate of
partial fine-tuning was chosen among the three values by the validation stress error with seed 1, and the largest
value was chosen. For full fine-tuning, the validation stress errors with the two larger values are not distinguished,
and $3\times10^{-4}$, run with three seeds, is the setting reported in the text.}
\label{tab:loraft}
\centering\small
\setlength\tabcolsep{4pt}
\begin{tabular}{@{}lrcccccc@{}}
\toprule
& trained & checkpoint & learning & & validation & test & time \\
method & parameters & (MB) & rate & seed & $u$ / $\sigma$ & $u$ / $\sigma$ & (h) \\
\midrule
LoRA, all linear layers, $r{=}16$ & 652,416 (12.7\%) & 2.7 & $1\times10^{-3}$ & 1 & 19.6 / 27.4 & 18.6 / 25.5 & 3.1 \\
LoRA, all linear layers, $r{=}16$ & 652,416 (12.7\%) & 2.7 & $1\times10^{-3}$ & 2 & 19.5 / 27.5 & 18.7 / 25.6 & 3.2 \\
LoRA, all linear layers, $r{=}16$ & 652,416 (12.7\%) & 2.7 & $1\times10^{-3}$ & 3 & 20.0 / 27.7 & 18.7 / 25.7 & 3.1 \\
LoRA, attention and feed-forward layers, $r{=}16$ & 524,288 (10.2\%) & 2.1 & $1\times10^{-3}$ & 1 & 24.9 / 28.5 & 20.8 / 26.1 & 2.6 \\
LoRA, attention projections, $r{=}16$ & 303,104 (5.9\%) & 1.3 & $1\times10^{-3}$ & 1 & 26.3 / 30.6 & 22.9 / 28.1 & 2.5 \\
LoRA, attention projections, $r{=}34$ & 644,096 (12.5\%) & 2.6 & $1\times10^{-3}$ & 1 & 25.8 / 30.1 & 22.6 / 27.6 & 2.6 \\
\midrule
Partial fine-tuning, last block and output head & 619,419 (12.1\%) & 20.6 & $1\times10^{-4}$ & 1 & 26.8 / 33.7 & 23.2 / 31.8 & 1.7 \\
Partial fine-tuning, last block and output head & 619,419 (12.1\%) & 20.6 & $3\times10^{-4}$ & 1 & 26.8 / 33.3 & 23.4 / 31.2 & 1.8 \\
Partial fine-tuning, last block and output head & 619,419 (12.1\%) & 20.6 & $1\times10^{-3}$ & 1 & 26.1 / 32.6 & 23.3 / 30.3 & 1.7 \\
\midrule
Full fine-tuning & 5,138,948 (100.0\%) & 20.6 & $1\times10^{-4}$ & 1 & 20.5 / 28.0 & 18.8 / 25.8 & 2.9 \\
Full fine-tuning & 5,138,948 (100.0\%) & 20.6 & $3\times10^{-4}$ & 1 & 19.4 / 26.9 & 17.8 / 24.6 & 2.9 \\
Full fine-tuning & 5,138,948 (100.0\%) & 20.6 & $3\times10^{-4}$ & 2 & 19.6 / 26.9 & 18.1 / 24.9 & 2.9 \\
Full fine-tuning & 5,138,948 (100.0\%) & 20.6 & $3\times10^{-4}$ & 3 & 20.1 / 27.2 & 17.9 / 24.8 & 2.9 \\
Full fine-tuning & 5,138,948 (100.0\%) & 20.6 & $1\times10^{-3}$ & 1 & 19.9 / 26.9 & 17.8 / 24.8 & 2.9 \\
\bottomrule

\end{tabular}
\end{table}

The validation error for different numbers of SimJEB training designs is given in \cref{tab:loracurve}. With few designs,
the error is lowest early in the schedule and rises afterwards, so that a short schedule or early stopping is needed for
small adaptation sets. The five draws of the subsets of 15 and 30 designs are summarized in \cref{tab:loradraws}. The
first draw is the subset of \cref{tab:loracurve}, and draws 2--5 were drawn by the same rule, with the shares of the
design categories kept and the 15 designs a subset of the 30 within a draw. The adapters, the schedule and the training
seed are the same in all draws. The draws thus differ in the designs, except that the first draw was run on an H100
instead of an H200 GPU with another version of the training script, and its validation error was recomputed on the
same 59 designs from the errors of the cases. With 15 designs, the first draw has the highest error at the end of the
schedule, and the range over draws 2--5 alone is \RevDrawSmallLastNewRange\%. The training seed was not varied, so that
the spread over the training seeds is not included. In these five draws, the standard deviation of the error at the end
of the schedule is \RevDrawLargeLastSd{} points with 30 designs against \RevDrawSmallLastSd{} points with 15.

In every run, the error at the end of the schedule is above the lowest error among the evaluations common to the five
draws (every 960 updates), by \RevDrawSmallRise{} points with 15 designs, for which this lowest error is
\RevDrawSmallLowMean\% on average (\RevDrawSmallLowRange\%). Draws 2--5 were also evaluated every 120 updates up to
3,840 updates. In them, the lowest error of the schedule lies between \RevDrawSmallLowFirst{} and
\RevDrawSmallLowLast{} of the 28,920 updates with 15 designs and between \RevDrawLargeLowFirst{} and
\RevDrawLargeLowLast{} updates with 30, so that most of the schedule does not lower the validation error with 15
designs. In none of draws 2--5 with 15 designs does it lie before the 960 updates at which the first draw was first
evaluated. The curves are not smooth in this range. In one draw of 15 designs, the error is \RevDrawSpike\% at 960
updates, between \RevDrawSpikeBefore\% and \RevDrawSpikeAfter\% at the evaluations before and after it, so that the
position of the lowest error depends on single evaluations.

\begin{table}[!ht]
\caption{Number of SimJEB training designs used for adaptation: number of updates, validation relative $L_2$ error (\%)
at the end of the schedule, and lowest validation stress error during the schedule with the number of updates at which
it is reached.}
\label{tab:loracurve}
\centering\small
\begin{tabular}{@{}lrcl@{}}
\toprule
designs & updates & last (displ. / stress) & lowest stress \\
\midrule
0 (none) & 0 & 40.8 / 41.3 & -- \\
15 & 28,920 & 31.2 / 37.5 & 34.5 (960 updates) \\
30 & 28,920 & 27.3 / 34.4 & 33.0 (6,720 updates) \\
60 & 28,800 & 24.3 / 31.4 & 30.8 (10,560 updates) \\
120 & 28,800 & 22.6 / 29.7 & 29.5 (17,280 updates) \\
241 & 28,920 & 19.3 / 27.4 & -- \\
\bottomrule

\end{tabular}
\end{table}

\begin{table}[!ht]
\caption{Five draws of the subsets of 15 and 30 SimJEB training designs used for adaptation: stress relative $L_2$ error
(\%) as mean $\pm$ sample standard deviation (range) over the draws. Validation error (59 designs) at the end of the schedule
and at its lowest evaluation, both over the five draws on the evaluations common to them (every 960 updates). Number of
updates at the lowest evaluation and test error (77 designs) at the end of the schedule, both for draws 2--5, which were
evaluated every 120 updates up to 3,840 updates and were also evaluated on the test designs. All runs have 28,920
updates and the same training seed. The first draw was run on another GPU model and with another version of the
training script than draws 2--5. The validation error before adaptation is \RevDrawBefore\%.}
\label{tab:loradraws}
\centering\small
\begin{tabular}{@{}lcccc@{}}
\toprule
& validation, last & validation, lowest & updates at & test, last \\
designs & (five draws) & (five draws) & the lowest & (draws 2--5) \\
\midrule
15 & 36.7 $\pm$ 0.7 (36.0--37.5) & 34.4 $\pm$ 0.2 (34.1--34.7) & 960--2,520 & 33.1 $\pm$ 0.6 (32.7--33.9) \\
30 & 34.7 $\pm$ 1.2 (33.2--36.5) & 33.4 $\pm$ 0.9 (32.3--34.6) & 2,760--4,800 & 31.5 $\pm$ 1.1 (30.4--33.1) \\
\bottomrule

\end{tabular}
\end{table}

The transfer from the model trained on the 241 DeepJEB designs of \cref{sec:deepjeb} is compared in
\cref{tab:pretrainsize} with that from the model trained on all 1,740 and with the model trained on SimJEB alone. Its
adaptation has the adapters, the schedule, the training designs and the training seed of the adaptation of
\cref{tab:lora}, and it was run on an H200 instead of an H100 GPU with the version of the training script of the
adapters with the second and third training seeds of \cref{tab:loraft}. Before adaptation, the model trained on 241 designs has SimJEB test
errors of \RevPreSmallBeforeDisp\% in displacement and \RevPreSmallBeforeStress\% in stress, against 37.4\% and 38.3\%
for the model trained on 1,740. After adaptation, it reaches \RevPreSmallAfterDisp\% and \RevPreSmallAfterStress\%,
against 18.6\% and 25.5\% for the model trained on 1,740 and \RevSimOnlyTestDisp\% and \RevSimTestStress\% for the same
encoding trained on SimJEB alone. Its stress error after adaptation thus lies within half a percentage point of that of
the model trained on SimJEB alone, and its displacement error is lower. Every value comes from one run, and the spread
over training runs was not measured for the model trained on 241 designs.

\begin{table}[!ht]
\caption{Transfer to SimJEB from the full mesh + SDF model trained on 1,740 and on 241 DeepJEB designs: stress relative
$L_2$ error (\%) on the DeepJEB test designs, displacement / stress relative $L_2$ error (\%) on the SimJEB test designs
before and after adaptation with rank-16 adapters, and median per-case stress $R^2$ on the SimJEB test designs after
adaptation. The last row is the same encoding trained on SimJEB alone, without adaptation. Every value comes from one
training or adaptation run.}
\label{tab:pretrainsize}
\centering\small
\begin{tabular}{@{}lcccc@{}}
\toprule
& DeepJEB test & \multicolumn{2}{c}{SimJEB test $u$ / $\sigma$} & SimJEB test \\
\cmidrule(lr){3-4}
pre-training designs & $\sigma$ & before & after adaptation & $R^2_\sigma$ \\
\midrule
DeepJEB, 1,740 designs & 6.6 & 37.4 / 38.3 & 18.6 / 25.5 & 0.86 \\
DeepJEB, 241 designs & 10.2 & 44.0 / 43.3 & 21.8 / 29.1 & 0.82 \\
\midrule
none (trained on SimJEB alone) & -- & -- & 24.7 / 29.5 & 0.81 \\
\bottomrule

\end{tabular}
\end{table}

The test error by design category is given in \cref{tab:loracategory}. The error falls in every category except the
single test design of the category other.

\begin{table}[!ht]
\caption{SimJEB test error by design category, full mesh + SDF model (displacement / stress relative $L_2$ error, \%).}
\label{tab:loracategory}
\centering\small
\begin{tabular}{@{}lccc@{}}
\toprule
category & designs & DeepJEB model & + LoRA $r{=}16$ \\
\midrule
flat & 35 & 33.4 / 36.1 & 17.1 / 23.8 \\
block & 16 & 32.9 / 34.7 & 16.1 / 23.2 \\
arch & 8 & 44.3 / 41.8 & 25.9 / 30.3 \\
butterfly & 13 & 47.0 / 43.1 & 17.7 / 26.5 \\
beam & 4 & 48.8 / 49.7 & 23.4 / 35.7 \\
other & 1 & 23.0 / 33.1 & 44.9 / 34.3 \\
\bottomrule

\end{tabular}
\end{table}

The test stress error by member thickness before and after adaptation is given in \cref{tab:lorathickness}. The error
falls by \RevThickRedRange\% in every thickness range. The errors of the thickness ranges are computed with the nodes of
all test cases pooled, which gives the cases with high stresses more weight than the mean over the cases of
\cref{tab:lora} does. The two forms are compared on the same nodes in the last two rows of \cref{tab:lorathickness}
and, also for the validation designs, in \cref{tab:pooledcase}.

\begin{table}[!ht]
\caption{Stress relative $L_2$ error (\%) by member thickness (mm), full mesh + SDF model before and after adaptation,
on 400 random nodes of every case of the SimJEB test designs (\RevThickNodes{} nodes): share of the nodes, error before
and after, relative reduction, and share of the total squared error before / after. The squared errors and the squared
stresses of all cases are summed within a thickness range before the ratio is taken, so that cases with high stresses
weigh more. The pooled error over all sampled nodes (\RevThickPooledBefore\%, \RevThickPooledAfter\%) is therefore
larger than the mean of the per-case errors, both on the same nodes (last row) and on all mesh nodes (\cref{tab:lora}).}
\label{tab:lorathickness}
\centering\small
\begin{tabular}{@{}lrcccc@{}}
\toprule
mm & nodes (\%) & DeepJEB model & + LoRA & lower by & sq.\ error \\
\midrule
0--2 & 0.7 & 81.7 & 53.9 & 34\% & 16\% / 16\% \\
2--3 & 4.4 & 76.0 & 49.7 & 35\% & 20\% / 19\% \\
3--4 & 7.6 & 53.3 & 35.6 & 33\% & 7\% / 7\% \\
4--6 & 25.4 & 53.8 & 36.7 & 32\% & 27\% / 29\% \\
6--8 & 41.5 & 48.0 & 32.3 & 33\% & 26\% / 27\% \\
$\geq$8 & 20.4 & 40.2 & 23.8 & 41\% & 4\% / 3\% \\
\midrule
all, nodes pooled & 100 & 56.4 & 37.6 & 33\% & \\
all, mean over the cases & & 37.9 & 25.2 & 34\% & \\
\bottomrule

\end{tabular}
\end{table}

\begin{table}[!ht]
\caption{Stress relative $L_2$ error (\%) of the full mesh + SDF model before / after adaptation, at 400 random nodes of
every case of the SimJEB validation and test designs (for the test designs, the nodes of \cref{tab:lorathickness}), with
the nodes of all cases pooled and as the mean of the per-case errors.}
\label{tab:pooledcase}
\centering\small
\begin{tabular}{@{}lrrcccc@{}}
\toprule
& & & \multicolumn{2}{c}{nodes pooled} & \multicolumn{2}{c}{mean over cases} \\
\cmidrule(lr){4-5}\cmidrule(lr){6-7}
designs & cases & nodes & before & after & before & after \\
\midrule
validation & 236 & 94,400 & 65.7 & 39.4 & 41.7 & 27.8 \\
test & 308 & 123,200 & 56.4 & 37.6 & 37.9 & 25.2 \\
validation and test & 544 & 217,600 & 61.8 & 38.6 & 39.5 & 26.3 \\
\bottomrule

\end{tabular}
\end{table}

On the test designs, the mean of the per-case errors on the sampled nodes is \RevThickCaseBefore\% before and
\RevThickCaseAfter\% after adaptation, close to the 38.3\% and 25.5\% on all mesh nodes (\cref{tab:lora}), whereas
the pooled errors are \RevThickPooledBefore\% and \RevThickPooledAfter\%. The relative reduction on the test designs is
about the same in both forms (\RevThickPooledRed\% and \RevThickCaseRed\%), whereas on the validation and test designs
together, the pooled error falls by \RevThickBothPooledRed\% and the mean of the per-case errors by
\RevThickBothCaseRed\% (\cref{tab:pooledcase}).

\end{document}